\documentclass[twocolumn,twocolappendix]{aastex631}

\usepackage{hyperref}

\usepackage{textcomp}
\usepackage[utf8]{inputenc}
\usepackage[nolist]{acronym}
\usepackage{stmaryrd} 

\usepackage[normalem]{ulem}
\usepackage{graphicx}
\usepackage{amssymb}
\usepackage{amsmath}
\usepackage{graphicx}
\usepackage{dcolumn}
\usepackage{bm}
\usepackage{comment}
\usepackage{graphicx}
\usepackage{xcolor}
\usepackage{xspace}
\usepackage{multirow}
\usepackage{CJKutf8}            

\usepackage{threeparttable}  

\usepackage{textcomp}

\usepackage{hyperref}
\usepackage{multirow}

\usepackage{slashbox}

\usepackage{diagbox}

\begin{document}

\title{Constraining the Quasar Luminosity Function at \(z\sim5-6\) with ML-assisted Selection in DESI DR1}

\author{Guangping Ye \begin{CJK*}{UTF8}{gkai} (叶广平) \end{CJK*}}
\affiliation{Department of Astronomy, School of Physics, Huazhong University of Science and Technology, Luoyu Road 1037, Wuhan, China}
\affiliation{Hubei Fundamental Research Center for Physics, Wuhan, Hubei 430074, China}
\affiliation{Hubei Key Laboratory of Gravitation and Quantum Physics, Huazhong University of Science and Technology, Wuhan, Hubei 430074, China}

\author[0000-0002-0123-9246]{Huanian Zhang* \begin{CJK*}{UTF8}{gkai} (张华年) \end{CJK*}}
\affiliation{Department of Astronomy, School of Physics, Huazhong University of Science and Technology, Luoyu Road 1037, Wuhan, China}
\affiliation{Hubei Fundamental Research Center for Physics, Wuhan, Hubei 430074, China}
\affiliation{Hubei Key Laboratory of Gravitation and Quantum Physics, Huazhong University of Science and Technology, Wuhan, Hubei 430074, China}
\correspondingauthor{Huanian Zhang}
\email{huanian@hust.edu.cn}

\author[0000-0003-4773-4987]{Qingwen Wu* \begin{CJK*}{UTF8}{gkai} (吴庆文) \end{CJK*}}
\affiliation{Department of Astronomy, School of Physics, Huazhong University of Science and Technology, Luoyu Road 1037, Wuhan, China}
\affiliation{Hubei Fundamental Research Center for Physics, Wuhan, Hubei 430074, China}
\affiliation{Hubei Key Laboratory of Gravitation and Quantum Physics, Huazhong University of Science and Technology, Wuhan, Hubei 430074, China}
\correspondingauthor{Qingwen Wu}
\email{qwwu@hust.edu.cn}

\author[0000-0002-7350-6913]{Xue-Bing Wu \begin{CJK*}{UTF8}{gkai} (吴学兵) \end{CJK*}}
\affiliation{Department of Astronomy, School of Physics, Peking University, Beijing 100871, China}
\affiliation{Kavli Institute of Astronomy and Astrophysics, Peking University, Beijing 100871, China}

\author[0000-0001-6947-5846]{Luis C. Ho}
\affiliation{Department of Astronomy, School of Physics, Peking University, Beijing 100871, China}
\affiliation{Kavli Institute of Astronomy and Astrophysics, Peking University, Beijing 100871, China}

\begin{abstract}

The quasar luminosity function (QLF) at \(z\gtrsim5\) provides key constraints on the demographics and growth of supermassive black holes in the early Universe, as well as their potential contribution to cosmic reionization. We present rest-frame ultraviolet (UV) QLF measurements in two redshift intervals, \(5.0\leq z\leq5.4\) and \(5.7\leq z\leq6.3\), based on spectroscopy from the Dark Energy Spectroscopic Instrument (DESI) Data Release 1. We select quasar candidates by combining the Ye24-flux machine-learning classifier with the full set of DESI targeting criteria presented in Yang23, followed by photometric-artifact screening. We account for photometric selection incompleteness through forward modeling with the \texttt{QUEST} quasar simulator and correct for spectroscopic incompleteness using the DESI observing strategy. At \(z\sim5.2\), our QLF measurements are broadly consistent with previous determinations over \(4.7\leq z\leq5.4\). At \(z\sim6\), our measurements fall within the range of previous estimates, although two intermediate-luminosity bins yield space densities approximately \(1.5\)–\(2\) times higher than those reported in some previous color-selected studies. The unobscured UV QLF inferred from the \texttt{TRINITY} model exceeds our measurements by \(\sim 0.5\)–\(0.8\) dex at \(z\sim6\), although this comparison is subject to uncertainties in the adopted bolometric and obscuration corrections. Finally, the \(z\sim6\) quasars exhibit a broader distribution of rest-frame \(\mathrm{EW}(\mathrm{Ly}\alpha+\mathrm{N\,V})\) than their \(z\sim5\) counterparts, highlighting the spectral diversity of high-redshift quasars and its implications for quasar selection and completeness modeling.

\end{abstract}


\section{Introduction} \label{sec:intro}

High-redshift quasars at \(5.0<z<6.5\) probe the final stages of the epoch of reionization (EoR), during which the vast majority of neutral hydrogen in the intergalactic medium (IGM) became ionized \citep{Eilers2018, yang2020measurements, bosman2022hydrogen}. These rare and extremely luminous sources, characterized by their hard UV continua, are considered important contributors to the ionizing photon budget of the early Universe, alongside star-forming galaxies \citep{fan2023quasars}. Moreover, their intense radiation fields make them powerful probes of the physical conditions and evolution of both the IGM \citep{Pentericci2002,fan2006constraining,becker2007evolution,bosman2018new,Eilers2018,yang2020measurements} and the circumgalactic medium \citep[CGM,][]{Zou2021, Davies2023a, Davies2023b, Zou2024}. At the same time, high-redshift quasars provide critical insights into the formation and rapid growth of early supermassive black holes (SMBHs) and their co-evolution with host galaxies \citep{volonteri2012formation}.

A quantitative assessment of the quasar population at these epochs requires robust measurements of the quasar luminosity function (QLF) at \(z\gtrsim5\). By characterizing the abundance of quasars across different luminosities, the QLF provides a fundamental statistical description of the high-redshift SMBH population and is essential for assessing the contribution of quasars to the cosmic ionizing photon budget. However, measurements at these redshifts remain challenging because of the limited number of known quasars and the sensitivity limits of wide-area surveys. Previous studies have constrained the QLF at \(z\sim5\) \citep{McGreer2013, Yang2016, McGreer2018, Kim2020, Shin2020}, \(z\sim6\) \citep{willott2010canada, jiang2016final, matsuoka2019subaru, Schindler2023}, \(z\sim6.5\) \citep{Wang2019}, and \(z\sim7\) \citep{Matsuoka2023}, progressively extending our understanding of the abundance and evolution of luminous quasars toward the EoR. 

Previous QLF studies have adopted a range of quasar-selection strategies, including traditional color cuts, Bayesian approaches, and multi-stage photometric selection. For example, the Bayesian framework developed by \citet{Mortlock2011} was subsequently employed in QLF measurements by \citet{Matsuoka2018}, while \citet{Yang2026} combined multiple complementary selection techniques. Although color selection provides an efficient and well-established approach, its completeness depends sensitively on the adopted color boundaries, photometric uncertainties, and the intrinsic diversity of quasar spectral energy distributions (SEDs). Consequently, quasars with atypical colors or SEDs, such as weak-line and dust-reddened sources, may be missed. Robust QLF measurements therefore require careful characterization of the selection function, including both incompleteness and contamination.

These selection effects, together with differences in survey depth, sample definition, and spectroscopic completeness, can contribute to the discrepancies among published QLF measurements and complicate comparisons with theoretical predictions. Empirical models, such as the \texttt{TRINITY} framework \citep{Zhang2023, Zhang2024}, provide a valuable context for interpreting the observed QLF, although discrepancies may also reflect uncertainties in model assumptions and the calibration of their underlying ingredients. 

Meanwhile, the recent discovery of ``little red dots'' (LRDs) with JWST has revealed a potentially important population of accreting black holes in the early Universe. Their physical nature, the relative contributions of stellar and active galactic nucleus (AGN) emission, large-scale environments and their possible connection to classical UV-selected quasars remain actively debated \citep[e.g.,][]{Kocevski2023, Harikane2023, Matthee2024, Wang2024, Akins2025, Zhangchenxuan2026, ZhangC2026b}. Comparing their number densities with the conventional QLF may therefore provide additional clues to the demographics and evolutionary pathways of early black holes, although such comparisons do not necessarily imply that LRDs and luminous quasars belong to a single continuous population.

Machine-learning (ML) methods provide a complementary approach to high-redshift quasar selection by exploiting high-dimensional photometric information. By learning patterns in multi-band photometry and morphological features, they can recover sources missed by conventional color-selection criteria. However, their performance depends on the representativeness of the training sample, the quality of the target photometry, and their ability to distinguish quasars from stars, galaxies, and imaging artifacts. Recently, \citet[hereafter Ye24]{Ye2024} developed a flux-based random forest (RF) classifier to identify quasars at \(5.0<z<6.5\), using optical (\(g,r,z\)) and mid-infrared (\(W1,W2\)) photometry, together with additional features from the Dark Energy Spectroscopic Instrument (DESI) Legacy Imaging Surveys (LS; \citealt{Dey2019OverviewOT}) Data Release 9 (DR9). Initial validation using the Multi Unit Spectroscopic Explorer (MUSE; \citealt{MUSE2010}) and DESI Early Data Release (EDR; \citealt{DESI-EDR}) spectra demonstrated its potential. However, a substantially larger spectroscopic sample is needed to further assess its performance and quantify contamination in the photometric candidate catalog.

The extensive DESI DR1 spectroscopic sample enables a comprehensive assessment of the Ye24 flux-based classifier and improved measurements of the high-redshift QLF. Building on this validation, we construct a high-confidence quasar sample and derive the QLF while explicitly accounting for photometric selection and spectroscopic incompleteness. By leveraging a substantially larger candidate sample selected through machine learning and supplemented by optical and near-infrared (NIR) color cuts, our approach provides more robust constraints on the quasar number density at \(z\sim5\)–6 and enables more consistent comparisons with previous observations and theoretical predictions.

The structure of the paper is organized as follows. In Section \ref{sec:data}, we introduce the DESI DR1 data, assess the Ye24 model using the spectroscopic sample, and describe the construction of the final candidate samples. In Section \ref{sec:method}, we measure the quasars UV luminosity, simulate high-redshift quasars, and perform the photometric and spectroscopic completeness corrections. In Section \ref{sec:qlf}, we present the detailed QLF estimates at $z \sim 5.2$ and $z \sim 6.0$, compare the measurements with previous results and theoretical models, and present the damped Ly\(\alpha\) absorbers (DLAs) and emission-line analyses. Finally, we summarize our results in Section \ref{sec:summary}. The magnitudes used in this paper are based on the AB system \citep{OKE1, OKE2} after applying Galactic extinction corrections \citep{Schlegel1998, Fitzpatrick1999, Schlafly2011}. We adopt the cosmological parameters from Planck 2016 results \citep{Plank2016}: $\rm H_0 = 67.8\ \mathrm{km\ s^{-1}\ Mpc^{-1}}$, $\Omega_m = 0.307$, and $\Omega_\Lambda = 0.693$.

\section{DATA SAMPLE} \label{sec:data}
\subsection{DESI DR1 Data} \label{sec:DESIDR1}

DESI is a state-of-the-art multi-object spectrograph instrument that deploys 5000 robotic fibers over a 3.2 degree diameter field of view \citep{Levi2013, DESI1, DESI2, DESIover} mounted on the Mayall 4-meter telescope at Kitt Peak National Observatory (KPNO). These fibers feed into 10 contiguous spectrographs, each consisting of a blue arm ($3,600-5,550$ \AA, with a resolution, $R$, between 2,000 and 3,200), a red arm ($5,550-6,560$ \AA, with $R$ between 3,200 and 4,100), and a near-infrared arm ($6,560-9,800$ \AA, with $R$ between 4,100 and 5,000). The programs of the DESI survey, defined as DARK, BRIGHT, and BACKUP, correspond to the observing conditions in which the surveys are carried out.

The first major data release of DESI, Data Release 1 (DR1), includes observations from the first year of its planned five-year survey \citep{DESI1, DESI2, DESIover, DESIvalid, DESIDR12025} and represents a major advance in large-scale spectroscopic surveys, increasing the available spectroscopic sample by approximately an order of magnitude. DR1 contains spectra for 13.1 million galaxies, 4 million Milky Way stars, and 1.6 million quasars. The DR1 quasar catalog \citep{DESIDR12025} includes 838 objects classified at \(z\geq5\). However, our visual inspection confirms only 425 as genuine high-redshift quasars, with the remaining objects consisting primarily of foreground brown dwarfs, corresponding to a classification precision of approximately \(50\%\) for the DESI pipeline. Of the 425 confirmed quasars, 295 are already included in the Ye24 training sample, while the remaining 130 are newly identified sources.

\subsection{The Performance of Ye24-flux Model} \label{sec:DR1highz}

Machine learning techniques have been successfully applied to identify a wide range of astronomical populations \citep[e.g.,][]{Wenzl2021, Ye2024, ZhangHN2025, ZhangC2026c}. In this work, we adopt the flux-based RF classifier developed by \citet{Ye2024} to identify high-redshift quasars at \(5.0\leq z<6.5\) from contaminating sources, and its companion RF regressor to estimate their photometric redshifts. The classifier is trained on a spectroscopically confirmed sample of 588 high-redshift quasars, approximately 1,000 T-type and 4,500 L-type brown dwarfs, and several million lower-redshift quasars and Galactic stars. It uses optical (\(g_{\rm LS},r_{\rm LS},z_{\rm LS}\)) and mid-infrared (\(W1_{\rm LS},W2_{\rm LS}\)) photometry from LS DR9, together with engineered features such as combined fluxes and measurements within different apertures. By learning nonlinear boundaries in this multidimensional feature space, the classifier achieves 95\% precision and 87\% recall on its test set. Its robustness is further supported by external validation with MUSE and DESI EDR spectra, recovering 9 of 10 previously unseen high-redshift quasars in the DESI EDR sample.

For the RF regressor, the training sample is expanded to include $\sim$1,000 quasars over a broader redshift range ($4.5 < z_{\rm spec} < 6.5$), using the same photometric flux measurements for the model inputs. On the test set, this model exhibits good performance (R-squared, $R^2$: 0.912; and mean squared error, MSE: 0.031). $R^2$ assesses how well the model explains variable changes (0 to 1, closer to 1 for better fit), while MSE directly reflects prediction accuracy (smaller values for higher accuracy). Applying these trained models to the full LS DR9 footprint yields an initial sample of $N = 568,188$ high-redshift quasar candidates with corresponding photometric redshifts.

\begin{figure}[!ht]
\includegraphics[width=.96\linewidth]{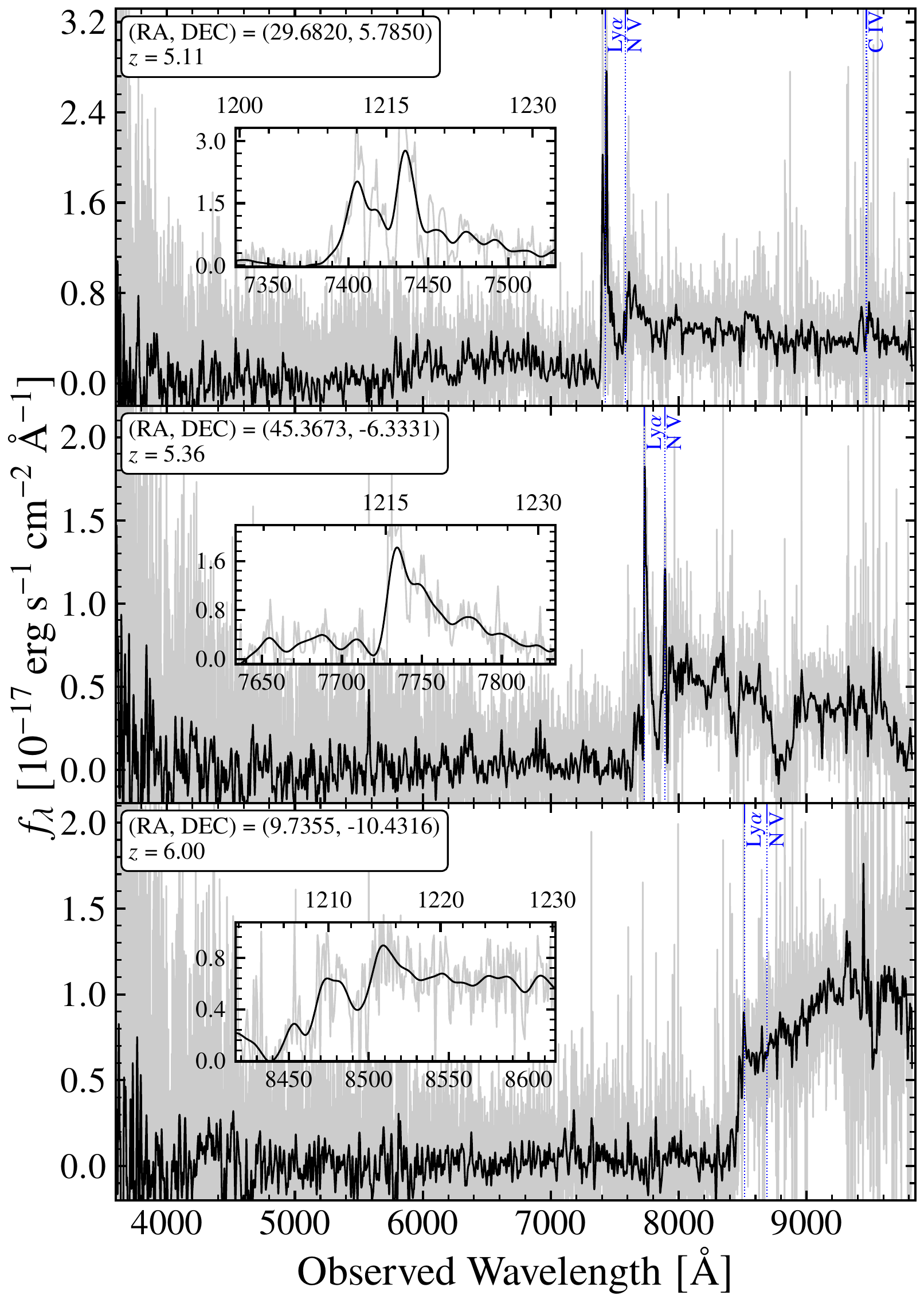}
\caption{The DESI spectra of three true high-redshift quasars in our training sample, which are misclassified as compact galaxies. The gray and black lines represent the raw and smoothed spectra, with the raw spectra sourced from DESI DR1. The smoothed spectra are obtained by convolving the raw spectra with a one dimensional Gaussian, whose standard deviation is set to be 5. The Ly $\alpha$, N {\small V} and C {\small IV} emission lines are marked by vertical dasked line. The spectra region around Ly $\alpha$ is zoomed-in as shown in the upper left inset.} 
\label{fig:spectra_quasarI}
\end{figure}

We perform a comprehensive validation of the Ye24-flux model using DESI DR1 spectroscopy. We cross-match 568,188 high-redshift quasar candidates against over 18.7 million DESI DR1 sources satisfying \(\texttt{zwarn}=0\), \(\texttt{main\_primary}=\rm True\), and \(\texttt{zcat\_primary}=\rm True\), thereby ensuring a sample of unique, non-sky targets without known redshift-fitting failures. We adopt the flux-based rather than its magnitude-based counterpart because it can directly accommodate missing photometric values. This is particularly important for our sample, as nearly half of the DESI DR1 quasars at \(z>5\) have negative measured fluxes in the \(g\)- and/or \(r\)- bands, resulting in undefined magnitudes. The cross-match identifies 3,157 candidates with DESI spectroscopic observations, classified by the DESI pipeline as 1,429 compact galaxies, 1,190 Milky Way stars, and 538 quasars.

\begin{figure}[!ht]
\includegraphics[width=.96\linewidth]{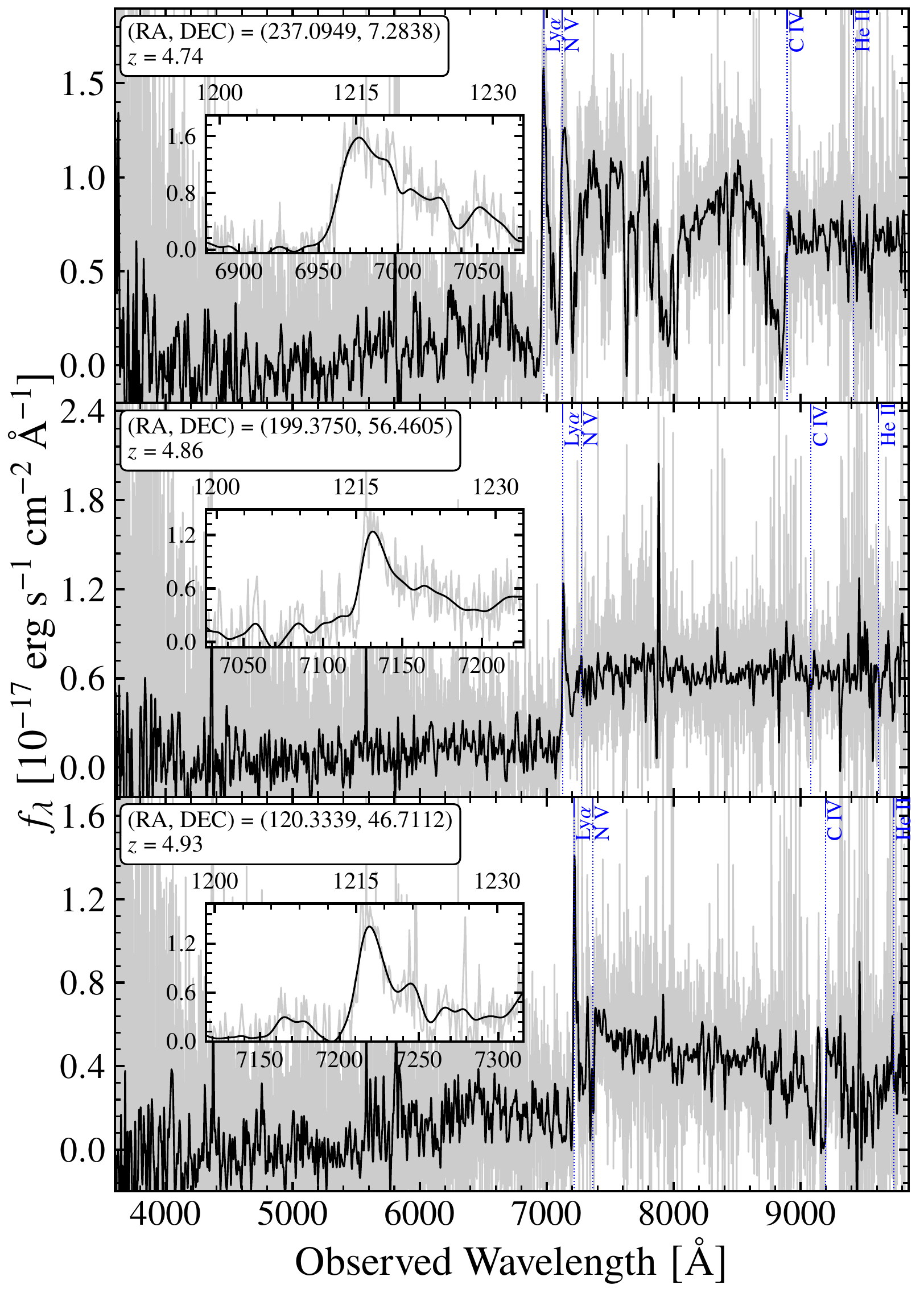}
\caption{The DESI spectra of three highly plausible high-redshift quasars which are classified as galaxies. The symbols are the same as those in Figure \ref{fig:spectra_quasarI}. The Ly $\alpha$, N {\small V}, C {\small IV} and He {\small II} emission lines are marked by blue vertical dashed line.} 
\label{fig:spectra_quasarII}
\end{figure}

We visually inspect all those 3,157 DESI spectra. All 1,190 sources classified as stars by the DESI pipeline are confirmed to be Galactic stars. Among the 1,429 pipeline-classified galaxies, we identify three genuine high-redshift quasars that are already included in the Ye24 training sample but were misclassified by the DESI pipeline, likely because of their low signal-to-noise ratios (see Figure \ref{fig:spectra_quasarI}). The remaining 1,426 objects are confirmed non-quasar galaxies. We also identify three additional sources in this group with plausible Ly\(\alpha\) emission features (see Figure \ref{fig:spectra_quasarII}), corresponding to redshifts of \(z=4.74\), \(4.86\), and \(4.94\). These sources lie just below the lower redshift boundary of our adopted high-redshift quasar selection (\(5.0\leq z<6.5\)).

Of the 538 objects classified as quasars by the DESI pipeline, 295 are already included in the Ye24 training sample, for which we adopt the previously determined, more reliable spectroscopic redshifts. Visual inspection classifies 532 sources as quasars: 2 at \(z<1\), 133 at \(4.5<z<5.0\), 381 within our target range (\(5.0\leq z\leq6.3\)), and 16 at \(z\geq6.3\). The remaining six sources (four at \(4.5<z<5.0\) and two at \(5.0\leq z<6.4\)) have insufficient signal-to-noise ratios for reliable confirmation. Given the typical uncertainty of \(\sim0.2\) in the ML photometric redshifts \citep{Ye2024}, some scattering of sources across the \(z\sim5\) selection boundary is expected and should not necessarily be interpreted as classification errors.

\begin{figure}[!ht]
\includegraphics[width=.98\linewidth]{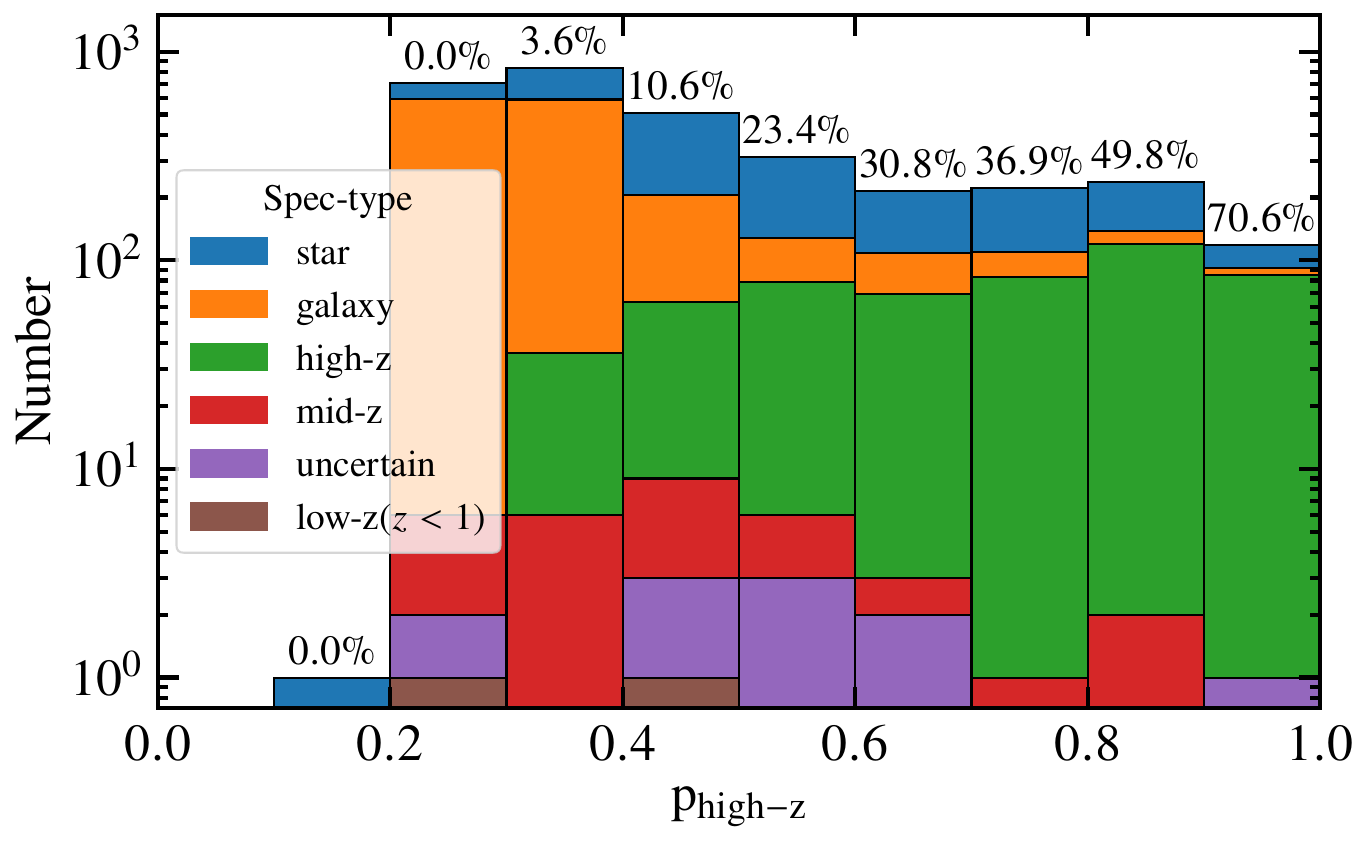}
\caption{The classification performance of the 3,157 high-redshift quasar candidates with DESI DR1 spectroscopic observations as a function of the predicted probability of  ``high-$z$'' class. The fraction shown above each bar is the proportion of these ``high-$z$'' objects among all spectroscopically observed candidates in the corresponding bin.} 
\label{fig:crossmatch_result}
\end{figure}

Figure~\ref{fig:crossmatch_result} shows the classification performance of the 3,157 candidates with DESI spectroscopy as a function of the Ye24-flux RF score, \(p_{\rm high-z}\). The fraction above each bar indicates the spectroscopic precision, defined as the fraction of candidates visually confirmed as genuine high-redshift quasars. Although the precision generally increases with \(p_{\rm high-z}\), substantial contamination persists at lower scores. We therefore adopt \(p_{\rm high-z}>0.75\) to define our ML-selected parent sample, where 0.75 is the highest score assigned to a false positive during model validation. We emphasize that \(p_{\rm high-z}\) is an empirical ranking statistic rather than a calibrated posterior probability for individual sources; consequently, the spectroscopic precision measured from the DESI subset need not match the RF score, as the spectroscopic sample is shaped by DESI targeting and selection effects, and is not necessarily representative of the full photometric catalog. This threshold reduces the photometric sample from 568,188 to 70,791 candidates, of which 219 out of 460 with DESI spectra (47.6\%) are confirmed \(z\geq5\) quasars (Table~\ref{tab:sample_selection}). For the validation in Figure~\ref{fig:crossmatch_result}, we also include 33 sources at \(4.84\leq z<5.0\) in the `high-$z$ class to account for the typical photometric-redshift uncertainty of \(\sim0.2\) \citep{Ye2024}, yielding 245 `high-$z$' sources (53.3\%).

As shown in Figure~\ref{fig:crossmatch_result}, the main contaminants are Galactic stars and distant compact galaxies. Although the DESI spectral classifications do not always provide reliable stellar subtypes, most contaminating stars are identified as M-type dwarfs. We find that their \(z\)-band magnitudes are generally fainter than those of the M-dwarf training sample, resulting in less reliable photometric measurements. A similar trend is found for the 1,426 compact galaxies, most of which are fainter in the \(z\)-band than the Sloan Digital Sky Survey (SDSS) DR17 compact galaxy training sample \citep{Abdurro2022}. This mismatch is partly attributable to the removal of the faintest 1\% of objects in each training category to exclude less representative outliers. These findings highlight the need to expand and refine the training sample to better represent the faint-source population probed by DESI, which we leave for future work. Within this DESI-targeted spectroscopic subset, the Ye24-flux RF scores distinguish confirmed high-redshift quasars from many of the observed contaminants. However, because DESI target selection relies substantially on color-selection criteria, this subset is not representative of the full photometric catalog and cannot provide an unbiased assessment of the classifier's overall performance.

\subsection{Artifacts Screening} \label{sec:Artifacts}

We find that there exist a certain fraction of artifacts or low photometric quality sources among the high-redshift quasar candidates after visual inspection of a random subset of them. To address this, we apply a set of screening criteria based on Legacy Surveys parameters to remove such sources from the above selected candidate sample. These criteria are as follows:

\begin{enumerate}
    \item \textbf{Dual-Release Morphological Consistency:} The source morphological \texttt{TYPE} must be classified as ``PSF'' (point spread function) in \textit{both} LS DR9 and DR10. Because DR10 incorporates additional photometric bands and deeper observational epochs in certain regions, it provides superior morphological classifications. Enforcing this consistency removes extended sources or complex artifacts that are erroneously classified as point sources in DR9 due to limited data quality.
    
    \item \textbf{DR10 Spatial Cross-match:} A corresponding source detection in LS DR10 must exist within a 1.0 arcsec of the DR9 candidate. The southern sky region in DR10 spans a significantly wider observational time baseline compared to DR9. Requiring a stable counterpart across data releases filters out transient events, moving objects, and spurious single-epoch artifacts.
    
    \item \textbf{Strict Bitmask Filtering:} Candidates must not be flagged by specific \texttt{FITBITS} (2, 3, 4, 10, 11, 13) or \texttt{MASKBITS} (1, 5, 6, 7, 10, 12, 13). The \texttt{FITBITS} parameter indicates unstable or problematic  profile fitting states, while the \texttt{MASKBITS} parameter identifies sources falling within the contaminated regions of bright foreground stars, large galaxies, or specific imaging artifacts. Filtering based on these bitmasks excludes sources with compromised photometric reliability.
    
    \item \textbf{Multi-Image $z$-band Coverage:} We require more than one $z$-band image at the source position (\texttt{nobs\_z} $>1$). Visual and statistical inspections show that the vast majority of severe artifacts in the initial candidate sample have coverage in no more than one $z$-band image. This cut removes only 2 of the 219 (0.9\%) spectroscopically confirmed quasars at $z\geq5$ in the initial sample, while substantially improving the overall sample purity.
    We therefore treat this requirement as an artifact-rejection step and assume that its effect on genuine-quasar completeness is negligible. Under this approximation, we do not apply the cut to the simulated quasars or introduce a separate completeness correction for it.
\end{enumerate}

After applying the photometric artifact screening described above, the candidate sample is reduced from 70,791 to 63,487 sources (a reduction of 7,304 objects, or 10.3\%). Among these, 217 quasars at $z\geq5$ have DESI DR1 spectroscopy; 177 are included in the Ye24-flux model training sample. Beyond expanding the known quasar population, this sample has enabled large-scale clustering analyses that provide constraints on the host dark matter halo masses and duty cycles of high-redshift quasars \citep{Meng2026}, demonstrating the broader scientific potential of ML-based quasar selection.

\subsection{Incorporating $i$-, $y$- and $J$-band Color Selection}
\label{sec:color_selection}

As discussed in Section~\ref{sec:DR1highz}, the high-redshift candidates selected by the Ye24-flux model and matched to DESI DR1 spectroscopy remain subject to non-negligible contamination from foreground interlopers. This limitation stems partly from the absence of \(i\)-, \(y\)-, and \(J\)-band photometry in the model's training features, as these bands help break color degeneracies between high-redshift quasars and Galactic dwarf stars \citep[][Yang23]{yang2023desi}. In addition, the relatively small number of high-redshift quasars in the training sample may limit the model's ability to capture the full diversity of this population. Furthermore, DESI DR1 high-redshift spectroscopic targeting relied predominantly on the optical and near-infrared color-selection criteria described in Yang23. Therefore, using the DESI DR1 spectroscopic catalog alone to evaluate the pure-ML candidate sample would introduce substantial spectroscopic selection bias and leave residual contamination insufficiently characterized, potentially leading to systematic uncertainties in the derived QLF.

To mitigate contamination and maintain consistency with the DESI spectroscopic targeting strategy, we supplement our initial ML-selected quasar candidates at \(z>5\) with the color-selection criteria of Yang23. 
The Yang23 selection deliberately excludes the intermediate-redshift interval \(5.4<z<5.7\), where quasar colors overlap substantially with the stellar locus of Galactic M dwarfs \citep{yang2017discovery}. This degeneracy limits the effectiveness of color selection and subsequent spectroscopic follow-up, resulting in a deficit of confirmed quasars in this redshift range and complicating robust QLF measurements. Accordingly, the selection targets two distinct redshift windows: \(4.8\leq z\leq5.4\) (\(z\sim5.2\)) and \(5.7\leq z\leq6.4\) (\(z\sim6.0\)). However, because our photometric candidate sample extends only to \({\rm photo-}z\leq6.3\), we adopt \(5.7\leq z\leq6.3\) for the high-redshift branch. These two redshift intervals allow us to probe the quasar population at complementary stages of the early Universe, providing constraints on its evolution from before to around the final stages of cosmic reionization.

The full selection criteria adopted in this work are detailed in Appendix A of Yang23.
They include a common preselection based on Legacy Surveys optical photometry and forced \(W1\) and \(W2\) photometry measured on \texttt{unWISE} images at the positions of the Legacy Surveys optical sources. The \texttt{unWISE} images are unblurred coadds of \textit{WISE} imaging, incorporating all observations through year~6 of the \textit{NEOWISE}-Reactivation mission \citep{Mainzer2014,Meisner2017,Meisner2018}. The Appendix also specifies the branch-dependent cuts, the treatment of low-significance or missing PS1 measurements, and the conditional \(J\)-band veto.
For simplicity, we refer to the two photometric selections as the \emph{Yang23 Z5} and \emph{Yang23 Z6} branches. The additional \(i\)-, \(y\)-, and \(J\)-band criteria serve complementary purposes in distinguishing high-redshift quasars from contaminants, as described below:
\begin{itemize}
    \item \textit{\(i\)-band constraints on the Lyman break:} At \(z\sim5.2\), Pan-STARRS1 \citep[PS1,][]{PS1dr12016} \(i\)-band photometry, with \({\rm S/N}(i_{\rm P1})>5\), combined with the \(r-i_{\rm P1}\) and \(i_{\rm P1}-z_{\rm P1}\) colors, helps constrain the position of the Lyman break and distinguish quasars from late-type stars. At \(z\sim6.0\), the increasing absorption blueward of Ly\(\alpha\) suppresses the flux in the \(i\) band, making quasars prominent \(i\)-band dropouts, characterized by \({\rm S/N}(i_{\rm P1})<3\) or \(i_{\rm P1}-z_{\rm P1}>2.0\).
    \item \textit{\(y\)-band constraints on the red-side continuum:} PS1 \(y\)-band photometry probes the continuum redward of Ly\(\alpha\), providing an additional constraint on the quasar spectral energy distribution. The adopted color criteria are \(z-y_{\rm P1}<0.5\) at \(z\sim5.2\) and \(z_{\rm P1}-y_{\rm P1}<1.0\) at \(z\sim6.0\). Combined with the mid-infrared constraint \(y_{\rm P1}-W1>2.399\), these criteria help distinguish quasars from sources with different optical-to-infrared colors.
    \item \textit{\(J\)-band constraints on ultra-cool dwarf contaminants:} For candidates detected in the near-infrared, with \({\rm S/N}(J)>3\), the criteria \(y_{\rm P1}-J>2.0\) or \(J-W1<1.5\) provide additional discrimination against contaminating L and T dwarfs. These cool stars can mimic high-redshift quasars in optical dropout selection because of their strongly structured spectra, including molecular absorption features, but can exhibit different optical-to-near-infrared and near-infrared-to-mid-infrared colors.
\end{itemize}

Applying the Yang23 selection criteria to our artifact-screened ML candidates yields 1,449 candidates across the two redshift branches, before applying spatial cuts: 438 in the \(z\sim5\) branch and 1,011 in the \(z\sim6\) branch. Of these, 339 have matched DESI DR1 spectra, among which 189 are visually confirmed high-redshift quasars. 

\subsection{Survey Footprint and Effective Imaging Area}
\label{sec:footprint}

We define the QLF survey footprint as the intersection of the DESI DR1 main-dark spectroscopic footprint and the usable Legacy Surveys DR9 imaging area. We adopt the main-dark program because it provides the relevant dark-time observations for the standard quasar target class \citep{Chaussidon2023,yang2023desi}, whereas bright-time observations primarily target the Bright Galaxy Survey (BGS) and the Milky Way Survey (MWS) samples and backup observations are conducted under non-standard observing conditions \citep{Hahn2023}. 
For the LS DR9 imaging footprint, we require valid observations in all three \(g\), \(r\), and \(z\) bands, namely $\texttt{nobs\_g}>0, \texttt{nobs\_r}>0$, and $\texttt{nobs\_z}>0$, where these Legacy Surveys columns give the numbers of contributing images in the corresponding bands. We additionally exclude regions flagged by the imaging mask, \texttt{(MASKBITS \& 13314) = 0}.
We estimate the effective area of the joint footprint using 2,000,000 random sources from the official LS DR9 \texttt{randoms-1-0.fits} catalog. Of these, 894,414 satisfy both the spectroscopic-footprint and imaging-quality criteria, yielding an effective survey area of \(\sim 9{,}255 \ \mathrm{deg}^{2}\). 


Applying the joint-footprint mask to the 1,449 candidates selected above yields 563 usable candidates: 219 in the \(z\sim5.2\) branch and 344 in the \(z\sim6.0\) branch. Of these, 335 have reliable DESI main-dark spectra, and 148 are visually confirmed quasars within the corresponding redshift intervals. After applying the \(M_{1450}\) bin limits, defined in Section~\ref{sec:Binned QLF} and listed in Table~\ref{tab:final_qlfs}, 130 quasars remain in the final QLF sample: 95 at \(5.0\leq z\leq5.4\) and 35 at \(5.7\leq z\leq6.3\) (Table~\ref{tab:sample_selection}). We adopt an effective survey area of \(9{,}255\,\mathrm{deg}^{2}\) to calculate the corresponding effective survey volumes.

\begin{deluxetable*}{lccc}
\tablecaption{Summary of High-redshift Quasar Candidate Selection and Spectroscopic Follow-up\label{tab:sample_selection}}
\tablehead{
\colhead{Selection Stage / Sample}
& \colhead{Total}
& \colhead{With DESI Spectra\tablenotemark{a}}
& \colhead{Confirmed $z\geq5$ Quasars\tablenotemark{b}}
}
\startdata
\multicolumn{4}{l}{\textit{Overall Selection Pipeline}} \\
Initial parent sample \citep{Ye2024}
& 568,188 & 3,157 & 400 \\
RF score threshold ($p_{\rm high-z}>0.75$)
& 70,791 & 460 & 219 \\
Artifact screening\tablenotemark{c}
& 63,487 & 448 & 217 \\
Combined Ye24-flux $+$ Yang23 selection\tablenotemark{d}
& 1,449 & 339 & 189 \\
DR1 main-dark $\cap$ DR9 footprint\tablenotemark{e}
& 563 & 335 & 148 (130) \\
\hline
\multicolumn{4}{l}{\textit{Final QLF Samples}} \\
$z\sim5.2$ ($5.0\leq z\leq5.4$)
& 219 & 153 & 105 (95) \\
$z\sim6.0$ ($5.7\leq z\leq6.3$)
& 344 & 182 & 43 (35) \\
\enddata
\tablenotetext{a}{For the overall pipeline stages, the number of matched DESI DR1 spectra; for the footprint-restricted and QLF samples, the number of reliable main-dark spectra.}
\tablenotetext{b}{Visually confirmed quasars; parentheses indicate the number within the adopted \(M_{1450}\) bins included in the QLF calculation.}
\tablenotetext{c}{Artifact screening removes 7,304 targets (10.3\%) based on morphology, DR10 cross-matching, bitmasks, and multi-image $z$-band measurements.}
\tablenotetext{d}{Includes 438 candidates in the $z\sim5$ selection branch and 1,011 in the $z\sim6$ branch.}
\tablenotetext{e}{Candidates satisfying the Yang23 criteria within the intersection of 2,744 DESI main-dark tiles and the usable DR9 imaging mask ($N_{\rm OBS,grz}>0$ and $\texttt{MASKBITS}\ \&\ 13314=0$), covering $\Omega=9{,}255.15\pm9.79\,\mathrm{deg}^{2}$.}
\end{deluxetable*}

\section{Method}
\label{sec:method}

\subsection{Rest-frame 1450 \AA \ Magnitudes} \label{sec:M1450}

To construct the UV QLF, we first estimate the apparent magnitude (\(m_{1450}\)) and corresponding absolute magnitude (\(M_{1450}\)) at the rest-frame wavelength of 1450~\AA. Owing to the wavelength coverage of DESI spectra, direct measurements of \(m_{1450}\) are only possible for quasars at \(z<5.78\). To ensure a uniform magnitude estimation across our full redshift range (\(5.0\leq z<6.4\)), we therefore adopt the photometry-based method of \citet{banados2016pan}. Specifically, we extrapolate the LS \(z\)-band or PS1 \(y\)-band magnitude to 1450~\AA, assuming a power-law quasar continuum of the form \(f_\nu=C\nu^{\alpha_\nu}\), with a spectral index of \(\alpha_\nu=-0.3\) \citep{Selsing2016}. Adopting an alternative value of \(\alpha_\nu=-0.5\) \citep{Vanden2001} has a negligible effect on the resulting \(m_{1450}\), as demonstrated by \citet{banados2016pan}.

The choice of the extrapolation band depends on the redshift to avoid contamination from strong emission lines. For quasars at $5.0 \leq z < 5.9$, we extrapolate the dereddened apparent LS $z$-band photometric magnitude ($\lambda_{\text{eff}} = 9172.0$ \AA). 
At $5.9 \leq z < 6.3$, the Ly$\alpha$ and N\,V emission lines shift into the LS $z$-band, significantly affecting the measured flux. Therefore, for quasars at $5.9 \leq z < 6.3$, we extrapolate from the dereddened apparent PS1 $y_{\rm{PS1}}$-band magnitude ($\lambda_{\text{eff}} = 9627.7$ \AA; \citealt{Chambers2016}).

To assess the reliability of our photometry-based method, we first apply it to the high-redshift quasar sample compiled by \citet{fan2023quasars} for sources with available \(z_{\rm LS}\) or \(y_{\rm PS1}\)-band photometry. The differences between our estimates and the reference values are small, with a mean, standard deviation, and median of \(-0.05\), \(0.18\), and \(-0.01\) mag, respectively. As an independent validation, we compare the photometrically derived \(m_{1450}\) values with those measured from the DESI spectra of quasars in our sample over the redshift range \(5.0 \leq z < 5.78\). We use \texttt{PyQSOFit} \citep{Guo2018, Shen2019} to fit the spectra and extract the continuum flux density at \(\lambda = 1450\)~\AA. The differences between the spectroscopic and photometric estimates are likewise small, with a mean, standard deviation, and median of \(0.11\), \(0.27\), and \(0.11\) mag, respectively. These comparisons demonstrate that our photometric method provides reliable estimates of \(m_{1450}\). The larger scatter in the spectroscopic comparison may also reflect the limited signal-to-noise ratio of the DESI spectra, which can hinder accurate continuum measurements and the characterization of spectral features in high-redshift quasars.

We convert the apparent magnitude $m_{1450}$ to the absolute magnitude $M_{1450}$ using the following relation:
\begin{equation}
\label{eqn:UV1450}
    M_{1450} = m_{1450} - \text{DM}(z) - \text{K},
\end{equation}
where DM($z$) =  $5\log_{10}(D_L(z) / 10{\ \rm pc})$ is the distance modulus corresponding to the luminosity distance $D_L(z)$, and $\text{K}$ represents the K-correction factor, which accounts for the shift of the quasar spectrum through the observational filters. Based on the simulated quasar photometry (see Section \ref{sec:Simulated High-redshift Quasars}), we derive the K-correction dynamically as a function of redshift and observed band using simulated quasar photometry. For quasars at $5.0 \leq z < 5.9$, the K-correction is evaluated based on the LS $z$-band scaling. For quasars at $z \geq 5.9$, the K-correction is computed relative to the PS1 $y_{\rm{PS1}}$ band using the intrinsic QUEST mock SEDs (for instance,  $K \approx -2.206$ for a quasar at $z = 6.3$).

\begin{figure}[ht!]
\includegraphics[width=.98\linewidth]{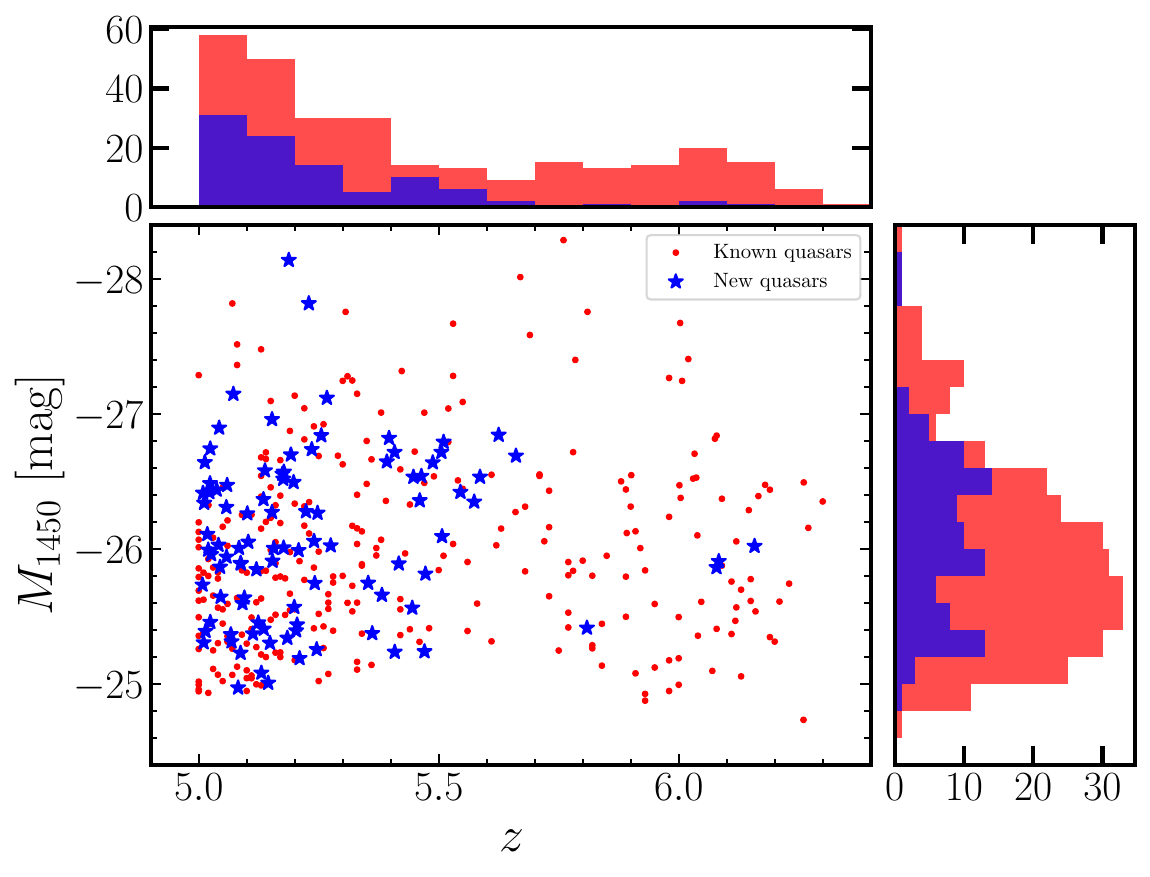}
\caption{The redshift and absolute-magnitude (\(M_{1450}\)) distributions of all 384 spectroscopically confirmed high-redshift quasars at \(5.0\leq z\leq6.3\). Of these, 288 were previously known quasars and 96 are newly discovered high-redshift quasars identified from DESI DR1 spectroscopy. Small red dots represent the previously known quasars, while blue stars mark the newly discovered quasars.}
\label{fig:z_M1450}
\end{figure}

\subsection{Simulated High-redshift Quasars}
\label{sec:Simulated High-redshift Quasars}

To evaluate the selection function, we construct a mock quasar sample through forward modeling of quasar photometry. The Ye24-flux model uses 83 input features, including aperture fluxes in addition to total broadband fluxes. Because synthetic spectra alone do not provide spatial information needed to derive aperture photometry, we model the aperture-flux-related features separately. We then assign each mock quasar to multiple real survey sightlines, incorporate the corresponding observing conditions and photometric uncertainties, and apply the same selection criteria as for the observed sample to estimate the selection completeness.

We generate 224,000 synthetic quasar spectra using \texttt{QUEST}\footnote{\url{https://github.com/cosmic-dawn-group/QUEST}} \citep{Guarneri2025}, a variational autoencoder (VAE) trained on cleaned the SDSS DR16 quasar catalog (DR16Q) spectra \citep{Lyke2020}. Its latent variables capture spectral diversity in the training sample, including variations in continuum slopes and emission-line properties. The simulated spectra span \(4.5 \leq z < 6.5\) and \(-30 \lesssim M_{1450} \lesssim -23\), with grid spacings of \(\Delta z = 0.05\) and \(\Delta M_{1450} = 0.125\) mag, yielding approximately 100 spectra per grid cell. We adopt the default prescription in \texttt{QUEST} for intergalactic-medium Lyman absorption.
In this default implementation, H I absorbers are sampled along random sightlines, and the resulting transmission, \(T(\lambda)=e^{-\tau(\lambda)}\), including Lyman-series and Lyman-continuum absorption, is applied to each redshifted spectrum before synthetic photometry is calculated.
Because the native spectral wavelength coverage is insufficient to encompass the observed-frame WISE bands at \(z\sim5\)--6, we extend the spectra beyond rest-frame \(5{,}400\,\text{\AA}\) using the mean quasar composite of \citet{Selsing2016}, which extends to approximately \(11{,}350\,\text{\AA}\). The QUEST and Selsing spectra are joined using a cosine-weighted blend over rest-frame \(4{,}500\)--\(5{,}400\,\text{\AA}\).


To construct realistic observing conditions for the simulated quasars, we build an environment catalog from the 568,188 real candidate sightlines across the LS DR9 footprint. We use this full catalog under the assumption that its distribution of observing conditions adequately represents the LS DR9--DESI DR1 overlap region. This assumption is motivated by the Legacy Surveys observing strategy, which uses repeated coverage and dynamic exposure-time adjustments to achieve approximately uniform depth \citep{Burleigh2020}.
The catalog records sky positions, brick IDs, Galactic reddening \(E(B-V)\), camera configurations, imaging depths, flux inverse variances, and near-infrared coverage. A brick ID identifies the Legacy Surveys sky tile, approximately \(0.25^\circ\times0.25^\circ\) in size, containing each source. We use these IDs to group sources when estimating local photometric uncertainties. Our forward model uses the imaging properties of each assigned sightline to incorporate the spatial variations that remain across the survey.

We determine \(J\)-band coverage by cross-matching the sightlines with the the UKIRT Hemisphere Survey (UHS; \citealt{Dye2018}), UKIDSS Large Area Survey (ULAS; \citealt{Lawrence2007}), and VISTA Hemisphere Survey (VHS; \citealt{McMahon2013}) footprints. For overlapping coverage, we adopt the survey associated with the matched catalog counterpart; otherwise, we prioritize UHS, followed by ULAS and VHS. Coverage indicates imaging availability rather than a detection of the simulated source. We randomly assign ten sightlines to each synthetic spectrum, generating 2,240,000 mock observations. Because these sightlines are drawn from the candidate catalog, their observing conditions are conditional on the candidate selection rather than representative of an area-weighted random sample of the usable sky; the survey area is therefore accounted for separately in the effective-volume calculation.

For each mock observation, we convolve the extended synthetic spectrum with the relevant filter transmission curves to obtain noiseless synthetic fluxes and magnitudes in the Legacy Surveys DR9 \(g_{\rm LS}\), \(r_{\rm LS}\), and \(z_{\rm LS}\) bands; the unWISE \(W1\) and \(W2\) bands; and the Pan-STARRS1 \(g_{\rm PS1}\), \(r_{\rm PS1}\), \(i_{\rm PS1}\), \(z_{\rm PS1}\), and \(y_{\rm PS1}\) bands (\citealt{Chambers2016}). For sightlines covered by the UHS or the ULAS, we additionally calculate synthetic \(J\)-band photometry using the the Wide Field Camera (WFCAM) \(J\)-band response (\citealt{Casali2007}). For sightlines covered by the VHS, we instead use the VISTA InfraRed CAMera (VIRCAM) \(J\)-band response (\citealt{Dalton2006}). No synthetic \(J\)-band photometry is generated for sightlines outside the UHS, ULAS, and VHS footprints.

We then add photometric noise separately for each survey and band:
\begin{enumerate}
    \item \textbf{Pan-STARRS1 $g,r,i,z,y$ band.}
    We use the PS1 DR2-calibrated forward error model implemented in \texttt{QUEST} to generate noisy fluxes, photometric uncertainties, and signal-to-noise ratios at the simulated source brightness.
    
    \item \textbf{Legacy Surveys $g,r,z$ and unWISE $W1/W2$ band.}
    We estimate flux noise from real candidate sightlines. In each band, we use the catalogued fluxes, Galactic extinction, and inverse variances to recover reddened fluxes and their S/N values. For each brick, we fit \({\rm S/N}=aF_{\rm red}\) and derive the \(3\sigma\) flux limit, \(F_{3\sigma,\rm red}=3/a\), adopting \(\sigma_{F,\rm red}=F_{3\sigma,\rm red}/3\). Gaussian noise is then added to each simulated flux in the reddened-flux convention, before converting the noisy fluxes and uncertainties to the dereddened convention. For bricks with insufficient candidate sources, we estimate the noise using the 128 nearest sightlines.
    
    \item \textbf{Near-infrared \(J\) band.}
    For each covered sightline, we estimate the local point-source \(5\sigma\) depth, \(m_{5,J}\), for each survey and brick using real candidates with matched \(J\)-band measurements. For bricks with insufficient matches, we use nearby sources. We convert this depth to a flux, \(F_{5\sigma,J}\), in the same photometric convention as the simulated measurements and adopt \(\sigma_{F,J}=F_{5\sigma,J}/5\). Gaussian noise is added in flux space, yielding \(F_{J,\rm obs}=F_{J,\rm true}+\mathcal{N}(0,\sigma_{F,J})\), where \(F_{J,\rm true}\) is obtained by convolving the simulated spectrum with the corresponding \(J\)-band response. The Yang23 \(J\)-band color cuts are applied only to covered sightlines with simulated \({\rm S/N}(J)>3\); all other sightlines are retained without these cuts.
\end{enumerate}

A key challenge in estimating selection completeness is reproducing the aperture-flux features used by the Ye24-flux classifier. These features, particularly aperture flux ratios, encode source morphology and help distinguish point-like quasars from extended galaxies and imaging artifacts. our initial mock catalog contains only total broadband fluxes derived by convolving synthetic spectra with filter transmission curves, with no spatial information available to construct aperture fluxes. Since real aperture measurements depend on source properties, PSF, atmospheric seeing, and local background, reproducing them from first principles would require computationally expensive pixel-level simulations for millions of sources. We therefore adopt an empirical, catalog-level approach to reconstruct these features.

Specifically, we reconstruct 34 aperture-flux measurements across the \(g\), \(r\), \(z\), \(W1\), and \(W2\) bands. For each aperture \(j\), we model the expected aperture flux as a function of the observed total flux and PSF size, \(\widehat{F}_{{\rm Ap},j}(F_{\rm obs},{\rm PSF})\), and characterize deviations from this relation using real sources. We start with 568,188 sources in the observing-environment catalog and exclude 440 objects overlapping with the Ye24-flux training sample, leaving 567,748 candidates. Requiring valid measurements for all 34 aperture residuals further reduces the donor catalog to 564,232 sources.

For each simulated sightline, we select a donor from this catalog by matching 19 coordinates: 18 continuous variables comprising the total fluxes in \(g\), \(r\), \(z\), \(W1\), and \(W2\); the optical PSF sizes in \(g\), \(r\), and \(z\); and the \texttt{psfdepth} and \texttt{fracflux} values in all five bands; plus the maximum \texttt{apflux\_masked} fraction across the 24 optical apertures (eight per band in \(g\), \(r\), and \(z\)). The donor catalog is drawn from the Ye24 candidate sample, excluding the classifier's training objects, but is not restricted to sources with \(p_{\rm high-z}>0.75\). We then transfer the donor's full 34-dimensional standardized residual vector to the simulated source:
\begin{equation}
F_{{\rm Ap},j}^{\rm sim}
=
\widehat{F}_{{\rm Ap},j}
\left(F_{\rm obs}^{\rm sim},{\rm PSF}^{\rm sim}\right)
+
\frac{Z_j^{\rm donor}}{\sqrt{I_j^{\rm target}}},
\end{equation}
where $Z_j^{\rm donor}$ is the donor's standardized residual and $I_j^{\rm target}$ is the target aperture-flux inverse variance. Using the complete residual vector from one donor preserves the observed correlations among aperture measurements across bands and aperture sizes.

To assess the sensitivity to donor choice, we generate three independent aperture-flux reconstructions for each simulated sightline, keeping all other simulated properties fixed. We validate the method using all confirmed high-redshift quasars in the classifier's training sample, replacing their observed aperture fluxes with donor-based reconstructions and comparing the resulting classification pass rates. For each simulated sightline, the selection probability is estimated as the fraction of the three realizations satisfying \(p_{\rm high-z}>0.75\). The pass rate is \(38.62\%\) with reconstructed aperture fluxes, compared with \(43.83\%\) using the original measurements. This small difference suggests that aperture-flux reconstruction introduces only a minor systematic uncertainty into the derived QLF.

Combining the simulated SEDs, sightline-dependent observing conditions, and reconstructed aperture fluxes, we construct a mock catalog containing all photometric features required by the Ye24-flux classifier. For each source, we generate noisy fluxes, uncertainties, and signal-to-noise ratios in the PS1 (\(g_{\rm PS1}\), \(r_{\rm PS1}\), \(i_{\rm PS1}\), \(z_{\rm PS1}\), and \(y_{\rm PS1}\)), LS DR9 (\(g_{\rm LS}\), \(r_{\rm LS}\), and \(z_{\rm LS}\)), and unWISE (\(W1\) and \(W2\)) bands. For sightlines with near-infrared coverage, we also generate \(J\)-band measurements using the WFCAM response for UHS/ULAS or the VIRCAM response for VHS.

\subsection{Completeness Correction}
\label{sec:Survey Completeness}

We account for incompleteness in both photometric selection and spectroscopic observations through two correction factors, \(\mathrm{Corr1}\) and \(\mathrm{Corr2}\), respectively. The former is derived from the photometric completeness, \(C_{\rm phot}(M_{1450},z)\), which describes the probability that a quasar enters the joint Ye24-flux $+$ Yang23 sample, while the latter accounts for the magnitude-dependent spectroscopic completeness, \(C_{\rm spec}(m_z)\), of obtaining a reliable DESI main-dark spectrum. For each simulated quasar passing the photometric selection, these corrections are combined to obtain the final completeness, \(C_{\rm final}(M_{1450},z)\), used in the effective-volume calculation. The derivation of the two completeness functions is described in Sections~\ref{sec:Selection Function} and \ref{sec:Spectroscopic Completeness}, respectively.

\begin{figure*}[!ht]
\centering
\includegraphics[width=.99\linewidth]{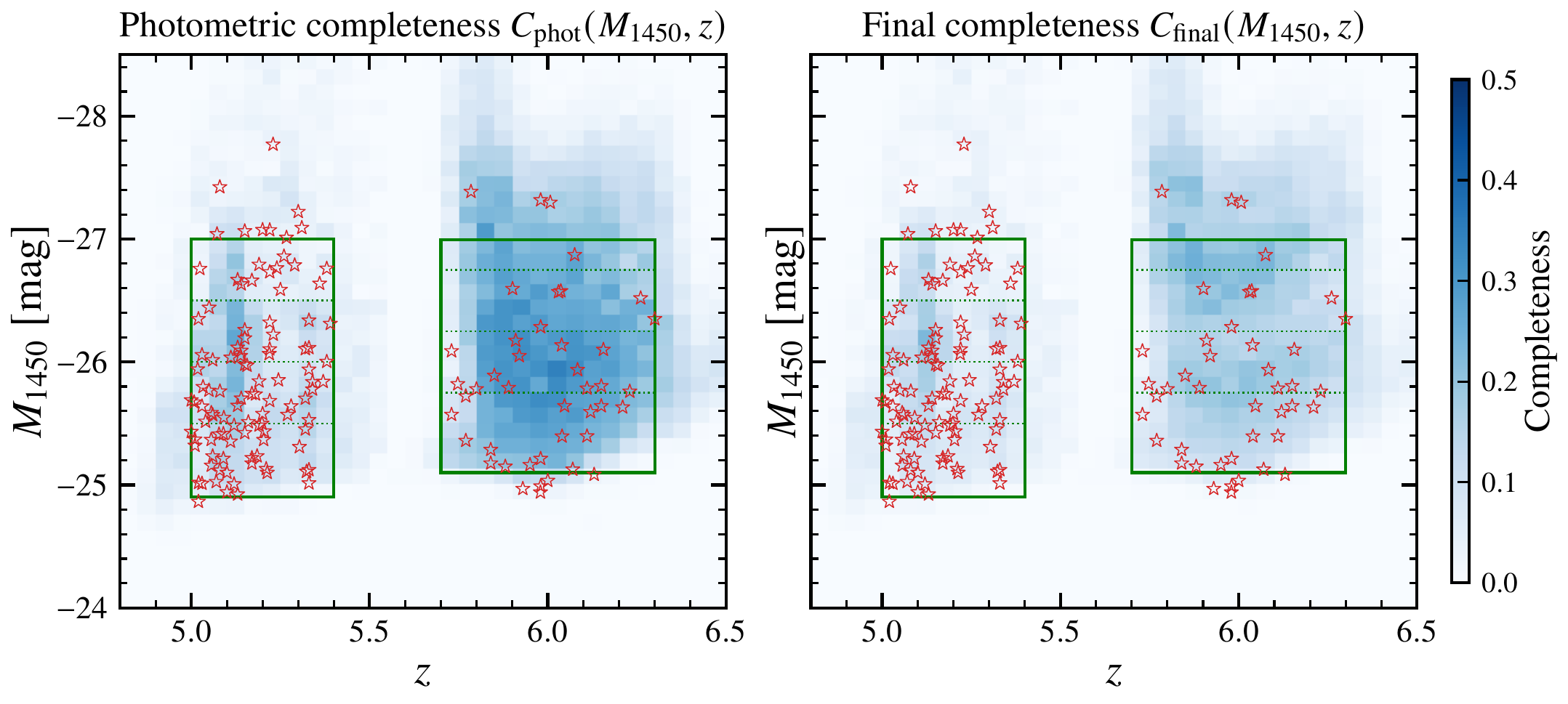}
\caption{
Selection functions for the Ye24-flux $+$ Yang23 sample. The left panel shows the photometric completeness, \(C_{\rm phot}(M_{1450},z)\), obtained by applying the Ye24-flux model and the corresponding Yang23 Z5 and Z6 branch criteria to the simulated quasars. The right panel shows the final completeness, \(C_{\rm final}(M_{1450},z)\), after including the magnitude-dependent spectroscopic completeness, \(C_{\rm spec}(m_{z,\rm dered})\). The red open stars mark visually confirmed high-redshift quasars with reliable DESI main-dark spectra. The green rectangles indicate the redshift--magnitude regions adopted for the QLF measurements, and the dotted horizontal lines show the adopted \(M_{1450}\) bins.
}
\label{fig:selection}
\end{figure*}

\subsubsection{Photometric Selection Function}
\label{sec:Selection Function}

We estimate the photometric completeness, \(C_{\rm phot}(M_{1450},z)\), using the simulated quasar catalog described in Section~\ref{sec:Simulated High-redshift Quasars}. In each \((M_{1450},z)\) grid cell, we apply the same photometric preselection as for the observed sample, including the LS \(z\)-band magnitude limits and required photometric coverage, followed by the Ye24-flux classification and the corresponding Yang23 color cuts (Section~\ref{sec:color_selection}). 
We define \(C_{\rm phot}\) as the fraction of simulated quasars in each cell that pass the combined selection.

The resulting completeness map is shown in the left panel of Figure~\ref{fig:selection}, and the completeness integrated over each magnitude bin gives the corresponding \(\mathrm{Corr1}\). Three features are noteworthy. First, completeness is generally lower for the Z5 branch, which requires a significant PS1 \(i\)-band detection and relatively restrictive \(r-i\) and \(i-z\) color cuts. Photometric noise, combined with increasing Ly\(\alpha\)-forest absorption in the \(r\) band, can scatter quasars across these boundaries. In contrast, the Z6 selection targets \(i\)-band dropouts and relies on redder \(z\)-, \(y\)-, and WISE-band measurements to distinguish quasars from contaminants. Second, completeness decreases toward the bright end (\(M_{1450}\lesssim-28\)), potentially due to the limited representation of extremely luminous quasars in the classifier's training sample. Third, a pronounced completeness gap at \(5.4<z<5.7\) reflects the exclusion of this interval from the Yang23 selection, where quasar colors strongly overlap with those of Galactic M dwarfs.

The right panel of Figure~\ref{fig:selection} shows the final selection function, \(C_{\rm final}(M_{1450},z)\), which combines the photometric completeness, \(C_{\rm phot}(M_{1450},z)\), with the magnitude-dependent spectroscopic completeness, \(C_{\rm spec}(m_z)\), discussed below. 
Green rectangles mark the \(M_{1450}\)--\(z\) regions adopted for the QLF measurements, and dotted horizontal lines indicate the \(M_{1450}\) bin boundaries. The adopted bin intervals are listed in Table~\ref{tab:final_qlfs}. The brightest bin at \(z\sim6\) contains a single quasar. Following \citet{Yang2016}, we center this bin on the quasar's \(M_{1450}\), giving a bin width of approximately 0.25 mag.
We choose the bins to maintain a volume-weighted photometric completeness of \(\langle C_{\rm phot}\rangle_V\gtrsim0.10\) where possible. Most bins meet this criterion, with two exceptions in the \(z\sim5.2\) sample. The faintest bin has a completeness of 0.097 and is retained to extend the measurement to lower luminosities. The brightest bin has a lower completeness of 0.072 and a relatively small effective volume. Its inferred number density is therefore more sensitive to selection-function uncertainties, particularly because underestimating the completeness would overestimate the QLF. We retain this measurement but interpret it with caution.

\subsubsection{Spectroscopic Completeness}
\label{sec:Spectroscopic Completeness}

\begin{figure*}[ht!]
\centering
\includegraphics[width=.98\linewidth]{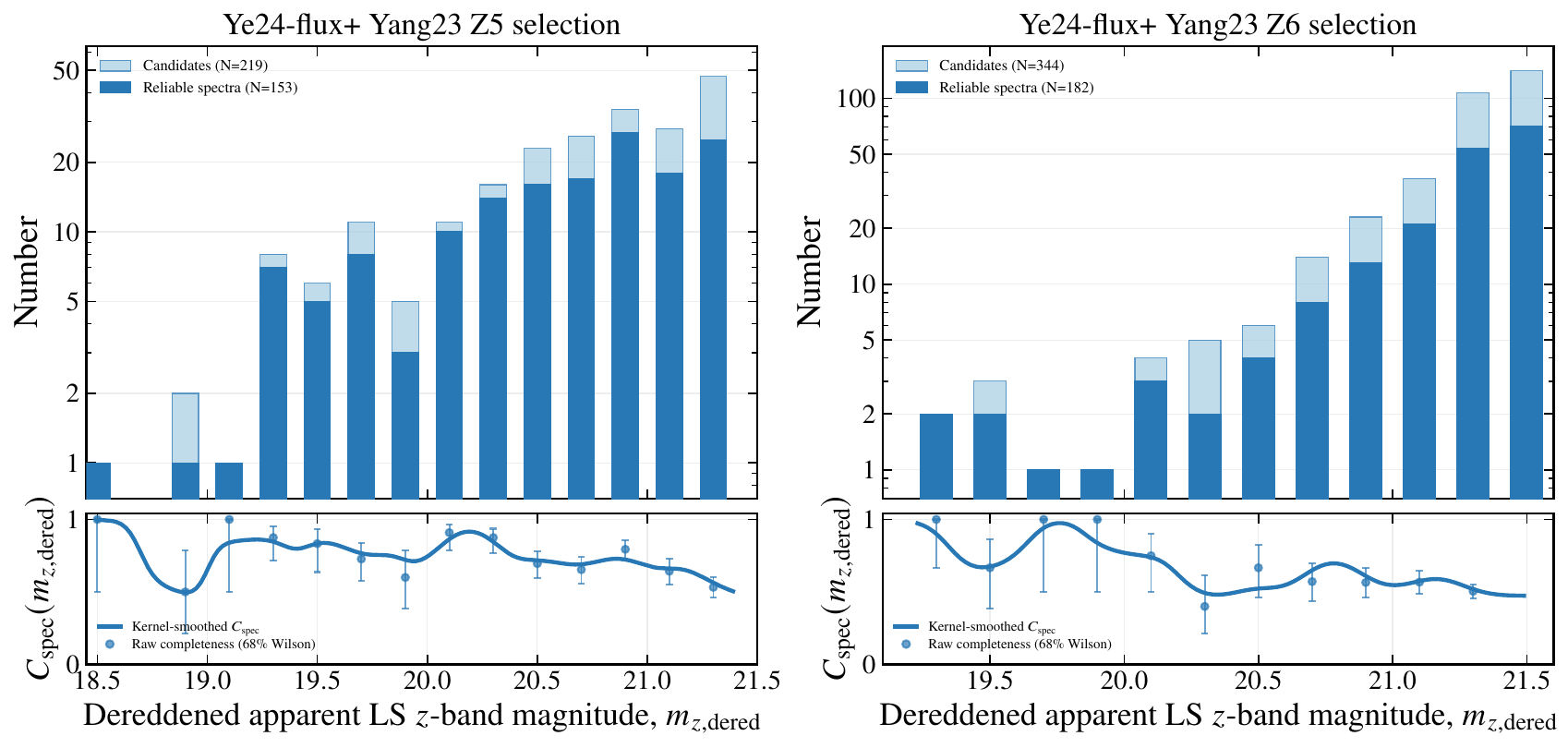}
\caption{ Spectroscopic completeness as a function of dereddened LS \(z\)-band magnitude, \(m_{z}\), for the Ye24-flux $+$ Yang23 candidate samples within the DESI main-dark \(\cap\) DR9 usable footprint. The left and right panels show the Z5 and Z6 branches, respectively. Upper panels: light- and dark-blue histograms show the photometric candidates and those with reliable DESI main-dark spectra, respectively. Lower panels: blue points show the raw completeness in 0.2-mag bins with 68\% Wilson intervals, while the solid curves show the Gaussian-kernel estimates adopted in the effective-volume calculation.
}
\label{fig:Psp_mz}
\end{figure*}

We estimate the spectroscopic completeness directly from the photometric parent sample used in the QLF analysis, comprising candidates that satisfy the joint Ye24-flux $+$ Yang23 selection within the intersection of the DESI DR1 main-dark tile footprint and the usable LS DR9 imaging footprint. Unlike the photometric completeness, which can be evaluated as a function of both \(M_{1450}\) and redshift using the simulated quasar sample, the limited number of spectroscopic sources does not support a robust characterization of spectroscopic completeness in both apparent magnitude and redshift. We therefore estimate it solely as a function of the observed \(z\)-band magnitude, \(C_{\rm spec}(m_z)\), separately for the two redshift branches:
\begin{equation}
C_{\rm spec}(m_{z})
=
\frac{N_{\rm reliable}(m_{z})}
     {N_{\rm cand}(m_{z})},
\label{eq:Psp}
\end{equation}
Here, \(N_{\rm cand}\) and \(N_{\rm reliable}\) denote the numbers of photometrically selected candidates and those with reliable DESI main-dark spectra, respectively, as functions of the dereddened LS \(z\)-band magnitude, \(m_z\). Thus, \(C_{\rm spec}\) represents the fraction of photometrically selected candidates yielding reliable spectroscopic measurements.  We estimate \(C_{\rm spec}(m_z)\) using a Gaussian-kernel ratio estimator with a bandwidth of 0.10 mag. Figure~\ref{fig:Psp_mz} shows the underlying magnitude distributions and the resulting completeness, together with raw estimates in 0.2-mag bins and their 68\% Wilson confidence intervals.

In addition, we assess the sensitivity of the adopted one-dimensional correction to additional measured candidate properties in Appendix~\ref{app:spec-representativeness}. A cross-validated multivariable coverage model incorporating the Ye24-flux score, photometric and imaging properties, sky position, and near-infrared-coverage indicators yields no substantial improvement in predicting reliable-spectrum coverage beyond \(m_z\). After H\'ajek normalization, replacing the adopted magnitude-only correction with the multivariable model changes the corrected QSO counts by less than \(0.05\) dex in every QLF bin containing more than one quasar. We therefore retain \(C_{\rm spec}(m_z)\) as the adopted correction.

To account for spectroscopic incompleteness in the effective-volume calculation, we weight each simulated quasar that passes the joint photometric selection by its spectroscopic completeness, \(C_{\rm spec}(m_z)\). The final selection function is thus given by
\begin{equation}
C_{\rm final}(M_{1450},z)
=
\frac{1}{N_{\rm sim}}
\sum_{i=1}^{N_{\rm sim}}
I_{{\rm phot},i}\,
C_{\rm spec}(m_{z,i}),
\label{eq:pfinal}
\end{equation}
where \(N_{\rm sim}\) is the total number of simulated quasars in the corresponding \((M_{1450},z)\) grid cell, and \(I_{{\rm phot},i}\) is an indicator function equal to 1 if simulated quasar \(i\) passes the joint photometric selection and 0 otherwise. This formulation combines the effects of photometric and spectroscopic completeness into a single selection function.

\section{THE UV LUMINOSITY FUNCTION} \label{sec:qlf}

\subsection{Binned QLFs} \label{sec:Binned QLF}


We measure the binned QLF using an effective-volume estimator, equivalent to the binned \(1/V_a\) method \citep{Schmidt1968,Avni1980}. The final QLF samples contain 95 and 35 visually confirmed quasars with reliable DESI main-dark spectra at \(5.0\leq z\leq5.4\) and \(5.7\leq z\leq6.3\), respectively, within the adopted \(M_{1450}\) bins listed in Table~\ref{tab:final_qlfs}. We adopt the joint DESI DR1 main-dark and usable LS DR9 imaging footprint, with an effective area of \(\Omega\approx9255\,{\rm deg}^2\). For each absolute-magnitude bin, we independently calculate the geometric survey volume, the volume accessible after photometric selection, and the final effective volume after accounting for both photometric-selection and spectroscopic incompleteness, as follows:

\begin{align}
 V_{{\rm geom}} &=
 \int_{\Delta M}dM\int_{\Delta z}dz\int_{\Omega}d\Omega\,
 \frac{dV_{\rm c}}{dz\,d\Omega}, \\
 V_{{\rm phot}} &=
 \int_{\Delta M}dM\int_{\Delta z}dz\int_{\Omega}d\Omega\,
 \frac{dV_{\rm c}}{dz\,d\Omega}\,
 C_{\rm phot}(M_{1450},z), \\
 V_{{\rm eff}} &=
 \int_{\Delta M}dM\int_{\Delta z}dz\int_{\Omega}d\Omega\,
 \frac{dV_{\rm c}}{dz\,d\Omega}\,
 C_{\rm final}(M_{1450},z).
\end{align}
Here, $C_{\rm phot}$ describes the joint photometric selection and $C_{\rm final}$ additionally includes the magnitude-dependent spectroscopic completeness $C_{\rm spec}(m_z)$. The integrals are evaluated numerically over the simulated $(M_{1450},z)$ selection-function grid.

For reference, we express the two volume corrections as
\begin{equation}
 {\rm Corr1}=\frac{V_{{\rm geom}}}{V_{{\rm phot}}},
 \qquad
 {\rm Corr2}=\frac{V_{{\rm phot}}}{V_{{\rm eff}}}.
\end{equation}
Their product is the total volume correction,
\begin{equation}
 {\rm Corr1} \times {\rm Corr2}
 =
 \frac{V_{{\rm geom}}}{V_{{\rm eff}}}.
\end{equation}
Thus, if $N_{{\rm obs}}$ is the observed number of quasars in magnitude bin $b$ from the final sample defined in the preceding sections (Table~\ref{tab:sample_selection}), the corrected count and binned QLF are
\begin{align}
 N_{{\rm corr}}
 &=
 N_{{\rm obs}}\times{\rm Corr1}\times{\rm Corr2},\\
 \Phi
 &=
 \frac{N_{{\rm obs}}}{V_{{\rm eff}}}
 =
 \frac{N_{{\rm corr}}}{V_{{\rm geom}}}.
 \label{eq:binned_qlf}
\end{align}

\begin{figure*}[ht!]
    \centering
    \includegraphics[width=.49\linewidth]{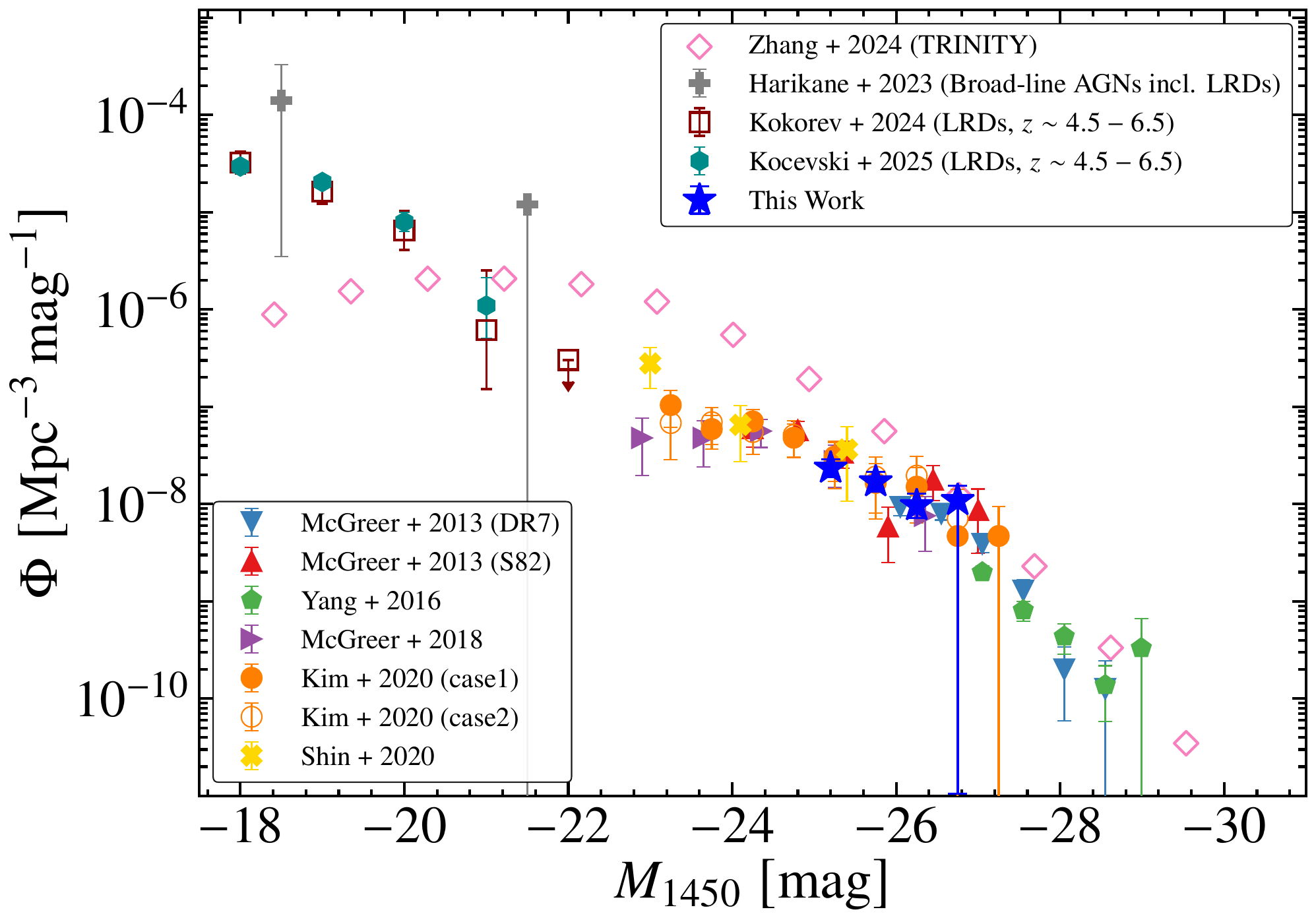}
    \includegraphics[width=.49\linewidth]{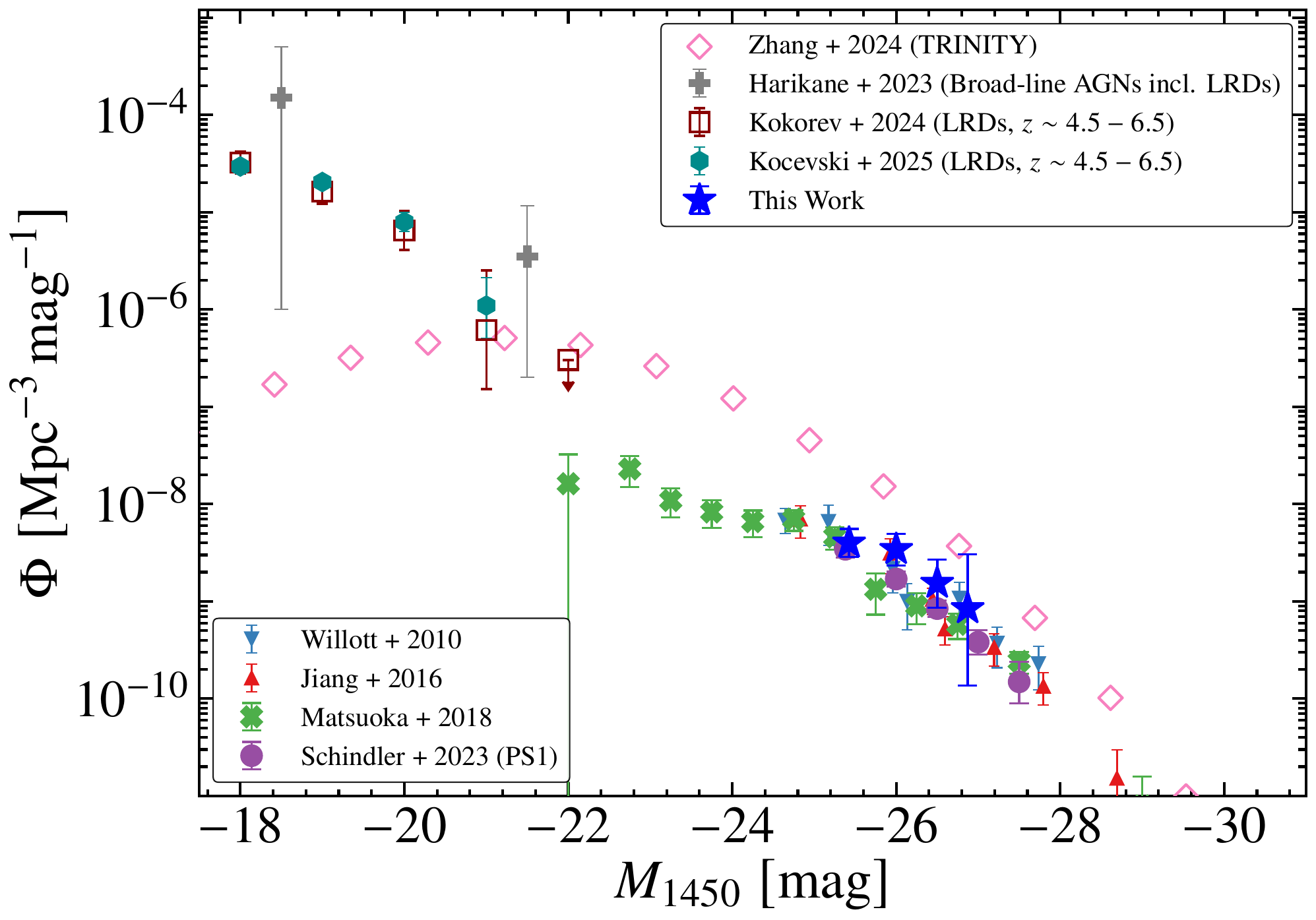}
    \caption{ Final binned QLFs at $5.0\leq z\leq5.4$ (left) and $5.7\leq z\leq6.3$ (right). Blue stars show our completeness-corrected
    measurements, with partially propagated 68\% uncertainties.
    Other symbols represent previous QLF measurements at \(z\sim5\), including the Sloan Digital Sky Survey (SDSS) Data Release~7 (DR7) and Stripe~82 (S82) samples of \citet{McGreer2013}, as well as the measurements of \citet{Yang2016,McGreer2018,Kim2020,Shin2020}; those at \(z\sim6\) are from \citet{willott2010canada,jiang2016final,Matsuoka2018,Schindler2023}. We also show the TRINITY prediction \citep{Zhang2024} and AGN/LRD luminosity functions \citep{Harikane2023,Kokorev2024,Kocevski2025}. The downward extension of the brightest blue point in the left panel flags low photometric completeness (\(<10\%\)), rather than a one-sided confidence interval.
    }
    \label{fig:BinnedQLF}
\end{figure*}

We calculate statistical count uncertainties using the 68\% Wilson confidence intervals for Poisson-distributed counts. To propagate the uncertainty in \(C_{\rm spec}(m_z)\), we bootstrap-refit the spectroscopic-completeness relation and recompute the effective volumes and QLF. The resulting uncertainty intervals also account for finite simulated-sample fluctuations, variations among the three aperture-flux realizations used in the Ye24-flux selection calculation, uncertainty in the usable LS DR9 survey area, and migration between \(M_{1450}\) bins due to redshift and \(K\)-correction uncertainties. The resulting QLF measurements are presented in Table~\ref{tab:final_qlfs} and Figure~\ref{fig:BinnedQLF}.

These uncertainty intervals capture only the major component of the total error budget and do not fully account for potential systematic uncertainties associated with the intrinsic quasar SEDs, IGM absorption, the empirical imaging-noise prescription, and aperture fluxes reconstruction. These unquantified systematics may further affect the inferred QLF and should be borne in mind when interpreting our results.

\begin{table*}[ht!]
\centering
\small
\setlength{\tabcolsep}{5pt}
\begin{tabular}{ccccccc}
\hline
\(M_{1450}\) & \(N_{\rm obs}\) & \(N_{\rm corr}\) & Corr1 & Corr2
& \(\log_{10}\Phi\) & \(\Phi\) \\
{[mag]} & & & & &
{[\(\rm Mpc^{-3}\rm mag^{-1}\)]} &
{[\(10^{-9}\) \(\rm Mpc^{-3}\rm mag^{-1}\)]} \\
\hline
\multicolumn{7}{c}{\textbf{\(z\sim5.2\): Ye24-flux \(+\) Yang23 \emph{Z5 branch}}} \\
\hline
-26.75  & 12 & 206.29 & 13.95 & 1.23 & \(-7.962\,^{+0.154}_{-0.159}\) & \(10.91\,^{+4.63}_{-3.34}\) \\
-26.25  & 19 & 182.68 & 7.75  & 1.24 & \(-8.015\,^{+0.123}_{-0.126}\) & \(9.66\,^{+3.17}_{-2.43}\) \\
-25.75  & 30 & 321.37 & 7.81  & 1.37 & \(-7.770\,^{+0.100}_{-0.101}\) & \(17.00\,^{+4.41}_{-3.54}\) \\
-25.20  & 34 & 532.44 & 10.28 & 1.52 & \(-7.629\,^{+0.092}_{-0.093}\) & \(23.47\,^{+5.51}_{-4.50}\) \\
\hline
\multicolumn{7}{c}{\textbf{\(z\sim6.0\): Ye24-flux \(+\) Yang23 \emph{Z6 branch}}} \\
\hline
-26.871 & 1  & 10.63  & 9.25 & 1.15 & \(-9.074\,^{+0.559}_{-0.790}\) & \(0.844\,^{+2.210}_{-0.707}\) \\
-26.500 & 6  & 39.92  & 4.39 & 1.52 & \(-8.813\,^{+0.241}_{-0.254}\) & \(1.54\,^{+1.14}_{-0.68}\) \\
-26.000 & 13 & 88.86  & 3.99 & 1.71 & \(-8.465\,^{+0.160}_{-0.164}\) & \(3.43\,^{+1.52}_{-1.08}\) \\
-25.425 & 15 & 134.61 & 4.98 & 1.80 & \(-8.399\,^{+0.144}_{-0.147}\) & \(3.99\,^{+1.57}_{-1.15}\) \\
\hline
\end{tabular}
\caption{ Final binned QLFs at \(5.0\leq z\leq5.4\) and \(5.7\leq z\leq6.3\), based on the Ye24-flux and corresponding Yang23 selections within the DESI main-dark \(\cap\) DR9-usable footprint. Corr1 and Corr2 correct for photometric and spectroscopic incompleteness, respectively, with \(N_{\rm corr}=N_{\rm obs}\times \mathrm{Corr1}\times \mathrm{Corr2}\). The volume-weighted photometric completeness is \(\langle C_{\rm phot}\rangle_V=1/\mathrm{Corr1}\). The brightest \(z\sim5.2\) bin has particularly low completeness (0.072) and is more sensitive to selection-function uncertainties. Quoted uncertainties are partially propagated 68\% intervals, including counting, spectroscopic completeness, finite-simulation, survey-area, and \(M_{1450}\)-migration uncertainties, but excluding an independently calibrated aperture-model systematic. 
The high-redshift quasars used to calculate the QLF are listed in Appendix~\ref{app:qlf-objects}.
}
\label{tab:final_qlfs}
\end{table*}

\subsection{Comparison of QLFs with Previous Work}

Figure~\ref{fig:BinnedQLF} compares our QLF measurements at \(z\sim5.2\) with previous determinations over \(4.7\leq z<5.4\) \citep{McGreer2013,McGreer2018,Kim2020,Shin2020}. Overall, our measurements are broadly consistent with previous results across the sampled luminosity range, although some differences are apparent. The inferred space density increases from \(\Phi=(10.9^{+4.6}_{-3.3})\times10^{-9}\,{\rm Mpc^{-3}\,mag^{-1}}\) at \(M_{1450}\sim-26.75\) to \((23.5^{+5.5}_{-4.5})\times10^{-9}\,{\rm Mpc^{-3}\,mag^{-1}}\) at \(M_{1450}\sim-25.2\). The brightest bin is less secure because its volume-weighted photometric completeness is below 10\%, making it particularly sensitive to selection-function uncertainties. Comparisons with previous studies also require caution because our redshift interval (\(5.0\leq z\leq5.4\)) is narrower than those adopted in earlier work. Given the evolution of the QLF across these redshifts, a universal multiplicative rescaling cannot reliably account for these differences. We therefore present the measurements alongside previous results without attempting to rescale them to a common redshift interval.

At \(z\sim6.0\), using the redshift interval \(5.7\leq z\leq6.3\), our QLF measurements are broadly consistent with the range spanned by previous determinations \citep{willott2010canada,jiang2016final,Matsuoka2018,Schindler2023}, although some differences emerge across the luminosity range. The inferred space density increases from \((0.844^{+2.210}_{-0.707})\times10^{-9}\,{\rm Mpc^{-3}\,mag^{-1}}\) at \(M_{1450}\sim-26.87\) to \((3.99^{+1.57}_{-1.15})\times10^{-9}\,{\rm Mpc^{-3}\,mag^{-1}}\) at \(M_{1450}\sim-25.43\). The brightest bin contains one quasar and consequently has a large, asymmetric uncertainty. While our measurements broadly agree with previous QLF determinations at \(z\sim6\), we find moderately higher space densities in the two intermediate-luminosity bins, exceeding some earlier color-selected estimates by factors of approximately \(1.5\)--\(2\). 
These differences may arise from variations in sample definition, redshift interval, and completeness modelling among studies. Because the final sample in this work is required to satisfy both the Ye24-flux and Yang23 selection criteria, the present comparison does not by itself isolate an incremental recovery enabled by the ML classifier. The differences should therefore be interpreted in light of the associated uncertainties and do not necessarily indicate a systematic offset across the full luminosity range. The control QLFs adopting color-cuts only of Yang23 are shown in Appendix~\ref{app:yang23-only-control}.

A comparison with the LRD LFs reveals an intriguing redshift-dependent connection between the two populations. At \(z\sim5\), the measured LRD number densities \citep[e.g.,][]{Harikane2023, Kokorev2024, Kocevski2025} are broadly consistent with an extrapolation of the conventional QLF toward fainter luminosities, suggesting a possible evolutionary link between LRDs and quasars. At \(z\sim6\), however, the LRD number densities are substantially higher than the extrapolated QLF, indicating that LRDs may constitute an additional population of rapidly growing, potentially obscured black holes during an earlier evolutionary phase. This redshift-dependent contrast may offer clues to the evolutionary connection between LRDs and the broader quasar population, although differences in sample selection and LF determination should be taken into account.

To compare our measurements with theoretical expectations, we adopt predictions from the TRINITY model \citep{Zhang2023, Zhang2024}, which provides a self-consistent framework for the cosmic evolution of supermassive black hole growth. Since TRINITY predicts the total bolometric QLF, we convert it to an unobscured UV QLF using the bolometric relation $L_{\rm bol}=4.2,\nu L_{\nu}(1450,{\rm \AA})$ \citep{Runnoe2012} together with a luminosity-dependent obscuration correction. The unobscured Type I quasar population is obtained by applying a factor of $1-F_{\rm obs}(L_X)$, where the X-ray luminosity $L_X$ is calculated using the bolometric correction from \citet{Ueda2014}:

\begin{equation}
L_X=\frac{L_{\rm bol}}{k_{\rm bol}(L_{\rm bol})},
\end{equation}
where
\begin{equation}
k_{\rm bol}(L_{\rm bol}) =
10.83\left(\frac{L_{\rm bol}}{10^{10}L_\odot}\right)^{0.28}
+
6.08\left(\frac{L_{\rm bol}}{10^{10}L_\odot}\right)^{-0.020}.
\end{equation}
We then apply the luminosity-dependent obscuration fraction from \citet{Merloni2014}:
\begin{equation}
F_{\rm obs}(L_X)=0.56+\frac{1}{\pi}
\arctan\left(\frac{43.89-\log L_X}{0.46}\right).
\end{equation}
then the resulting unobscured QLF is obtained by multiplying the total TRINITY QLF by the corresponding unobscured fraction, $1-F_{\rm obs}(L_X)$. Although TRINITY does not explicitly provide QLF predictions at $z=5$, it provides predictions at $z=4$ and $z=6$. We therefore estimate the expected unobscured QLF at $z\sim5.0$ by taking the average of the luminosity functions predicted at these two redshifts.

At \(z\sim6\), the unobscured UV QLF derived from the TRINITY bolometric prediction lies systematically above our measurements by factors of approximately \(3.5\)–\(6.3\) across the luminosity range probed (Figure~\ref{fig:BinnedQLF}). Several factors may contribute to this discrepancy. The conversion of the TRINITY bolometric luminosity function into an unobscured UV QLF relies on assumptions about the bolometric correction and the luminosity-dependent obscured fraction, whose validity at \(z\sim6\) remains uncertain. On the observational side, uncertainties in the selection function, including the assumed quasar SEDs, IGM absorption, imaging noise, and aperture-flux reconstruction, may bias the inferred space densities. In particular, overestimating selection completeness would lead to an underestimate of the QLF. The discrepancy could also reflect residual incompleteness in the observed quasar census or limitations in current theoretical models of supermassive black hole growth and evolution. The present comparison does not allow us to distinguish among these possibilities or identify the dominant source of the offset.

\subsection{Additional Properties of High-redshift Quasars} \label{sec:properties}

Having established the QLF and its associated completeness corrections, we now examine the spectral properties of the spectroscopically confirmed high-redshift quasars in DESI DR1. These analyses provide additional context for the spectral diversity of the observed sample and assess properties relevant to the quasar SEDs adopted in our selection modeling, without altering the sample definition, completeness corrections, or QLF measurements. Specifically, we search for DLAs along individual quasar sightlines and characterize the distribution of rest-frame \(\mathrm{EW}(\mathrm{Ly}\alpha+\mathrm{N\,V})\), comparing the observed quasars with the simulated population where appropriate.

\subsubsection{DLAs} \label{sec:DLAs}

Damped Ly\(\alpha\) absorbers (DLAs) are characterized by neutral hydrogen column densities of \(\log (N_{\mathrm{HI}}/\mathrm{cm}^{-2})\geq20.3\) \citep{Wolfe2005}. Their high column densities produce prominent Ly\(\alpha\) absorption troughs, often accompanied by metal absorption lines such as S\,II \(\lambda1253\), O\,I \(\lambda1302\), C\,II \(\lambda1334\), C\,IV \(\lambda\lambda1548,1550\), Fe\,II \(\lambda1608\), and Al\,II \(\lambda1670\). These spectral signatures make high-redshift quasars valuable probes of intervening neutral gas and its chemical enrichment across cosmic time.

\begin{figure}[ht!]
\includegraphics[width=.98\linewidth]{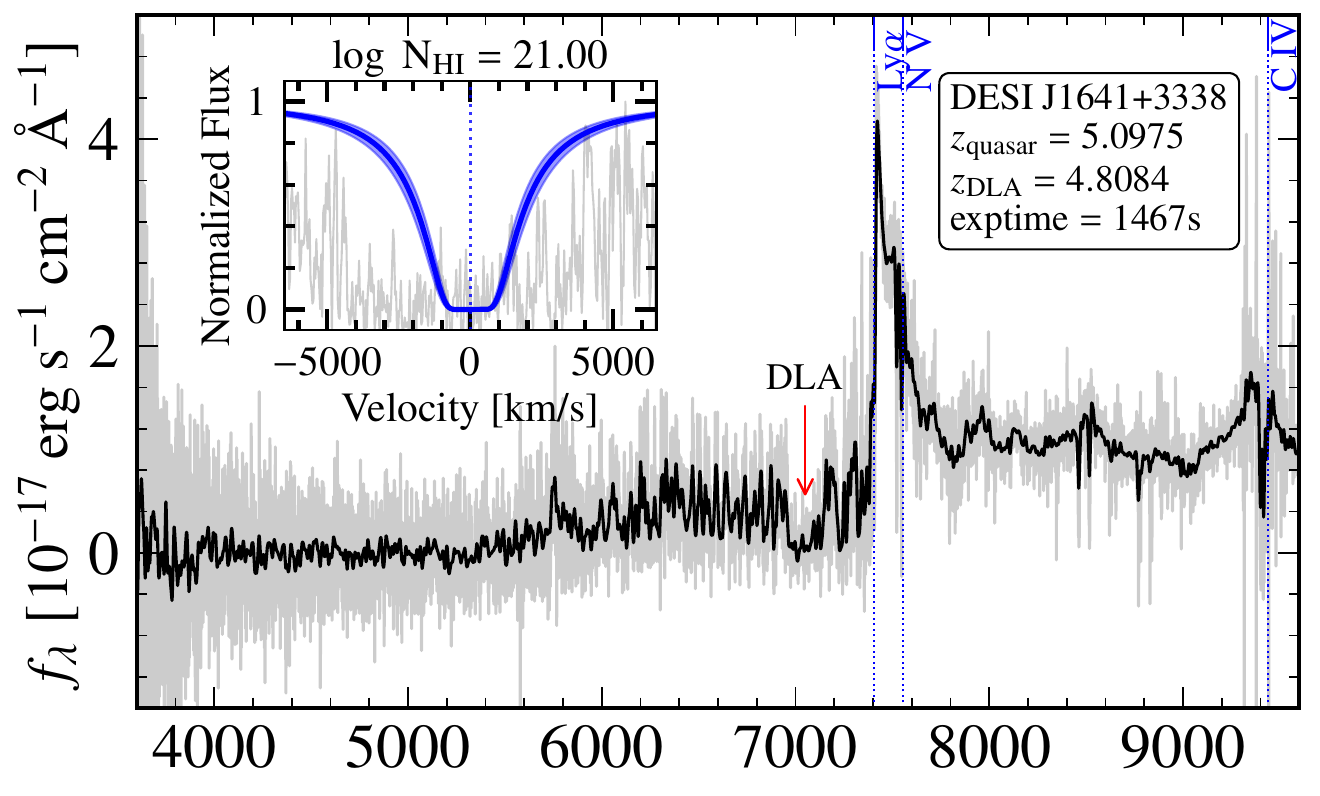}
\includegraphics[width=.98\linewidth]{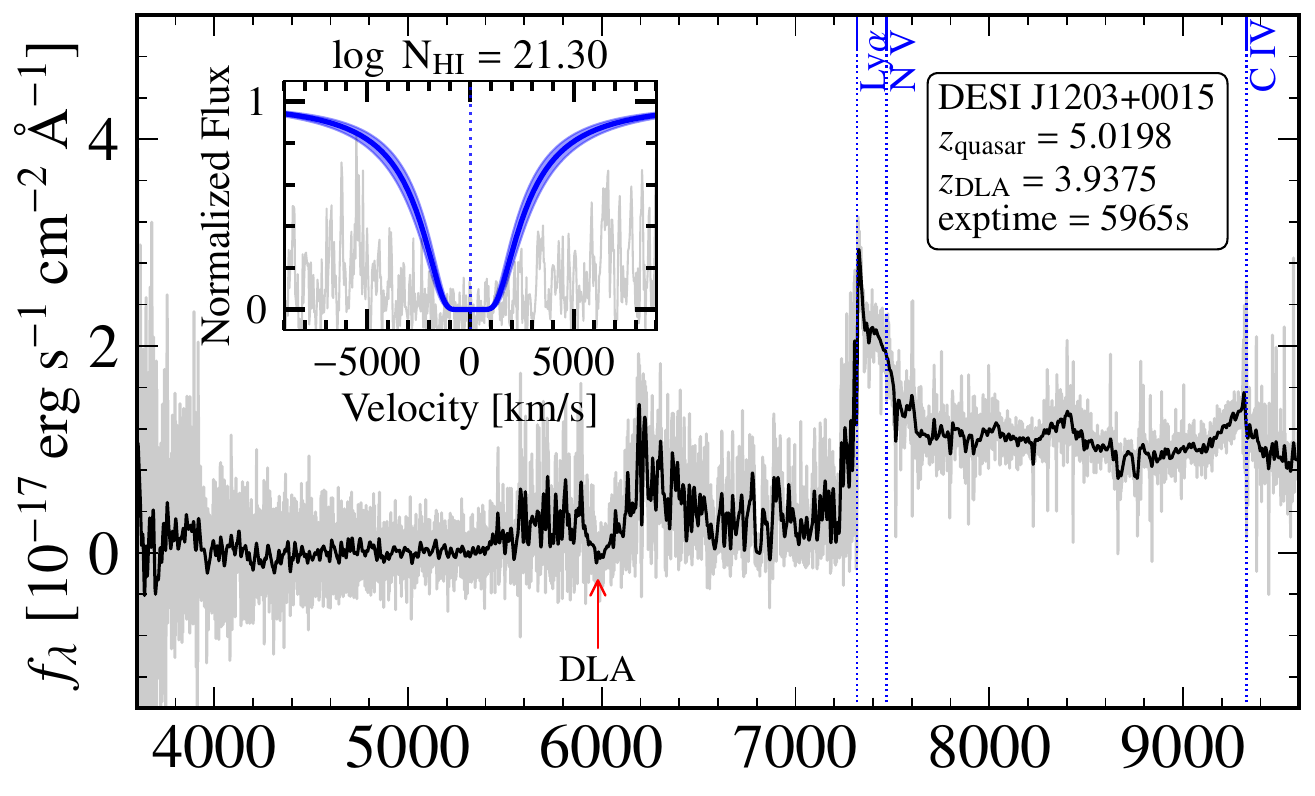}
\includegraphics[width=.98\linewidth]{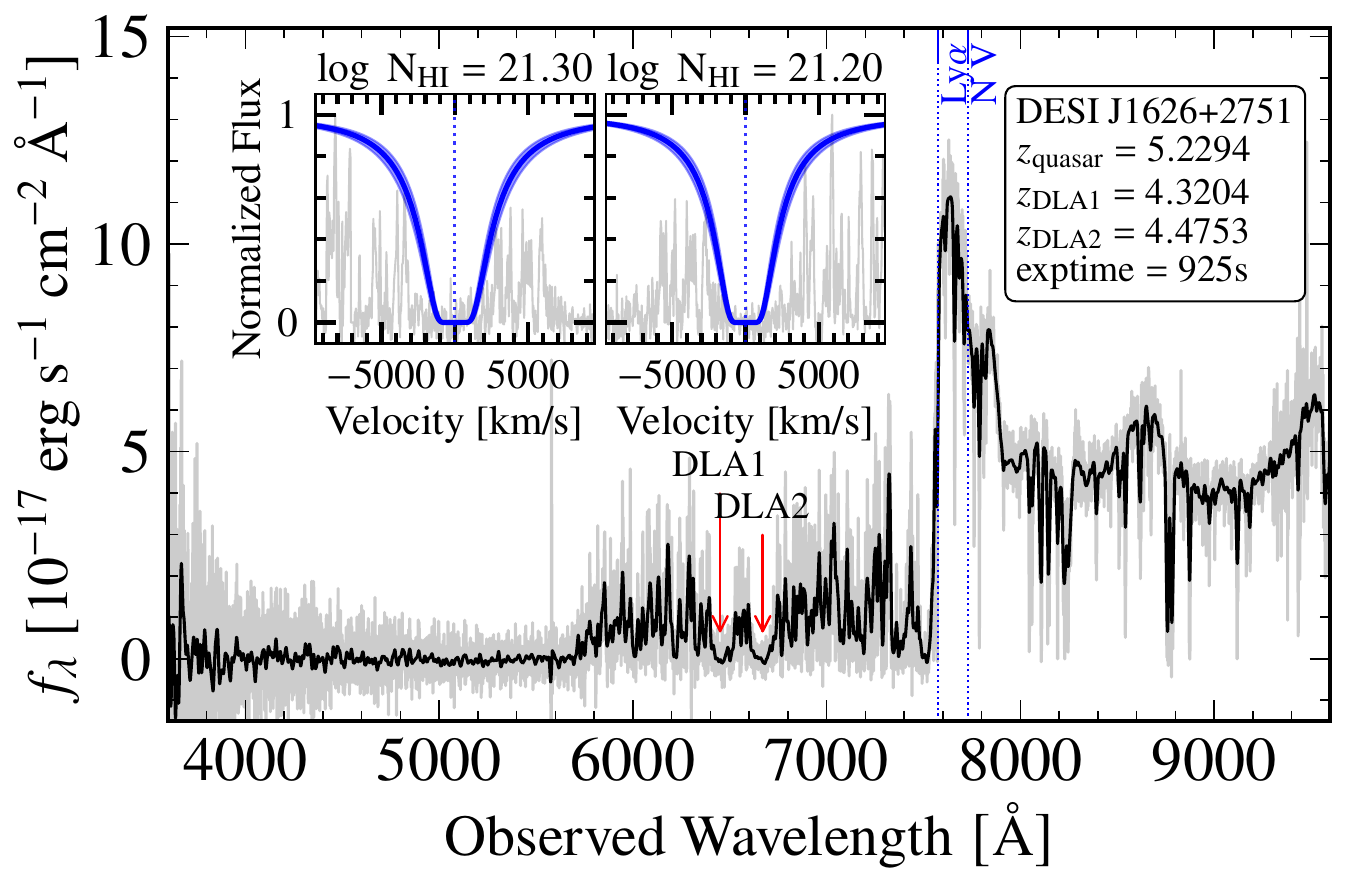}
\caption{Spectra of the three high-redshift quasars with DLAs detected. The symbols are the same as those in Figure \ref{fig:spectra_quasarI}. Red arrows mark the locations of the DLAs. Zoom-in insets display the DLAs with Voigt profile fitting, represented by the blue curve. The light blue-shaded regions indicate the 95\% confidence interval.} 
\label{fig:DLAs}
\end{figure}

Visual inspection of the 384 DESI DR1 quasar spectra at \(5.0\leq z\leq6.3\) identifies four highly plausible DLA systems along three quasar sightlines (Figure~\ref{fig:DLAs}). We determine the absorber redshifts using the associated metal absorption lines and estimate the H\,I column densities, \(N_{\rm HI}\), by fitting Voigt profiles to the Ly\(\alpha\) troughs, fixing the profile centroids at the redshifts inferred from low-ionization metal transitions. The column densities are adjusted manually to obtain the best fits, with the 95\% confidence intervals adopted as uncertainties. These estimates are subject to uncertainties from Ly\(\alpha\)-forest absorption and continuum placement \citep{Rafelski2012}. Although our sample is not designed for a statistically complete DLA census, these systems demonstrate its potential for studying intervening absorbers in the early Universe. We describe the three quasar sightlines and their associated DLA systems below.

$\textbf{DESI J164101.43+333846.25}$.  This quasar, previously reported by \cite{yang2023desi}, was observed by DESI with an exposure time of 1,467 s. It has a redshift of \(z_{\rm QSO}=5.0975\) and a \(z\)-band magnitude of 20.05, corresponding to an estimated UV absolute magnitude of \(M_{1450}=-26.21\). The top panel of Figure~\ref{fig:DLAs} shows its spectrum, in which we identify a DLA at \(z_{\rm DLA}=4.8084\), with a best-fitting neutral hydrogen column density of \(\log (N_{\mathrm{HI}}/\mathrm{cm}^{-2})=21.00\pm0.09\).

$\textbf{DESI J120343.46+001527.39}$. This newly identified quasar was observed by DESI with an exposure time of 5,965 s. It has a spectroscopic redshift of \(z_{\rm QSO}=5.0198\) and a \(z\)-band magnitude of 20.40, corresponding to an estimated UV absolute magnitude of \(M_{1450}=-25.79\). The middle panel of Figure~\ref{fig:DLAs} shows its spectrum, in which we identify a DLA at \(z_{\rm DLA}=3.9375\), with a best-fitting neutral hydrogen column density of \(\log (N_{\mathrm{HI}}/\mathrm{cm}^{-2})=21.30\pm0.09\).

$\textbf{DESI J162626.50+275132.47}$. This quasar, which exhibits two plausible DLA systems, was observed by DESI with an exposure time of 925 s. It has a spectroscopic redshift of \(z_{\rm QSO}=5.23\) and a \(z\)-band magnitude of 18.57, corresponding to an estimated UV absolute magnitude of \(M_{1450}=-27.97\). Its spectrum is shown in the bottom panel of Figure~\ref{fig:DLAs}. We identify two possible DLAs at \(z_{\rm DLA1}=4.3204\) and \(z_{\rm DLA2}=4.4753\), with best-fitting neutral hydrogen column densities of \(\log (N_{\mathrm{HI}}/\mathrm{cm}^{-2})=21.30\pm0.09\) and \(21.20\pm0.09\), respectively. However, the possibility that the two absorption features originate from a single, extended absorption system cannot be excluded.

\subsubsection{WLQs} 
\label{sec:WLQs}

Weak emission-line quasars (WLQs) are commonly defined as quasars with rest-frame \(\mathrm{EW}(\mathrm{Ly}\alpha+\mathrm{N\,V})<15.4\,\text{\AA}\) \citep{Diamond2009}. They may constitute up to \(\sim25\%\) of the quasar population at \(z\sim6\) \citep{Bañados2016}, making them an important component of the spectral diversity of high-redshift quasars. Because the strength of Ly\(\alpha\) emission influences observed quasar colors, WLQs may be selected differently from quasars with stronger emission lines, potentially affecting the completeness of photometric selection. To characterize this diversity in our sample, we measure \(\mathrm{EW}(\mathrm{Ly}\alpha+\mathrm{N\,V})\) for the 95 DESI DR1 quasars in our \(5.0\leq z\leq5.4\) QLF sample and the 35 quasars in our \(5.7\leq z \leq6.3\) sample. The resulting rest-frame equivalent-width (EW) distributions allow us to examine the prevalence of weak-line objects and differences in emission-line properties between the two redshift samples, providing context for interpreting the selection function used in our QLF analysis.

Our measurement procedure follows the approaches of \citet{Diamond2009} and \citet{Bañados2016}. We shift each spectrum to the quasar rest frame and model the continuum as a power law, \(f_\lambda=C\lambda^\beta\). The normalization is anchored by the median fluxes in seven rest-frame wavelength windows relatively free of strong emission lines: 1285--1295, 1315--1325, 1340--1375, 1425--1470, 1680--1710, 1975--2050, and 2150--2250 \(\text{\AA}\). Given the limited wavelength coverage and typically low signal-to-noise ratios of these high-redshift spectra, the continuum slope cannot be robustly constrained for individual quasars. We therefore adopt two fixed values, \(\beta=-1.5\) \citep{Vanden2001} and \(\beta=-1.7\) \citep{Selsing2016}. For each slope, we integrate the continuum-subtracted flux over 1160--1290 \(\text{\AA}\) to estimate \(\mathrm{EW}(\mathrm{Ly}\alpha+\mathrm{N\,V})\), and take the mean of the two estimates as the final measurement.

\begin{figure}[ht!]
\centering
\includegraphics[width=.98\linewidth]{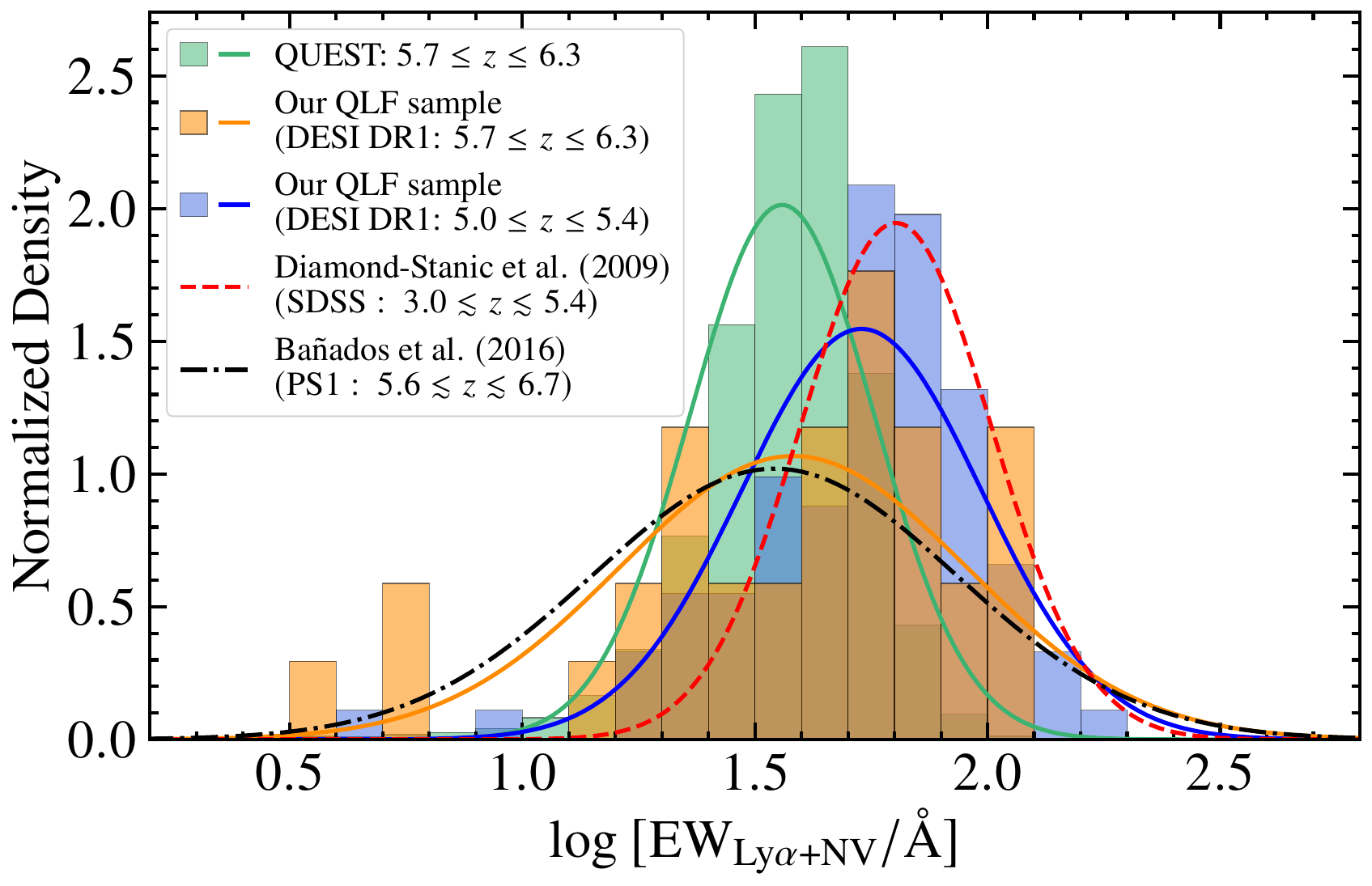}
\caption{ 
Normalized distributions of rest-frame \(\mathrm{EW}(\mathrm{Ly}\alpha+\mathrm{N\,V})\) for the DESI DR1 QLF samples at \(5.0\leq z\leq5.4\) (blue) and \(5.7\leq z \leq6.3\) (orange), and the \texttt{QUEST} simulation at \(5.7\leq z \leq6.3\) (green). Solid curves show log-normal fits. The mean and standard deviation of \(\log_{10}[\mathrm{EW}/\text{\AA}]\) are \((1.73,\,0.26)\), \((1.58,\,0.37)\), and \((1.56,\,0.20)\) dex, respectively. The red dashed and black dash-dotted curves show literature distributions from \citet{Diamond2009} (\(3.0\lesssim z\lesssim5.4\); \(1.80,\,0.21\) dex) and \citet{banados2016pan} (\(5.6\lesssim z\lesssim6.7\); \(1.54,\,0.39\) dex), respectively. 
}
\label{fig:EW_LyNV}
\end{figure}

For a consistent comparison between observations and simulations, we measure \(\mathrm{EW}(\mathrm{Ly}\alpha+\mathrm{N\,V})\) for 10,000 mock quasars randomly drawn from the \texttt{QUEST} simulations \citep{Guarneri2025}, matched to the redshift and magnitude ranges of our DESI DR1 QLF samples. Figure~\ref{fig:EW_LyNV} presents the normalized EW distributions for the observed quasars, the simulated sample, and measurements from previous studies.

For the DESI DR1 samples, the mean and standard deviation of \(\log_{10}[\mathrm{EW}(\mathrm{Ly}\alpha+\mathrm{N\,V})/\text{\AA}]\) are \((1.73,\,0.26)\) dex at \(5.0\leq z\leq5.4\) and \((1.58,\,0.37)\) dex at \(5.7\leq z<6.3\). The corresponding values for the \texttt{QUEST} sample in the higher-redshift interval are \((1.56,\,0.20)\) dex. The simulated distribution therefore reproduces the observed mean EW reasonably well and spans a broadly comparable range, including the low-EW tail, although it exhibits less dispersion. This agreement suggests that \texttt{QUEST} captures the broad range of Ly\(\alpha\)+N\,V emission strengths in the observed \(z\sim6\) sample, while the difference in dispersion indicates that some spectral diversity may not be fully represented. Given the limited size and selection history of the spectroscopic sample, however, this comparison does not provide a robust estimate of the intrinsic WLQ fraction.

For comparison, \citet{Diamond2009} report a mean and standard deviation of \((1.80,\,0.21)\) dex for SDSS quasars at \(3.0\lesssim z\lesssim5.4\), while \citet{Bañados2016} find \((1.54,\,0.39)\) dex for PS1 quasars at \(5.6\lesssim z\lesssim6.7\). Our \(z\sim5.2\) measurements are broadly consistent with the SDSS results, whereas our \(z\sim6\) measurements agree well with the broader distribution found by \citet{Bañados2016}. Taken together, these samples suggest a possible shift toward lower mean Ly\(\alpha\)+N\,V EW and greater spectral diversity at higher redshift, potentially reflecting an increasing contribution from WLQs. However, differences in sample selection, luminosity coverage, and spectral quality may also contribute to this pattern, preventing a definitive attribution to intrinsic redshift evolution. Establishing the significance and origin of this trend will require a homogeneous analysis with matched selection functions and data quality.

\section{SUMMARY AND CONCLUSIONS} \label{sec:summary}

In this work, we measure the rest-frame UV quasar luminosity function (QLF) in two redshift intervals, \(5.0\leq z\leq5.4\) and \(5.7\leq z\leq6.3\), using using DESI DR1 spectroscopy. We validate the Ye24 flux-based random forest classifier against DESI DR1 spectroscopy and construct a high-redshift quasar sample by combining machine-learning and color-based selection criteria. Our analysis covers the intersection of the DESI DR1 main-dark footprint and the usable Legacy Surveys DR9 imaging footprint, corresponding to an effective area of \(\sim9255~\mathrm{deg}^2\). We quantify photometric incompleteness through forward modeling with the \texttt{QUEST} quasar simulator, which accounts for photometric uncertainties and aperture-flux reconstruction, and correct for spectroscopic incompleteness using the magnitude-dependent probability of obtaining reliable spectra in the DESI main-dark survey.

Our combined selection effectively identifies high-redshift quasars while significantly reducing contamination through the additional optical and NIR color criteria. At \(z\sim5.2\), our QLF measurements are broadly consistent with previous estimates, with the space density increasing from \((10.9^{+4.6}_{-3.3})\times10^{-9}\) at \(M_{1450}=-26.75\) to \((23.5^{+5.5}_{-4.5})\times10^{-9}\,\mathrm{Mpc}^{-3}\,\mathrm{mag}^{-1}\) at \(M_{1450}=-25.2\). The brightest bin has a photometric completeness below \(10\%\), making it particularly sensitive to uncertainties in the selection function. At \(z\sim6\), our measurements are also broadly consistent with previous estimates, although two intermediate-luminosity bins have space densities \(1.5\)–\(2\) times higher than those reported in some earlier color-selected studies. In contrast, the unobscured UV QLF predicted by \texttt{TRINITY} exceeds our measurements by factors of \(3.5\)–\(6.3\). This discrepancy may reflect uncertainties in the adopted bolometric correction and obscuration prescription, residual selection and completeness uncertainties, or limitations in current models of black hole growth.

We further examine quasar spectral properties through their Ly\(\alpha\)+N\,V EW distributions and intervening damped Ly\(\alpha\) absorbers. The \(5.7\leq z\leq6.3\) DESI DR1 sample has a lower mean EW and broader dispersion than the \(5.0\leq z\leq5.4\) sample, consistent with previous findings for PS1 quasars. The \texttt{QUEST} simulation reproduces the high-redshift mean EW and low-EW tail but underestimates the observed dispersion, indicating that it does not fully capture the diversity of quasar spectra. Visual inspection of 384 DESI DR1 quasar spectra at \(5.0\leq z<6.4\) further identifies four highly plausible DLA candidates along three sightlines, with \(\log(N_{\rm HI}/\mathrm{cm}^{-2})\simeq21.0\)–\(21.3\). Although not statistically complete, these candidates highlight the potential of DESI quasars for probing intervening neutral gas in the early Universe.

This work demonstrates the potential of combining machine-learning selection with rigorous completeness corrections to improve our census of quasars in the early Universe. Our QLF measurements provide new constraints on the abundance of luminous quasars and the growth of SMBHs at \(z\sim5\)–6, while the spectral analysis offers complementary insights into quasar diversity and the intervening neutral gas. Together, these results establish a framework for more complete studies of the high-redshift quasar population and its role in the early evolution of galaxies and black holes.

\section{Acknowledgments}

We thank Haowen Zhang for helpful discussions and the anonymous referees for their thoughtful and constructive comments, which have helped us substantially improve the clarity, rigor, and presentation of our manuscript. G.Y., H.Z., and Q.W. acknowledge support for this work from the National Natural Science Foundation of China (Grant Nos. 12303007, 12533005, and 12233007), the China Manned Space Program (Grant Nos. CMS-CSST-2025-A06 and CMS-CSST-2025-A07) and the financial support from the start-up funding of Huazhong University of Science and Technology. X.W. acknowledges the support from the National Key R\&D Program of China (No. 2025YFA1614100).

This research used data obtained with the Dark Energy Spectroscopic Instrument (DESI). DESI construction and operations are managed by the Lawrence Berkeley National Laboratory. This material is based upon work supported by the U.S. Department of Energy, Office of Science, Office of High-Energy Physics, under Contract No. DE–AC02–05CH11231, and by the National Energy Research Scientific Computing Center, a DOE Office of Science User Facility under the same contract. Additional support for DESI was provided by the U.S. National Science Foundation (NSF), Division of Astronomical Sciences under Contract No. AST-0950945 to the NSF’s National Optical-Infrared Astronomy Research Laboratory; the Science and Technology Facilities Council of the United Kingdom; the Gordon and Betty Moore Foundation; the Heising-Simons Foundation; the French Alternative Energies and Atomic Energy Commission (CEA); the National Council of Science and Technology of Mexico (CONACYT); the Ministry of Science and Innovation of Spain (MICINN), and by the DESI Member Institutions: www.desi.lbl.gov/collaborating-institutions. The DESI collaboration is honored to be permitted to conduct scientific research on Iolkam Du’ag (Kitt Peak), a mountain with particular significance to the Tohono O’odham Nation. Any opinions, findings, and conclusions or recommendations expressed in this material are those of the author(s) and do not necessarily reflect the views of the U.S. National Science Foundation, the U.S. Department of Energy, or any of the listed funding agencies.

Based on observations collected at the European Southern Observatory under ESO programme(s) 109.238W.003, 105.208F.001, and 0104.A-0812(A), and/or data obtained from the ESO Science Archive Facility with DOI(s) under \url{https://doi.org/10.18727/archive/41}.  All spectroscopic data are public and can be found at \url{https://data.desi.lbl.gov/public/dr1}. 

\appendix

\raggedbottom

\setlength{\textfloatsep}{5pt}
\setlength{\intextsep}{5pt}
\setlength{\floatsep}{5pt}



\ifcsname ver@aastex631.cls\endcsname
  \def\appendixstandalonebegin{}
  \def\appendixstandaloneend{}
  \def\appendixstandaloneclear{}
\else
  \documentclass[twocolumn,twocolappendix]{aastex631}
  \usepackage{amsmath}
  \usepackage{graphicx}
  \def\appendixstandalonebegin{\begin{document}\appendix}
  \def\appendixstandaloneend{\end{document}}
  \def\appendixstandaloneclear{}
\fi

\appendixstandalonebegin
\appendixstandaloneclear

\section{Robustness of spectroscopic completeness}
\label{app:spec-representativeness}

\setlength{\textfloatsep}{8pt plus 2pt minus 2pt}
\setlength{\intextsep}{8pt plus 2pt minus 2pt}
\setlength{\floatsep}{6pt plus 2pt minus 2pt}

The adopted spectroscopic completeness is modeled as a function of the Galactic-extinction-corrected Legacy Surveys \(z\)-band magnitude, \(C_{\rm spec}(m_{z,\rm dered})\). We test whether adding other measured candidate properties materially improves the description of reliable spectroscopic coverage or changes the distribution of the corrected QSO counts among the final \(M_{1450}\) bins. This is a sensitivity test of the one-dimensional correction, rather than a test of whether the reliable-spectrum sample is a random subsample of the candidate parent.

We use the same candidate parents as in the final QLF calculation. The Ye24-flux $+$ Yang23 Z5 branch contains 219 candidates, including 153 with reliable DESI main-dark spectra, and the Ye24-flux $+$ Yang23 Z6 branch contains 344 candidates, including 182 with reliable spectra. The final QLF numerators contain 95 and 35 quasars, respectively. The measured covariates comprise \(m_{z,\rm dered}\), the Ye24-flux score, LS--PS1--unWISE colors, imaging depths and inverse variances, PSF size, \texttt{fracflux}, \(z\)-band exposure count, \(E(B-V)\), Galactic latitude, PS1 \(y\)-band availability, and a \(J\)-band catalog-match indicator. Photometric redshifts and photometric \(M_{1450}\) estimates for candidates without spectra are not used.

\subsection{Cross-validated reliable-spectrum coverage}
\label{app:spec-representativeness-propensity}

We fit an \(L_2\)-regularized logistic model in which the response indicates whether a candidate has a reliable main-dark spectrum. Continuous variables are standardized, missing values are replaced by the branch median, and a missing-value indicator is added. Five-fold cross-validation is repeated 20 times, and the out-of-fold estimates are averaged for each candidate. For comparison, we fit the same model using only \(m_{z,\rm dered}\).

\begin{figure*}[ht!]
\centering
\includegraphics[width=0.90\textwidth]{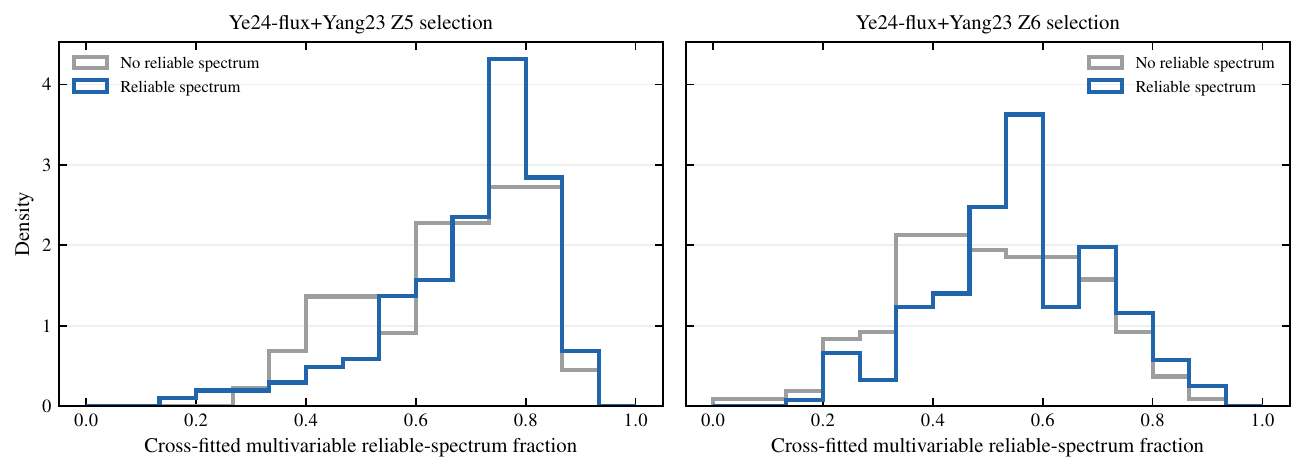}
\caption{Cross-fitted multivariable reliable-spectrum coverage estimates for the Ye24-flux $+$ Yang23 Z5 and Z6 branch candidate parents. Gray and blue show candidates without and with reliable DESI main-dark spectra, respectively.}
\label{fig:appendix_propensity_overlap}
\end{figure*}

Figure~\ref{fig:appendix_propensity_overlap} shows the cross-fitted multivariable coverage estimates for candidates with and without reliable spectra in the Ye24-flux $+$ Yang23 Z5 and Z6 branches.

The two distributions overlap substantially in both branches. Table~\ref{tab:appendix_propensity_auc} compares the cross-validated the area under the receiver-operating-characteristic curve (AUC) values with those from a model using only \(m_{z,\rm dered}\). Adding the other measured covariates does not improve the AUC for the Z5 branch and gives only a small increase for the Z6 branch. Thus, these covariates do not provide a large or consistent improvement in predicting reliable spectroscopic coverage beyond \(m_{z,\rm dered}\).

\begin{deluxetable}{lccc}[!ht]
\tabletypesize{\scriptsize}
\tablecaption{Cross-validated reliable-spectrum coverage diagnostics
\label{tab:appendix_propensity_auc}}
\tablehead{
\colhead{Branch} &
\colhead{\(N_{\rm spec}/N_{\rm cand}\)} &
\colhead{AUC: \(m_z\) only} &
\colhead{AUC: multivariate}
}
\startdata
Z5 branch & 153/219 & 0.614 & 0.571 \\
Z6 branch & 182/344 & 0.558 & 0.592 \\
\enddata
\tablecomments{AUC values are calculated from the out-of-fold predictions. Here Z5 and Z6 branches are for Ye24-flux $+$ Yang23 selection.}
\end{deluxetable}

\subsection{Sensitivity of the QLF to Quasar Number}
\label{app:spec-representativeness-qlf}

We next test whether the additional measured covariates would redistribute the confirmed quasars among the adopted \(M_{1450}\) bins. For each candidate with a reliable spectrum, we calculate an inverse-probability weight from the cross-fitted multivariable coverage estimate. The estimates are limited to 0.05--0.95 when calculating the weights. We apply H\'ajek normalization to both the multivariable weights and the weights derived from the adopted Gaussian-kernel \(C_{\rm spec}(m_{z,\rm dered})\):
\begin{equation}
 \widetilde w_i
 =
 \frac{1}{\widehat e_i}
 \frac{N_{\rm cand}}
 {\sum_{j\in{\rm spec}}1/\widehat e_j},
 \label{eq:appendix_hajek}
\end{equation}
where \(\widehat e_i\) is the corresponding cross-fitted coverage estimate. This normalization removes a branch-wide calibration offset and isolates the redistribution of the corrected counts among the QLF bins.

\begin{deluxetable}{lccccc}[!ht]
\tabletypesize{\scriptsize}
\tablecaption{QLF number counts sensitivity to the measured spectroscopic covariates for the Ye24-flux $+$ Yang23 Z5 and Z6 branches
\label{tab:appendix_qlf_sensitivity}}
\tablehead{
\colhead{Branch} &
\colhead{\(M_{1450}\)} &
\colhead{\(N_{\rm QSO}\)} &
\colhead{\(N_{\rm ker}\)} &
\colhead{\(N_{\rm multi}\)} &
\colhead{\(\Delta\log_{10}N\)}
}
\startdata
Z5 & \(-26.750\) & 12 & 15.16 & 13.93 & \(-0.037\) \\
Z5 & \(-26.250\) & 19 & 22.72 & 23.18 & \(+0.009\) \\
Z5 & \(-25.750\) & 30 & 42.30 & 38.79 & \(-0.038\) \\
Z5 & \(-25.200\) & 34 & 52.65 & 50.20 & \(-0.021\) \\
Z6 & \(-26.871\) &  1 &  1.46 &  1.10 & \(-0.123\) \\
Z6 & \(-26.500\) &  6 &  9.11 &  8.86 & \(-0.012\) \\
Z6 & \(-26.000\) & 13 & 22.04 & 20.02 & \(-0.042\) \\
Z6 & \(-25.425\) & 15 & 25.78 & 27.08 & \(+0.021\) \\
\enddata
\tablecomments{\(N_{\rm ker}\) and \(N_{\rm multi}\) are the H\'ajek-normalized diagnostic QSO counts using the adopted \(C_{\rm spec}(m_{z,\rm dered})\) kernel and the multivariable coverage model, respectively. \(\Delta\log_{10}N=\log_{10}(N_{\rm multi}/N_{\rm ker})\). These values compare numerator redistribution and are not applied to the reported QLF. Z5 and Z6 identify the corresponding Yang23 selection branches.}
\end{deluxetable}

For every bin containing more than one quasar, the multivariable and adopted corrections differ by less than \(0.05\) dex. The largest changes are \(0.038\) dex for Z5 and \(0.042\) dex for Z6. The Z6 brightest bin changes by \(0.123\) dex, but it contains only one quasar and therefore does not give a stable constraint on spectroscopic sampling.

The adopted \(C_{\rm spec}(m_{z,\rm dered})\) correction is therefore relatively robust to the spectroscopic-sampling differences associated with the measured candidate covariates. This conclusion is limited to the measured properties included above; it does not constrain unmeasured DESI target bits, target priorities, the complete fiber-assignment history, or possible class-dependent coverage differences between quasars and contaminants.

\appendixstandaloneend


\ifcsname ver@aastex631.cls\endcsname
  \def\appendixstandalonebegin{}
  \def\appendixstandaloneend{}
  \def\appendixstandaloneclear{}
\else
  \documentclass[twocolumn,twocolappendix]{aastex631}
  \usepackage{amsmath}
  \usepackage{graphicx}
  \def\appendixstandalonebegin{\begin{document}\appendix}
  \def\appendixstandaloneend{\end{document}}
  \def\appendixstandaloneclear{}
\fi

\appendixstandalonebegin
\appendixstandaloneclear

\section{Yang23-only Control QLF}
\label{app:yang23-only-control}

\begin{deluxetable*}{lcccccc}
\tabletypesize{\scriptsize}
\tablecaption{Bin-by-bin comparison of the adopted Ye24-flux$+$Yang23 QLF with
the Yang23-only control. The $\Phi$ columns are in units of
$10^{-9}\,{\rm Mpc}^{-3}\,{\rm mag}^{-1}$. The final column is
$\Phi_{\rm Ye24+Yang23}/\Phi_{\rm Yang23-only}$.}
\label{tab:yang23-only-ratios}
\tablehead{
\colhead{Branch} &
\colhead{$M_{1450}$ bin} &
\colhead{$N_{\rm obs}$} &
\colhead{$N_{\rm obs}$} &
\colhead{$\Phi$} &
\colhead{$\Phi$} &
\colhead{QLF ratio} \\
\colhead{} &
\colhead{[mag]} &
\colhead{adopted} &
\colhead{Yang23-only} &
\colhead{adopted} &
\colhead{Yang23-only} &
\colhead{}
}
\startdata
Z5 & $[-27.00,-26.50)$ & 12 & 21 & 10.91 & 4.28 & 2.55 \\
Z5 & $[-26.50,-26.00)$ & 19 & 34 &  9.66 & 5.32 & 1.82 \\
Z5 & $[-26.00,-25.50)$ & 30 & 56 & 17.00 & 10.99 & 1.55 \\
Z5 & $[-25.50,-24.90]$ & 34 & 59 & 23.47 & 15.48 & 1.52 \\
Z6 & $[-26.9928,-26.75)$ & 1 & 4 & 0.844 & 0.762 & 1.11 \\
Z6 & $[-26.75,-26.25)$ & 6 & 14 & 1.540 & 1.445 & 1.07 \\
Z6 & $[-26.25,-25.75)$ & 13 & 23 & 3.427 & 2.406 & 1.42 \\
Z6 & $[-25.75,-25.10]$ & 15 & 25 & 3.993 & 2.916 & 1.37 \\
\enddata
\tablecomments{The bright boundary of the first Z6 bin is set so that its center matches the $M_{1450}$ of the single adopted QLF quasar in that bin; the faint boundary remains $-26.75$. The ratio values are point estimates and do not include a separately propagated uncertainty on the ratio.}
\end{deluxetable*}

\begin{figure*}[t!]
\centering
\begin{tabular}{@{}c@{\hspace{0.02\textwidth}}c@{}}
\includegraphics[width=0.48\textwidth]{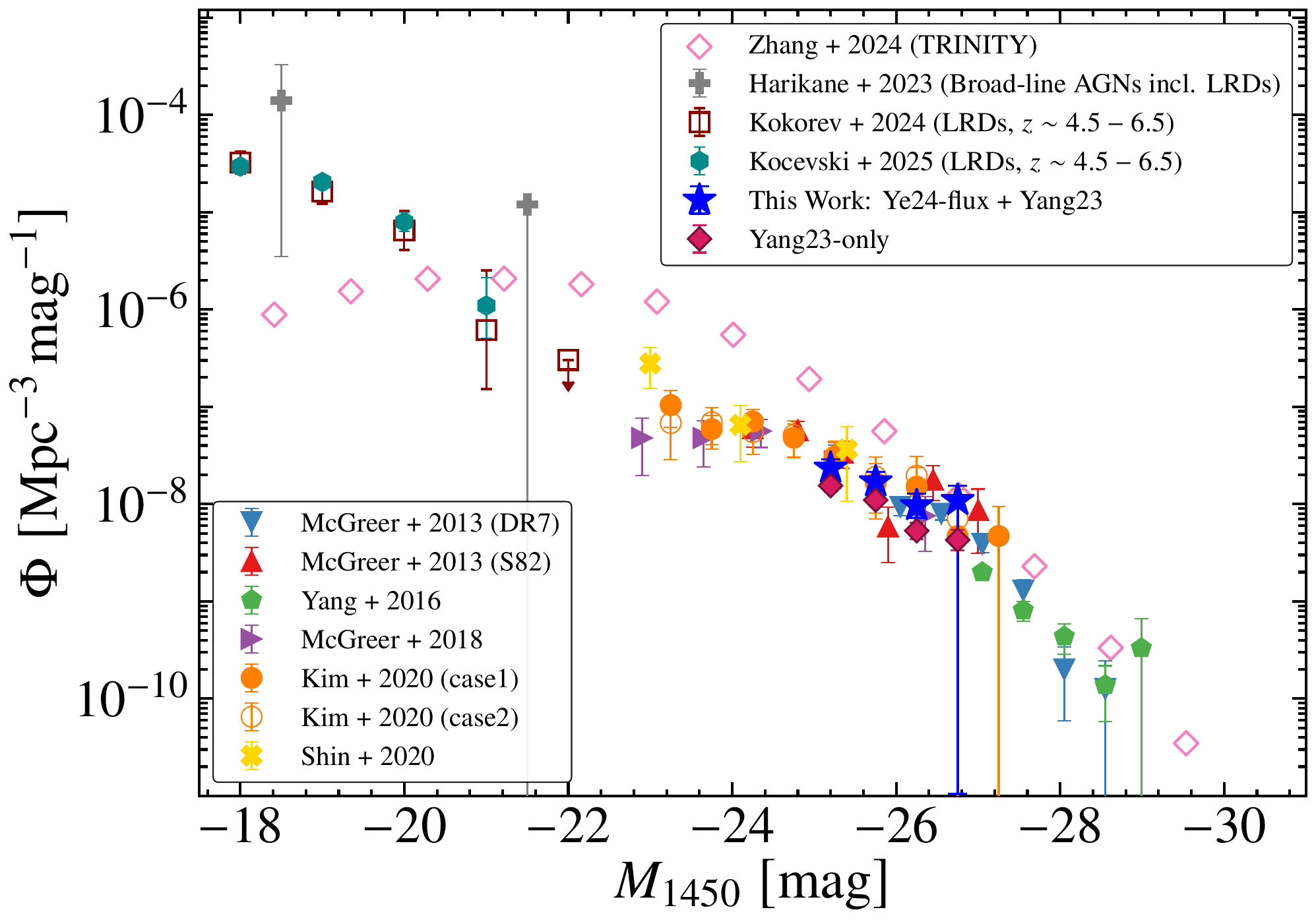} &
\includegraphics[width=0.48\textwidth]{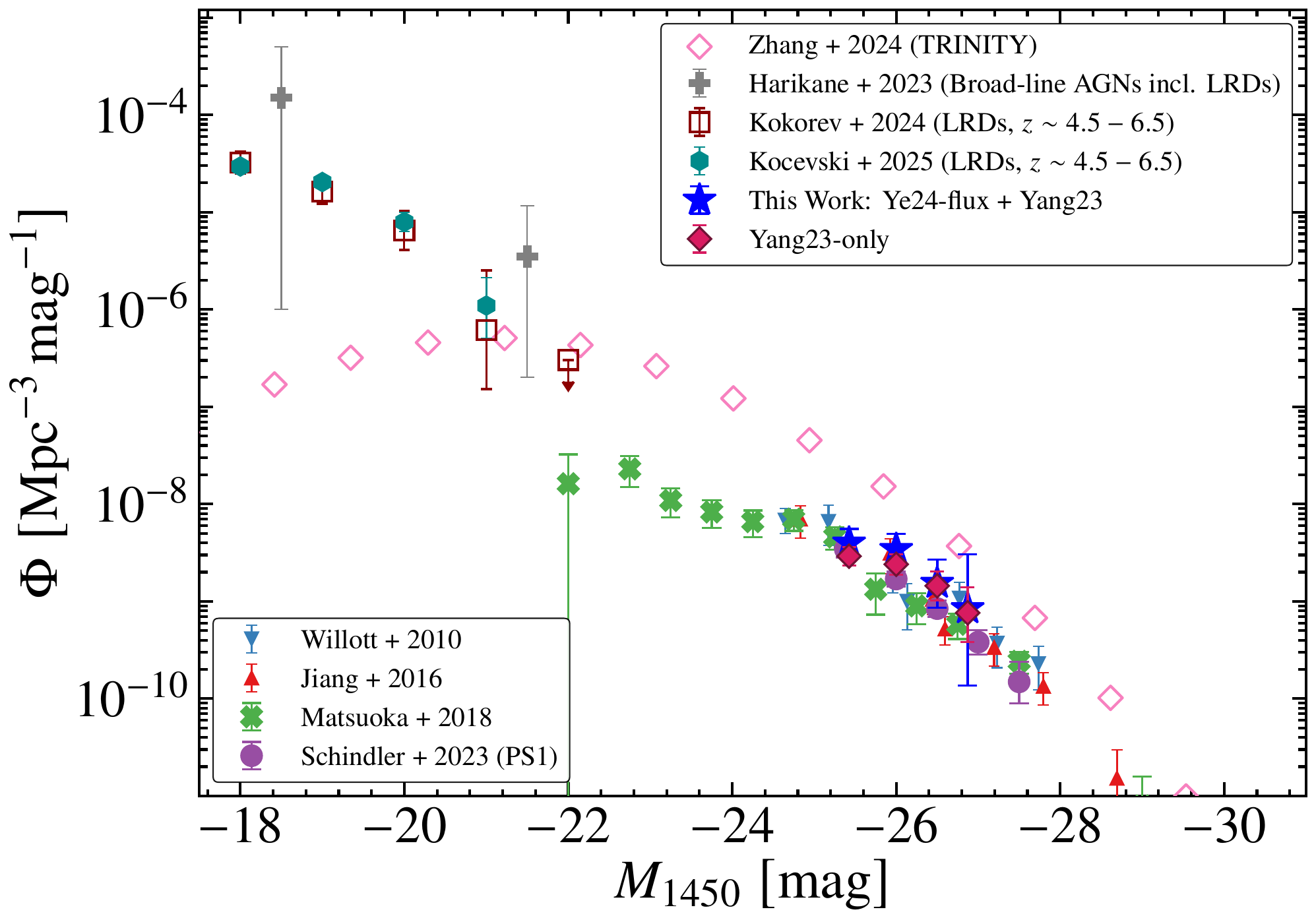}
\end{tabular}
\caption{QLF comparison with the Yang23-only control. Left: Z5 branch. Right: Z6 branch. Blue stars show the adopted Ye24 flux$+$Yang23 measurements, and filled magenta diamonds show the Yang23-only control. Other symbols reproduce the literature and model comparisons in the original plots.}
\label{fig:yang23-only-qlf-comparison}
\end{figure*}

We compare the adopted Ye24-flux$+$Yang23 QLF with a control measurement that uses the Yang23 color selection without the Ye24-flux classifier. The control uses the same main-dark $\cap$ DR9-usable footprint, $\Omega=9{,}255.15\,{\rm deg}^2$, redshift intervals, and $M_{1450}$ bins as the adopted QLF. The Z5 and Z6 branches are evaluated over $5.0\leq z\leq5.4$ and $5.7\leq z\leq6.3$, respectively.

For the control, we derive the photometric completeness from the QUEST$+$Selsing simulations without applying the Ye24-flux model. We refit the spectroscopic completeness, $C_{\rm spec}(m_{z,\rm dered})$, on each Yang23-only candidate parent using reliable DESI DR1 main-dark spectra. We estimate this one-dimensional relation with a Gaussian kernel of bandwidth $h=0.10$ mag and integrate it with the photometric completeness over the same survey area and QLF bins as for the adopted result.

After the available DR9 artifact cuts and footprint restriction, the Z5 and Z6 Yang23-only parents contain 1,812 and 1,877 candidates, respectively; 997 and 778 have reliable main-dark spectra. Before applying the $M_{1450}$ bin limits, the QLF redshift windows contain 189 Z5 and 79 Z6 QSO classifications. Within these samples, sources already present in the current manual-review tables use their reviewed classifications, redshifts, and $M_{1450}$. Additional Yang23-only sources are classified using DESI DR1 \texttt{SPECTYPE=QSO} and are assigned $M_{1450}$ using the current QUEST-based $K$ correction. The resulting Yang23-only numerator has 170 Z5 and 66 Z6 objects across the adopted magnitude bins.

The adopted Ye24-flux$+$Yang23 QLF is higher than the Yang23-only control in all bins. The ratios range from 1.52 to 2.55 in Z5 and from 1.07 to 1.42 in Z6. The largest difference occurs in the brightest Z5 bin, which also has low photometric completeness. The two QLFs are broadly similar in the Z6 bins, with the largest ratios in the two fainter bins.

The Yang23-only error bars shown in Figure~\ref{fig:yang23-only-qlf-comparison} combine Garwood count intervals with 300 bootstrap refits of $C_{\rm spec}$. They do not include finite simulation fluctuations, the uncertainty in the usable area, $M_{1450}$ migration, or remaining model systematics.

This is a diagnostic control, not an adopted alternate QLF or a fully isolated measurement of the incremental effect of the Ye24-flux classifier. 
The Yang23 parent catalog does not provide the DR10 counterpart and morphology fields needed to reproduce the complete artifact screen. 

\appendixstandaloneend



\onecolumngrid

\section{Quasars Included in the QLF Measurement}
\label{app:qlf-objects}

\setlength{\textfloatsep}{8pt plus 2pt minus 2pt}
\setlength{\intextsep}{8pt plus 2pt minus 2pt}
\setlength{\floatsep}{6pt plus 2pt minus 2pt}

Tables~\ref{tab:objects_z5_ml} and \ref{tab:objects_z6_ml} list the reliable, visually confirmed DESI main-dark quasars included in the final QLF numerator in the \(z\sim5\) and \(z\sim6\) redshift intervals, respectively. For each object, we report its Legacy Surveys identifier, coordinates, DESI DR1 redshift, redshift adopted for the QLF analysis, adopted \(M_{1450}\), and Galactic-extinction-corrected Legacy Surveys \(z\)-band magnitude.

\begingroup
\scriptsize
\setlength{\tabcolsep}{3pt}
\setlength{\LTleft}{0pt}
\setlength{\LTright}{0pt}
\renewcommand{\arraystretch}{1.05}

\begingroup
\setlength{\LTcapwidth}{\textwidth} 
\begin{longtable}{@{\extracolsep{\fill}}lrrrrrrr@{}}
\caption{Objects in the adopted final QLF numerator for the \(z\sim5\) branch. The 95 reliable, visually confirmed main-dark QSOs satisfy the adopted redshift and \(M_{1450}\) bin limits. \(z_{\rm DR1}\) is the redshift reported by the official DESI DR1 catalog, whereas \(z_{\rm QLF}\) is the redshift adopted for our QLF analysis after visual inspection and, where necessary, revision. Rows are ordered by magnitude bin from bright to faint and by adopted \(M_{1450}\) within each bin.}\label{tab:objects_z5_ml}\\
\hline
\(M_{1450}\) bin & \texttt{LS\_ID} & R.A. & Decl. & \(z_{\rm DR1}\) & \(z_{\rm QLF}\) & \(M_{1450}\) & \(m_{z,\rm dered}^{\rm LS}\) \\
{[mag]} & & {[deg]} & {[deg]} & & & {[mag]} & {[mag]} \\
\hline
\endfirsthead
\multicolumn{8}{c}{\tablename\ \thetable{} -- continued}\\
\hline
\(M_{1450}\) bin & \texttt{LS\_ID} & R.A. & Decl. & \(z_{\rm DR1}\) & \(z_{\rm QLF}\) & \(M_{1450}\) & \(m_{z,\rm dered}^{\rm LS}\) \\
{[mag]} & & {[deg]} & {[deg]} & & & {[mag]} & {[mag]} \\
\hline
\endhead
\hline
\multicolumn{8}{r}{Continued on next page}\\
\endfoot
\hline
\endlastfoot
\([-27.00,-26.50)\)   & 9906629889428799   & 34.100661   & 23.069306   & 5.2086   & 5.2600   & -26.8600   & 19.490   \\
   & 9906620109230400   & 49.522471   & -3.386175   & 5.1922   & 5.1900   & -26.7924   & 19.529   \\
   & 9906623241587247   & 123.203410   & 4.682382   & 5.3048   & 5.2900   & -26.7878   & 19.576   \\
   & 9906616197780713   & 63.311615   & -13.993313   & 5.2158   & 5.2400   & -26.7638   & 19.577   \\
   & 9906624204311429   & 212.852216   & 7.302248   & 5.3525   & 5.3800   & -26.7602   & 19.653   \\
   & 9906617660407873   & 4.311136   & -10.015394   & 5.0240   & 5.0240   & -26.7584   & 19.487   \\
   & 9906623125851974   & 40.470467   & 4.598221   & 5.1858   & 5.2200   & -26.7318   & 19.601   \\
   & 9906623967790184   & 24.683466   & 6.828425   & 5.1294   & 5.1300   & -26.6686   & 19.627   \\
   & 9907732708527993   & 254.962636   & 32.657963   & 5.1574   & 5.1700   & -26.6628   & 19.648   \\
   & 9906629444111757   & 1.265615   & 21.751712   & 5.3467   & 5.3600   & -26.6380   & 19.764   \\
   & 9906627522989014   & 182.757305   & 16.188686   & 5.1538   & 5.1400   & -26.6333   & 19.668   \\
   & 9906620510768618   & 142.196000   & -2.449144   & 5.2448   & 5.2500   & -26.5883   & 19.759   \\
\hline
\([-26.50,-26.00)\)   & 9906622509683704   & 207.458250   & 2.760456   & 5.0301   & 5.0500   & -26.4425   & 19.825   \\
   & 9906627108864505   & 344.243241   & 15.049194   & 5.0189   & 5.0200   & -26.3501   & 19.905   \\
   & 9906624150963208   & 7.857808   & 7.176933   & 5.3167   & 5.3300   & -26.3385   & 20.046   \\
   & 9906625426231863   & 246.977674   & 10.460853   & 5.2171   & 5.2200   & -26.3226   & 20.014   \\
   & 9906623345330617   & 160.056078   & 4.997771   & 5.3902   & 5.3900   & -26.3113   & 20.114   \\
   & 9907735881846078   & 148.029082   & 43.523593   & 5.1154   & 5.1500   & -26.2609   & 20.039   \\
   & 9906623951996443   & 324.126959   & 6.556880   & 5.2175   & 5.2300   & -26.2236   & 20.118   \\
   & 9906628025450730   & 23.853986   & 17.674684   & 5.1624   & 5.1500   & -26.1936   & 20.115   \\
   & 9906619573994088   & 163.483256   & -4.884876   & 5.0811   & 5.1300   & -26.1179   & 20.185   \\
   & 9906624984322165   & 337.139118   & 9.263118   & 5.3303   & 5.3300   & -26.1146   & 20.272   \\
   & 9906620605597315   & 143.847117   & -2.131758   & 5.3043   & 5.3200   & -26.1062   & 20.276   \\
   & 9906615736142468   & 44.847597   & -15.251845   & 5.2012   & 5.2200   & -26.1048   & 20.233   \\
   & 9906630601213026   & 119.510217   & 25.067515   & 5.1429   & 5.1400   & -26.0923   & 20.213   \\
   & 9907737827610867   & 255.919957   & 51.078210   & 5.2187   & 5.2187   & -26.0661   & 20.260   \\
   & 9906623116542951   & 4.800560   & 4.597604   & 5.0124   & 5.0300   & -26.0576   & 20.196   \\
   & 9906619433946206   & 347.857803   & -5.419360   & 4.8850   & 5.1382   & -26.0499   & 20.255   \\
   & 9906630316855673   & 9.274320   & 24.181474   & 5.1110   & 5.1110   & -26.0363   & 20.258   \\
   & 9906619354259824   & 42.674192   & -5.427700   & 5.0395   & 5.0600   & -26.0157   & 20.254   \\
   & 9906623718362741   & 148.294951   & 5.925736   & 5.3414   & 5.3800   & -26.0029   & 20.417   \\
\hline
\([-26.00,-25.50)\)   & 9906629472027799   & 115.564826   & 21.839685   & 5.1329   & 5.1500   & -25.9806   & 20.329   \\
   & 9906620226341088   & 136.775497   & -3.325191   & 5.1564   & 5.1564   & -25.9716   & 20.340   \\
   & 9906621263842981   & 134.930163   & -0.603625   & 5.0180   & 5.0180   & -25.9408   & 20.313   \\
   & 9907733019429858   & 230.940438   & 33.799894   & 5.3271   & 5.3300   & -25.9392   & 20.443   \\
   & 9906623158944889   & 167.022844   & 4.579606   & 5.2444   & 5.2444   & -25.8530   & 20.497   \\
   & 9906623684476969   & 18.327293   & 6.107705   & 5.1846   & 5.1900   & -25.8439   & 20.482   \\
   & 9907734380939899   & 157.055941   & 38.155353   & 5.3639   & 5.3700   & -25.8398   & 20.562   \\
   & 9906621577365487   & 250.808337   & 0.183657   & 5.3396   & 5.3400   & -25.8377   & 20.547   \\
   & 9906621738190431   & 144.335150   & 0.674034   & 4.9876   & 5.0329   & -25.7978   & 20.460   \\
   & 9907734913548388   & 249.661973   & 39.890563   & 5.3244   & 5.3400   & -25.7778   & 20.602   \\
   & 9906629528979616   & 349.116487   & 21.627210   & 5.0495   & 5.0495   & -25.7685   & 20.496   \\
   & 9906619493649632   & 216.266701   & -5.177559   & 5.0803   & 5.0803   & -25.7624   & 20.520   \\
   & 9906617378997961   & 353.735935   & -10.897660   & 5.1433   & 5.1700   & -25.7430   & 20.571   \\
   & 9906625494649441   & 152.185005   & 10.804363   & 5.1826   & 5.1800   & -25.7372   & 20.581   \\
   & 9906618916602691   & 164.700850   & -6.726479   & 5.1364   & 5.1400   & -25.7043   & 20.601   \\
   & 9906617948047247   & 36.519773   & -9.305242   & 5.3032   & 5.3200   & -25.7034   & 20.675   \\
   & 9906630147377747   & 23.332093   & 23.654080   & 5.0134   & 5.0000   & -25.6895   & 20.554   \\
   & 9906621925494275   & 138.925085   & 1.307529   & 5.3126   & 5.2200   & -25.6842   & 20.652   \\
   & 9906624774865128   & 248.517953   & 8.866424   & 5.0080   & 5.0080   & -25.6725   & 20.574   \\
   & 9906623298536283   & 340.989804   & 4.746288   & 5.1050   & 5.1300   & -25.6455   & 20.657   \\
   & 9906620521777483   & 184.101235   & -2.543436   & 5.2737   & 5.2800   & -25.6409   & 20.726   \\
   & 9908821959252881   & 35.272311   & 4.012251   & 5.0118   & 5.0300   & -25.6395   & 20.615   \\
   & 9906624211064222   & 238.897977   & 7.208154   & 5.0561   & 5.0561   & -25.5867   & 20.685   \\
   & 9907737263081672   & 165.112238   & 48.824755   & 5.1933   & 5.2000   & -25.5788   & 20.742   \\
   & 9906619907907004   & 0.448501   & -3.879856   & 5.2678   & 5.2700   & -25.5713   & 20.792   \\
   & 9906631646250238   & 246.476036   & 28.078586   & 5.0631   & 5.0600   & -25.5695   & 20.705   \\
   & 9906624583500337   & 231.017086   & 8.277605   & 5.0912   & 5.0912   & -25.5468   & 20.743   \\
   & 9906624158761145   & 37.769879   & 7.283027   & 5.3171   & 5.3300   & -25.5284   & 20.857   \\
   & 9906618638471870   & 176.714208   & -7.623441   & 5.0133   & 5.0400   & -25.5158   & 20.749   \\
   & 9906629147888647   & 230.924234   & 20.820513   & 5.1503   & 5.1600   & -25.5116   & 20.800   \\
\hline
\([-25.50,-24.90]\)   & 9907734521384843   & 119.520598   & 38.872260   & 5.1983   & 5.1983   & -25.4991   & 20.819   \\
   & 9906619526744884   & 342.837880   & -5.230802   & 5.1860   & 5.1900   & -25.4845   & 20.840   \\
   & 9906625681490577   & 157.118775   & 11.319009   & 5.1115   & 5.1200   & -25.4843   & 20.816   \\
   & 9906631026411335   & 114.700183   & 26.259116   & 5.3018   & 5.3200   & -25.4525   & 20.929   \\
   & 9906620953789173   & 32.017956   & -1.209563   & 5.2049   & 5.2049   & -25.4364   & 20.888   \\
   & 9907736163583612   & 196.929982   & 44.450404   & 5.0156   & 5.0000   & -25.4325   & 20.811   \\
   & 9907733709259364   & 191.444410   & 35.913484   & 5.1509   & 5.1500   & -25.4231   & 20.879   \\
   & 9907734308981347   & 169.170220   & 38.069521   & 5.0785   & 5.0900   & -25.4159   & 20.871   \\
   & 9906625796770656   & 245.369401   & 11.557076   & 5.0778   & 5.0778   & -25.4119   & 20.875   \\
   & 9906624622170655   & 20.175374   & 8.554430   & 5.0075   & 5.0100   & -25.3699   & 20.884   \\
   & 9908831117904338   & 33.940945   & 29.550977   & 4.9518   & 5.0559   & -25.3680   & 20.909   \\
   & 9906622542514902   & 332.654140   & 2.720412   & 5.2029   & 5.2029   & -25.3670   & 20.957   \\
   & 9906622547299125   & 350.883599   & 2.646788   & 5.0905   & 5.1100   & -25.3535   & 20.944   \\
   & 9906621878053623   & 317.991743   & 0.884050   & 5.0103   & 5.0103   & -25.3204   & 20.932   \\
   & 9906618236013601   & 67.769944   & -8.548381   & 5.3033   & 5.3033   & -25.3094   & 21.067   \\
   & 9906626607256937   & 170.708507   & 13.710146   & 5.1846   & 5.1846   & -25.2346   & 21.090   \\
   & 9906630660063549   & 6.640032   & 25.281424   & 5.0294   & 5.0600   & -25.2336   & 21.041   \\
   & 9906619236293234   & 310.764640   & -5.914604   & 5.1530   & 5.1700   & -25.2199   & 21.099   \\
   & 9906618611533743   & 73.083273   & -7.549835   & 5.0859   & 5.0900   & -25.2141   & 21.073   \\
   & 9906627353121222   & 229.529251   & 15.748390   & 5.1617   & 5.1700   & -25.1759   & 21.144   \\
   & 9906619210075819   & 210.303967   & -5.963133   & 5.0561   & 5.0561   & -25.1580   & 21.113   \\
   & 9906621237563128   & 34.587879   & -0.462747   & 5.2101   & 5.2101   & -25.1306   & 21.200   \\
   & 9906617566954414   & 2.324997   & -10.289722   & 5.3251   & 5.3300   & -25.1223   & 21.268   \\
   & 9908818082924501   & 353.579794   & -6.440627   & 5.0747   & 5.0800   & -25.1189   & 21.162   \\
   & 9906617860558857   & 58.675436   & -9.580036   & 5.3232   & 5.3232   & -25.1089   & 21.279   \\
   & 9906625978960660   & 234.510344   & 11.933667   & 5.0919   & 5.1000   & -25.1002   & 21.191   \\
   & 9907734102085676   & 255.402728   & 37.208060   & 5.1749   & 5.2130   & -25.0994   & 21.226   \\
   & 9906632778713815   & 175.212930   & 31.487771   & 5.0661   & 5.0700   & -25.0253   & 21.253   \\
   & 9906621272755957   & 168.940971   & -0.406725   & 4.9237   & 5.0206   & -25.0184   & 21.235   \\
   & 9906631003865669   & 18.950405   & 26.333349   & 5.3345   & 5.3300   & -25.0144   & 21.377   \\
   & 9907739243646885   & 107.278237   & 57.488986   & 5.0213   & 5.0300   & -25.0115   & 21.245   \\
   & 9906621838332151   & 166.471544   & 0.992817   & 5.1217   & 5.1200   & -25.0063   & 21.286   \\
   & 9906627569322161   & 6.639454   & 16.493761   & 5.0712   & 5.1000   & -24.9414   & 21.348   \\
   & 9906616749591989   & 64.335909   & -12.586206   & 5.1211   & 5.1300   & -24.9240   & 21.374   \\
\hline
\end{longtable}

\begin{longtable}{@{\extracolsep{\fill}}lrrrrrrr@{}}
\caption{Objects in the adopted final QLF numerator for the \(z\sim6\) branch. The 35 reliable, visually confirmed main-dark QSOs satisfy the adopted redshift range \(5.7\leq z\leq6.3\) and \(M_{1450}\) bin limits. The definitions of \(z_{\rm DR1}\) and \(z_{\rm QLF}\) are given in Table~\ref{tab:objects_z5_ml}. Rows are ordered by magnitude bin from bright to faint and by adopted \(M_{1450}\) within each bin.}\label{tab:objects_z6_ml}\\
\hline
\(M_{1450}\) bin & \texttt{LS\_ID} & R.A. & Decl. & \(z_{\rm DR1}\) & \(z_{\rm QLF}\) & \(M_{1450}\) & \(m_{z,\rm dered}^{\rm LS}\) \\
{[mag]} & & {[deg]} & {[deg]} & & & {[mag]} & {[mag]} \\
\hline
\endfirsthead
\multicolumn{8}{c}{\tablename\ \thetable{} -- continued}\\
\hline
\(M_{1450}\) bin & \texttt{LS\_ID} & R.A. & Decl. & \(z_{\rm DR1}\) & \(z_{\rm QLF}\) & \(M_{1450}\) & \(m_{z,\rm dered}^{\rm LS}\) \\
{[mag]} & & {[deg]} & {[deg]} & & & {[mag]} & {[mag]} \\
\hline
\endhead
\hline
\multicolumn{8}{r}{Continued on next page}\\
\endfoot
\hline
\endlastfoot
\([-26.9928,-26.75)\)   & 9906626044629023   & 130.622658   & 12.314025   & 5.9903   & 6.0754   & -26.8714   & 19.532   \\
\hline
\([-26.75,-26.25)\)   & 9907733558330550   & 203.961697   & 35.554427   & 5.8129   & 5.9012   & -26.5959   & 20.075   \\
   & 9906623914904231   & 181.905977   & 6.502814   & 6.0135   & 6.0366   & -26.5770   & 19.982   \\
   & 9906630309776810   & 339.676285   & 23.958824   & 6.0187   & 6.0300   & -26.5702   & 20.323   \\
   & 9906632713834621   & 245.882548   & 31.200124   & 6.2161   & 6.2605   & -26.5195   & 19.754   \\
   & 9907734544384164   & 231.485289   & 38.844523   & 6.2640   & 6.3000   & -26.3502   & 20.466   \\
   & 9906625457623106   & 8.608341   & 10.851778   & 5.9662   & 5.9800   & -26.2845   & 20.167   \\
\hline
\([-26.25,-25.75)\)   & 9907739803912274   & 261.962556   & 60.331217   & 5.8960   & 5.9100   & -26.1743   & 20.329   \\
   & 9906621499442206   & 313.527087   & -0.087344   & 6.0092   & 6.0389   & -26.1367   & 20.485   \\
   & 9906628953571503   & 160.329776   & 20.139949   & 6.1560   & 6.1560   & -26.1007   & 20.659   \\
   & 9907737405624320   & 271.445568   & 49.306713   & 5.7073   & 5.7300   & -26.0891   & 20.537   \\
   & 9906629323722644   & 228.687105   & 21.238808   & 5.9052   & 5.9200   & -26.0495   & 20.872   \\
   & 9906628533163638   & 260.979719   & 18.962554   & 6.0835   & 6.0835   & -25.9365   & 21.009   \\
   & 9906622583079729   & 127.281754   & 3.065694   & 5.8535   & 5.8500   & -25.8894   & 20.714   \\
   & 9906627939275245   & 40.015924   & 17.545790   & 5.6646   & 5.7475   & -25.8206   & 20.808   \\
   & 9906632034357685   & 130.765667   & 29.187047   & 6.1451   & 6.1500   & -25.8044   & 20.592   \\
   & 9906633009401046   & 128.857283   & 32.297929   & 5.8942   & 5.8900   & -25.7905   & 20.798   \\
   & 9907732859912881   & 222.444915   & 33.328683   & 6.1082   & 6.1100   & -25.7850   & 21.171   \\
   & 9906619517572390   & 307.763558   & -5.195884   & 5.7764   & 5.8000   & -25.7801   & 20.841   \\
   & 9906624277512566   & 133.951954   & 7.610658   & 6.2315   & 6.2300   & -25.7604   & 20.919   \\
\hline
\([-25.75,-25.10]\)   & 9906631293600122   & 172.177037   & 26.886628   & 5.6583   & 5.7700   & -25.7221   & 20.909   \\
   & 9907734325822890   & 250.340555   & 37.922213   & 6.0160   & 6.0470   & -25.6423   & 20.845   \\
   & 9906621762505153   & 237.105840   & 0.837614   & 6.1376   & 6.1500   & -25.6416   & 20.768   \\
   & 9906619357139496   & 53.658993   & -5.432734   & 6.1839   & 6.2100   & -25.6317   & 20.819   \\
   & 9906621319945366   & 348.944111   & -0.399419   & 6.1069   & 6.1200   & -25.5943   & 20.731   \\
   & 9906625170313155   & 336.096226   & 9.814021   & 5.7232   & 5.7300   & -25.5718   & 21.055   \\
   & 9907733411729025   & 240.557815   & 35.058591   & 6.0974   & 6.1100   & -25.3965   & 21.082   \\
   & 9906625861452359   & 136.935959   & 11.642445   & 6.0353   & 6.0400   & -25.3954   & 20.723   \\
   & 9906623726620098   & 179.903403   & 6.051601   & 5.7615   & 5.7700   & -25.3605   & 21.267   \\
   & 9906622166470786   & 338.162037   & 1.849774   & 5.8218   & 5.8400   & -25.2867   & 21.322   \\
   & 9907734017606423   & 211.936586   & 37.020140   & 5.9598   & 5.9800   & -25.2133   & 21.259   \\
   & 9906621545649780   & 129.980738   & 0.265077   & 5.8399   & 5.8400   & -25.1760   & 21.438   \\
   & 9906619641300900   & 61.032644   & -4.693012   & 5.8914   & 5.9500   & -25.1633   & 21.167   \\
   & 9907733938113196   & 193.603042   & 36.658985   & 5.7798   & 5.8808   & -25.1497   & 21.456   \\
   & 9906625398310973   & 138.737750   & 10.474155   & 6.0593   & 6.0700   & -25.1259   & 21.226   \\
\hline
\end{longtable}
\clearpage

\endgroup

\clearpage
\twocolumngrid

\bibliography{bibliography}

@ARTICLE{Meisner2018,
       author = {{Meisner}, A.~M. and {Lang}, D. and {Schlegel}, D.~J.},
        title = "{Another unWISE Update: The Deepest Ever Full-sky Maps at 3-5{\,}{\ensuremath{\mu}}m}",
      journal = {Research Notes of the American Astronomical Society},
         year = 2018,
        month = jan,
       volume = {2},
       number = {1},
          eid = {1},
        pages = {1},
          doi = {10.3847/2515-5172/aaa4bc},
archivePrefix = {arXiv},
       eprint = {1801.03566},
 primaryClass = {astro-ph.IM},
       adsurl = {https://ui.adsabs.harvard.edu/abs/2018RNAAS...2....1M}
}

@ARTICLE{Meisner2017,
       author = {{Meisner}, A.~M. and {Lang}, D. and {Schlegel}, D.~J.},
        title = "{Deep Full-sky Coadds from Three Years of WISE and NEOWISE Observations}",
      journal = {\aj},
         year = 2017,
        month = oct,
       volume = {154},
       number = {4},
          eid = {161},
        pages = {161},
          doi = {10.3847/1538-3881/aa894e},
archivePrefix = {arXiv},
       eprint = {1705.06746},
 primaryClass = {astro-ph.IM},
       adsurl = {https://ui.adsabs.harvard.edu/abs/2017AJ....154..161M}
}

@article{Mainzer2014,
   title={INITIAL PERFORMANCE OF THE
                    <i>NEOWISE</i>
                    REACTIVATION MISSION},
   volume={792},
   ISSN={1538-4357},
   url={http://dx.doi.org/10.1088/0004-637X/792/1/30},
   DOI={10.1088/0004-637x/792/1/30},
   number={1},
   journal={The Astrophysical Journal},
   publisher={American Astronomical Society},
   author={Mainzer, A. and Bauer, J. and Cutri, R. M. and Grav, T. and Masiero, J. and Beck, R. and Clarkson, P. and Conrow, T. and Dailey, J. and Eisenhardt, P. and Fabinsky, B. and Fajardo-Acosta, S. and Fowler, J. and Gelino, C. and Grillmair, C. and Heinrichsen, I. and Kendall, M. and Kirkpatrick, J. Davy and Liu, F. and Masci, F. and McCallon, H. and Nugent, C. R. and Papin, M. and Rice, E. and Royer, D. and Ryan, T. and Sevilla, P. and Sonnett, S. and Stevenson, R. and Thompson, D. B. and Wheelock, S. and Wiemer, D. and Wittman, M. and Wright, E. and Yan, L.},
   year={2014},
   month=Aug, pages={30} }

@article{Mortlock2011,
   title={Probabilistic selection of high-redshift quasars: Probabilistic quasar selection},
   volume={419},
   ISSN={0035-8711},
   url={http://dx.doi.org/10.1111/j.1365-2966.2011.19710.x},
   DOI={10.1111/j.1365-2966.2011.19710.x},
   number={1},
   journal={Monthly Notices of the Royal Astronomical Society},
   publisher={Oxford University Press (OUP)},
   author={Mortlock, Daniel J. and Patel, Mitesh and Warren, Stephen J. and Hewett, Paul C. and Venemans, Bram P. and McMahon, Richard G. and Simpson, Chris},
   year={2011},
   month=Oct, pages={390–410} }

@ARTICLE{ZhangC2026c,
       author = {{Zhang}, Chenxuan and {Zhang}, Huanian and {Wu}, Qingwen},
        title = "{Spectroscopy-informed Deep Learning Searches for Photometric Little Red Dots in JWST Surveys}",
      journal = {arXiv e-prints},
         year = 2026,
        month = nov,
          eid = {arXiv:2611.06026},
        pages = {arXiv:2611.06026},
archivePrefix = {arXiv},
       eprint = {2611.06026},
 primaryClass = {astro-ph.GA},
       adsurl = {https://ui.adsabs.harvard.edu/abs/2026arXiv261106026Z}
}

@ARTICLE{Yang2026,
       author = {{Yang}, D. and {Hennawi}, J.~F. and {Guarneri}, F. and {Wolf}, J. and {Belladitta}, S. and {Schindler}, J.-T. and {Hughes}, A.~C.~N. and {Ba{\~n}ados}, E. and {Mortlock}, D.~J. and {Yang}, J. and {Wang}, F. and {Fan}, X. and {Jahnke}, K. and {Stern}, D. and {Willott}, C.~J. and {Barth}, A.~J. and {Rottgering}, H.~J.~A. and {Varadaraj}, R.~G. and {Decarli}, R. and {Eilers}, A.-C. and {Ezziati}, M. and {Fu}, Y. and {Huang}, J. and {Jin}, X. and {Kang}, Y. and {Martinez-Ramirez}, L.~N. and {Matsuoka}, Y. and {Onoue}, M. and {Pello}, R. and {Remigio}, R.~P. and {Tee}, W.~L. and {Venemans}, B. and {Vietri}, G. and {Wang}, B. and {Abbo}, L.~J. and {Atek}, H. and {Bisogni}, S. and {Bosman}, S.~E.~I. and {Bowler}, R.~A.~A. and {Conselice}, C.~J. and {Davies}, F.~B. and {Gutierrez}, C.~M. and {Harikane}, Y. and {Rubinur}, K. and {Lovell}, C.~C. and {Magliocchetti}, M. and {Matthee}, J. and {Ricci}, F. and {Scialpi}, M. and {Scott}, D. and {Spinoglio}, L. and {Tarsitano}, F. and {Toba}, Y. and {Walter}, F. and {Weaver}, J.~R. and {Zamorani}, G. and {Altieri}, B. and {Amara}, A. and {Andreon}, S. and {Aussel}, H. and {Baccigalupi}, C. and {Baldi}, M. and {Balestra}, A. and {Bardelli}, S. and {Battaglia}, P. and {Biviano}, A. and {Branchini}, E. and {Brescia}, M. and {Camera}, S. and {Ca{\~n}as-Herrera}, G. and {Capobianco}, V. and {Carbone}, C. and {Carretero}, J. and {Castellano}, M. and {Castignani}, G. and {Cavuoti}, S. and {Chambers}, K.~C. and {Cimatti}, A. and {Colodro-Conde}, C. and {Congedo}, G. and {Conversi}, L. and {Copin}, Y. and {Courbin}, F. and {Courtois}, H.~M. and {Cropper}, M. and {Cuillandre}, J.-C. and {Degaudenzi}, H. and {De Lucia}, G. and {Dolding}, C. and {Dole}, H. and {Douspis}, M. and {Dubath}, F. and {Dupac}, X. and {Dusini}, S. and {Escoffier}, S. and {Farina}, M. and {Farinelli}, R. and {Ferriol}, S. and {Finelli}, F. and {Fourmanoit}, N. and {Frailis}, M. and {Franceschi}, E. and {Fumana}, M. and {Galeotta}, S. and {George}, K. and {Gillis}, B. and {Giocoli}, C. and {G{\'o}mez-Alvarez}, P. and {Gracia-Carpio}, J. and {Grazian}, A. and {Grupp}, F. and {Guzzo}, L. and {Gwyn}, S. and {Haugan}, S.~V.~H. and {Hoekstra}, H. and {Holmes}, W. and {Hook}, I.~M. and {Hormuth}, F. and {Hornstrup}, A. and {Jhabvala}, M. and {Kermiche}, S. and {Kubik}, B. and {Kuijken}, K. and {K{\"u}mmel}, M. and {Kunz}, M. and {Kurki-Suonio}, H. and {Le Brun}, A.~M.~C. and {Ligori}, S. and {Lilje}, P.~B. and {Lindholm}, V. and {Lloro}, I. and {Mainetti}, G. and {Maino}, D. and {Maiorano}, E. and {Mansutti}, O. and {Marggraf}, O. and {Martinelli}, M. and {Martinet}, N. and {Marulli}, F. and {Massey}, R.~J. and {McCracken}, H.~J. and {Medinaceli}, E. and {Mei}, S. and {Mellier}, Y. and {Meneghetti}, M. and {Merlin}, E. and {Meylan}, G. and {Mohr}, J.~J. and {Mora}, A. and {Moresco}, M. and {Moscardini}, L. and {Munari}, E. and {Nakajima}, R. and {Neissner}, C. and {Nichol}, R.~C. and {Niemi}, S.-M. and {Padilla}, C. and {Paltani}, S. and {Pasian}, F. and {Pedersen}, K. and {Percival}, W.~J. and {Pettorino}, V. and {Pires}, S. and {Polenta}, G. and {Poncet}, M. and {Popa}, L.~A. and {Pozzetti}, L. and {Racca}, G.~D. and {Raison}, F. and {Rebolo}, R. and {Renzi}, A. and {Rhodes}, J. and {Riccio}, G. and {Rix}, H.-W. and {Romelli}, E. and {Roncarelli}, M. and {Rosset}, C. and {Rusholme}, B. and {Saglia}, R. and {Sakr}, Z. and {Sapone}, D. and {Sauvage}, M. and {Schirmer}, M. and {Schneider}, P. and {Schrabback}, T. and {Secroun}, A. and {Seidel}, G. and {Serrano}, S. and {Sihvola}, E. and {Simon}, P. and {Sirignano}, C. and {Sirri}, G. and {Stanco}, L. and {Steinwagner}, J. and {Tallada-Cresp{\'\i}}, P. and {Tereno}, I. and {Tessore}, N. and {Toft}, S. and {Toledo-Moreo}, R. and {Torradeflot}, F.},
        title = "{Euclid: Discovery of 31 new quasars at 6.6 < z < 7.8}",
      journal = {\aap},
         year = 2026,
        month = jul,
       volume = {711},
          eid = {A104},
        pages = {A104},
          doi = {10.1051/0004-6361/202658883},
archivePrefix = {arXiv},
       eprint = {2607.03432},
 primaryClass = {astro-ph.GA},
       adsurl = {https://ui.adsabs.harvard.edu/abs/2026A&A...711A.104Y}
}

@ARTICLE{Bañados2016,
       author = {{Ba{\~n}ados}, E. and {Venemans}, B.~P. and {Decarli}, R. and {Farina}, E.~P. and {Mazzucchelli}, C. and {Walter}, F. and {Fan}, X. and {Stern}, D. and {Schlafly}, E. and {Chambers}, K.~C. and {Rix}, H. -W. and {Jiang}, L. and {McGreer}, I. and {Simcoe}, R. and {Wang}, F. and {Yang}, J. and {Morganson}, E. and {De Rosa}, G. and {Greiner}, J. and {Balokovi{\'c}}, M. and {Burgett}, W.~S. and {Cooper}, T. and {Draper}, P.~W. and {Flewelling}, H. and {Hodapp}, K.~W. and {Jun}, H.~D. and {Kaiser}, N. and {Kudritzki}, R. -P. and {Magnier}, E.~A. and {Metcalfe}, N. and {Miller}, D. and {Schindler}, J. -T. and {Tonry}, J.~L. and {Wainscoat}, R.~J. and {Waters}, C. and {Yang}, Q.},
        title = "{The Pan-STARRS1 Distant z > 5.6 Quasar Survey: More than 100 Quasars within the First Gyr of the Universe}",
      journal = {\apjs},
         year = 2016,
        month = nov,
       volume = {227},
       number = {1},
          eid = {11},
        pages = {11},
          doi = {10.3847/0067-0049/227/1/11},
archivePrefix = {arXiv},
       eprint = {1608.03279},
 primaryClass = {astro-ph.GA},
       adsurl = {https://ui.adsabs.harvard.edu/abs/2016ApJS..227...11B}
}

@ARTICLE{Matsuoka2023,
       author = {{Matsuoka}, Yoshiki and {Onoue}, Masafusa and {Iwasawa}, Kazushi and {Strauss}, Michael A. and {Kashikawa}, Nobunari and {Izumi}, Takuma and {Nagao}, Tohru and {Imanishi}, Masatoshi and {Akiyama}, Masayuki and {Silverman}, John D. and {Asami}, Naoko and {Bosch}, James and {Furusawa}, Hisanori and {Goto}, Tomotsugu and {Gunn}, James E. and {Harikane}, Yuichi and {Ikeda}, Hiroyuki and {Inayoshi}, Kohei and {Ishimoto}, Rikako and {Kawaguchi}, Toshihiro and {Kikuta}, Satoshi and {Kohno}, Kotaro and {Komiyama}, Yutaka and {Lee}, Chien-Hsiu and {Lupton}, Robert H. and {Minezaki}, Takeo and {Miyazaki}, Satoshi and {Murayama}, Hitoshi and {Nishizawa}, Atsushi J. and {Oguri}, Masamune and {Ono}, Yoshiaki and {Oogi}, Taira and {Ouchi}, Masami and {Price}, Paul A. and {Sameshima}, Hiroaki and {Sugiyama}, Naoshi and {Tait}, Philip J. and {Takada}, Masahiro and {Takahashi}, Ayumi and {Takata}, Tadafumi and {Tanaka}, Masayuki and {Toba}, Yoshiki and {Wang}, Shiang-Yu and {Yamashita}, Takuji},
        title = "{Quasar Luminosity Function at z = 7}",
      journal = {\apjl},
         year = 2023,
        month = jun,
       volume = {949},
       number = {2},
          eid = {L42},
        pages = {L42},
          doi = {10.3847/2041-8213/acd69f},
archivePrefix = {arXiv},
       eprint = {2305.11225},
 primaryClass = {astro-ph.GA},
       adsurl = {https://ui.adsabs.harvard.edu/abs/2023ApJ...949L..42M}
}

@ARTICLE{ZhangC2026b,
       author = {{Zhang}, Chenxuan and {Zhang}, Huanian and {Wu}, Qingwen and {Ho}, Luis C. and {Wang}, Jian-Min},
        title = "{Reduced incidence of little red dots at z < 3 based on number density and halo mass evolution}",
      journal = {Nature Astronomy},
         year = 2026,
        month = oct,
          doi = {10.1038/s41550-026-03001-6},
archivePrefix = {arXiv},
       eprint = {2606.02773},
 primaryClass = {astro-ph.GA},
       adsurl = {https://ui.adsabs.harvard.edu/abs/2026NatAs.tmp..229Z}
}

@ARTICLE{Zhangchenxuan2026,
       author = {{Zhang}, Chenxuan and {Wu}, Qingwen and {Fan}, Xiao and {Ho}, Luis C. and {Wu}, Jiancheng and {Zhang}, Huanian and {Lyu}, Bing and {Cao}, Xinwu and {Wang}, Jianmin},
        title = "{The composite spectrum of little red dots from a standard inner disk and an unstable outer disk}",
      journal = {Nature Astronomy},
         year = 2026,
        month = may,
       volume = {10},
        pages = {753-761},
          doi = {10.1038/s41550-026-02785-x},
archivePrefix = {arXiv},
       eprint = {2505.12719},
 primaryClass = {astro-ph.HE},
       adsurl = {https://ui.adsabs.harvard.edu/abs/2026NatAs..10..753Z}
}

@ARTICLE{PS1dr12016,
       author = {{Chambers}, K.~C. and {Magnier}, E.~A. and {Metcalfe}, N. and {Flewelling}, H.~A. and {Huber}, M.~E. and {Waters}, C.~Z. and {Denneau}, L. and {Draper}, P.~W. and {Farrow}, D. and {Finkbeiner}, D.~P. and {Holmberg}, C. and {Koppenhoefer}, J. and {Price}, P.~A. and {Rest}, A. and {Saglia}, R.~P. and {Schlafly}, E.~F. and {Smartt}, S.~J. and {Sweeney}, W. and {Wainscoat}, R.~J. and {Burgett}, W.~S. and {Chastel}, S. and {Grav}, T. and {Heasley}, J.~N. and {Hodapp}, K.~W. and {Jedicke}, R. and {Kaiser}, N. and {Kudritzki}, R. -P. and {Luppino}, G.~A. and {Lupton}, R.~H. and {Monet}, D.~G. and {Morgan}, J.~S. and {Onaka}, P.~M. and {Shiao}, B. and {Stubbs}, C.~W. and {Tonry}, J.~L. and {White}, R. and {Ba{\~n}ados}, E. and {Bell}, E.~F. and {Bender}, R. and {Bernard}, E.~J. and {Boegner}, M. and {Boffi}, F. and {Botticella}, M.~T. and {Calamida}, A. and {Casertano}, S. and {Chen}, W. -P. and {Chen}, X. and {Cole}, S. and {Deacon}, N. and {Frenk}, C. and {Fitzsimmons}, A. and {Gezari}, S. and {Gibbs}, V. and {Goessl}, C. and {Goggia}, T. and {Gourgue}, R. and {Goldman}, B. and {Grant}, P. and {Grebel}, E.~K. and {Hambly}, N.~C. and {Hasinger}, G. and {Heavens}, A.~F. and {Heckman}, T.~M. and {Henderson}, R. and {Henning}, T. and {Holman}, M. and {Hopp}, U. and {Ip}, W. -H. and {Isani}, S. and {Jackson}, M. and {Keyes}, C.~D. and {Koekemoer}, A.~M. and {Kotak}, R. and {Le}, D. and {Liska}, D. and {Long}, K.~S. and {Lucey}, J.~R. and {Liu}, M. and {Martin}, N.~F. and {Masci}, G. and {McLean}, B. and {Mindel}, E. and {Misra}, P. and {Morganson}, E. and {Murphy}, D.~N.~A. and {Obaika}, A. and {Narayan}, G. and {Nieto-Santisteban}, M.~A. and {Norberg}, P. and {Peacock}, J.~A. and {Pier}, E.~A. and {Postman}, M. and {Primak}, N. and {Rae}, C. and {Rai}, A. and {Riess}, A. and {Riffeser}, A. and {Rix}, H.~W. and {R{\"o}ser}, S. and {Russel}, R. and {Rutz}, L. and {Schilbach}, E. and {Schultz}, A.~S.~B. and {Scolnic}, D. and {Strolger}, L. and {Szalay}, A. and {Seitz}, S. and {Small}, E. and {Smith}, K.~W. and {Soderblom}, D.~R. and {Taylor}, P. and {Thomson}, R. and {Taylor}, A.~N. and {Thakar}, A.~R. and {Thiel}, J. and {Thilker}, D. and {Unger}, D. and {Urata}, Y. and {Valenti}, J. and {Wagner}, J. and {Walder}, T. and {Walter}, F. and {Watters}, S.~P. and {Werner}, S. and {Wood-Vasey}, W.~M. and {Wyse}, R.},
        title = "{The Pan-STARRS1 Surveys}",
      journal = {arXiv e-prints},
         year = 2016,
        month = dec,
          eid = {arXiv:1612.05560},
        pages = {arXiv:1612.05560},
          doi = {10.48550/arXiv.1612.05560},
archivePrefix = {arXiv},
       eprint = {1612.05560},
 primaryClass = {astro-ph.IM},
       adsurl = {https://ui.adsabs.harvard.edu/abs/2016arXiv161205560C}
}

@ARTICLE{DESIDR12025,
       author = {{DESI Collaboration} and {Abdul-Karim}, M. and {Adame}, A.~G. and others},
        title = "{Data Release 1 of the Dark Energy Spectroscopic Instrument}",
      journal = {arXiv e-prints},
         year = 2025,
        month = mar,
          eid = {arXiv:2503.14745},
        pages = {arXiv:2503.14745},
          doi = {10.48550/arXiv.2503.14745},
archivePrefix = {arXiv},
       eprint = {2503.14745},
 primaryClass = {astro-ph.CO},
       adsurl = {https://ui.adsabs.harvard.edu/abs/2025arXiv250314745D}
}

@ARTICLE{Ye2024,
       author = {{Ye}, Guangping and {Zhang}, Huanian and {Wu}, Qingwen},
        title = "{Machine Learning{\textendash}based Search of High-redshift Quasars}",
      journal = {\apjs},
         year = 2024,
        month = nov,
       volume = {275},
       number = {1},
          eid = {19},
        pages = {19},
          doi = {10.3847/1538-4365/ad79ee},
archivePrefix = {arXiv},
       eprint = {2409.02167},
 primaryClass = {astro-ph.GA},
       adsurl = {https://ui.adsabs.harvard.edu/abs/2024ApJS..275...19Y}
}

@ARTICLE{OKE1,
       author = {{Oke}, J.~B.},
        title = "{Photoelectric Spectrophotometry of Stars Suitable for Standards.}",
      journal = {\apj},
         year = 1964,
        month = aug,
       volume = {140},
        pages = {689},
          doi = {10.1086/147960},
       adsurl = {https://ui.adsabs.harvard.edu/abs/1964ApJ...140..689O}
}

@ARTICLE{OKE2,
       author = {{Oke}, J.~B. and {Gunn}, J.~E.},
        title = "{Secondary standard stars for absolute spectrophotometry.}",
      journal = {\apj},
         year = 1983,
        month = mar,
       volume = {266},
        pages = {713-717},
          doi = {10.1086/160817},
       adsurl = {https://ui.adsabs.harvard.edu/abs/1983ApJ...266..713O}
}

@ARTICLE{Schlafly2011,
       author = {{Schlafly}, Edward F. and {Finkbeiner}, Douglas P.},
        title = "{Measuring Reddening with Sloan Digital Sky Survey Stellar Spectra and Recalibrating SFD}",
      journal = {\apj},
         year = 2011,
        month = aug,
       volume = {737},
       number = {2},
          eid = {103},
        pages = {103},
          doi = {10.1088/0004-637X/737/2/103},
archivePrefix = {arXiv},
       eprint = {1012.4804},
 primaryClass = {astro-ph.GA},
       adsurl = {https://ui.adsabs.harvard.edu/abs/2011ApJ...737..103S}
}

@ARTICLE{Wang2019,
       author = {{Wang}, Feige and {Yang}, Jinyi and {Fan}, Xiaohui and {Wu}, Xue-Bing and {Yue}, Minghao and {Li}, Jiang-Tao and {Bian}, Fuyan and {Jiang}, Linhua and {Ba{\~n}ados}, Eduardo and {Schindler}, Jan-Torge and {Findlay}, Joseph R. and {Davies}, Frederick B. and {Decarli}, Roberto and {Farina}, Emanuele P. and {Green}, Richard and {Hennawi}, Joseph F. and {Huang}, Yun-Hsin and {Mazzuccheli}, Chiara and {McGreer}, Ian D. and {Venemans}, Bram and {Walter}, Fabian and {Dye}, Simon and {Lyke}, Brad W. and {Myers}, Adam D. and {Nunez}, Evan Haze},
        title = "{Exploring Reionization-era Quasars. III. Discovery of 16 Quasars at 6.4 {\ensuremath{\lesssim}} z {\ensuremath{\lesssim}} 6.9 with DESI Legacy Imaging Surveys and the UKIRT Hemisphere Survey and Quasar Luminosity Function at z {\ensuremath{\sim}} 6.7}",
      journal = {\apj},
         year = 2019,
        month = oct,
       volume = {884},
       number = {1},
          eid = {30},
        pages = {30},
          doi = {10.3847/1538-4357/ab2be5},
archivePrefix = {arXiv},
       eprint = {1810.11926},
 primaryClass = {astro-ph.GA},
       adsurl = {https://ui.adsabs.harvard.edu/abs/2019ApJ...884...30W}
}

@ARTICLE{Kim2020,
       author = {{Kim}, Yongjung and {Im}, Myungshin and {Jeon}, Yiseul and {Kim}, Minjin and {Pak}, Soojong and {Hyun}, Minhee and {Taak}, Yoon Chan and {Shin}, Suhyun and {Lim}, Gu and {Paek}, Gregory S.~H. and {Paek}, Insu and {Jiang}, Linhua and {Choi}, Changsu and {Hong}, Jueun and {Ji}, Tae-Geun and {Jun}, Hyunsung D. and {Karouzos}, Marios and {Kim}, Dohyeong and {Kim}, Duho and {Kim}, Jae-Woo and {Kim}, Ji Hoon and {Lee}, Hye-In and {Lee}, Seong-Kook and {Park}, Won-Kee and {Yoon}, Yongmin and {Byeon}, Seoyeon and {Hwang}, Sungyong and {Kim}, Joonho and {Kim}, Sophia and {Park}, Woojin},
        title = "{The Infrared Medium-deep Survey. VIII. Quasar Luminosity Function at z {\ensuremath{\sim}} 5}",
      journal = {\apj},
         year = 2020,
        month = dec,
       volume = {904},
       number = {2},
          eid = {111},
        pages = {111},
          doi = {10.3847/1538-4357/abc0ea},
archivePrefix = {arXiv},
       eprint = {2010.05859},
 primaryClass = {astro-ph.GA},
       adsurl = {https://ui.adsabs.harvard.edu/abs/2020ApJ...904..111K}
}

@ARTICLE{Shin2020,
       author = {{Shin}, Suhyun and {Im}, Myungshin and {Kim}, Yongjung and {Hyun}, Minhee and {Pak}, Soojong and {Jeon}, Yiseul and {Ji}, Tae-Geun and {Ahn}, Hojae and {Byeon}, Seoyeon and {Han}, Jimin and {Hwang}, Sungyong and {Kim}, Sophia and {Lim}, Gu and {Paek}, Insu and {Paek}, Gregory S.~H. and {Taak}, Yoon Chan and {Choi}, Changsu and {Hong}, Jueun and {Jun}, Hyunsung David and {Kim}, Dohyeong and {Kim}, Duho and {Kim}, Minjin and {Kim}, Jae-Woo and {Kim}, Ji Hoon and {Lee}, Hye-In and {Lee}, Seong-Kook and {Park}, Won-Kee and {Park}, Woojin and {Yoon}, Yongmin},
        title = "{The Infrared Medium-deep Survey. VII. Faint Quasars at z {\ensuremath{\sim}} 5 in the ELAIS-N1 Field}",
      journal = {\apj},
         year = 2020,
        month = apr,
       volume = {893},
       number = {1},
          eid = {45},
        pages = {45},
          doi = {10.3847/1538-4357/ab7bde},
archivePrefix = {arXiv},
       eprint = {2003.00709},
 primaryClass = {astro-ph.GA},
       adsurl = {https://ui.adsabs.harvard.edu/abs/2020ApJ...893...45S}
}

@ARTICLE{Schlegel1998,
       author = {{Schlegel}, David J. and {Finkbeiner}, Douglas P. and {Davis}, Marc},
        title = "{Maps of Dust Infrared Emission for Use in Estimation of Reddening and Cosmic Microwave Background Radiation Foregrounds}",
      journal = {\apj},
         year = 1998,
        month = jun,
       volume = {500},
       number = {2},
        pages = {525-553},
          doi = {10.1086/305772},
archivePrefix = {arXiv},
       eprint = {astro-ph/9710327},
 primaryClass = {astro-ph},
       adsurl = {https://ui.adsabs.harvard.edu/abs/1998ApJ...500..525S}
}

@ARTICLE{Fitzpatrick1999,
       author = {{Fitzpatrick}, Edward L.},
        title = "{Correcting for the Effects of Interstellar Extinction}",
      journal = {\pasp},
         year = 1999,
        month = jan,
       volume = {111},
       number = {755},
        pages = {63-75},
          doi = {10.1086/316293},
archivePrefix = {arXiv},
       eprint = {astro-ph/9809387},
 primaryClass = {astro-ph},
       adsurl = {https://ui.adsabs.harvard.edu/abs/1999PASP..111...63F}
}

@ARTICLE{Levi2013,
       author = {{Levi}, Michael and {Bebek}, Chris and {Beers}, Timothy and {Blum}, Robert and {Cahn}, Robert and {Eisenstein}, Daniel and {Flaugher}, Brenna and {Honscheid}, Klaus and {Kron}, Richard and {Lahav}, Ofer and {McDonald}, Patrick and {Roe}, Natalie and {Schlegel}, David and {representing the DESI collaboration}},
        title = "{The DESI Experiment, a whitepaper for Snowmass 2013}",
      journal = {arXiv e-prints},
         year = 2013,
        month = aug,
          eid = {arXiv:1308.0847},
        pages = {arXiv:1308.0847},
          doi = {10.48550/arXiv.1308.0847},
archivePrefix = {arXiv},
       eprint = {1308.0847},
 primaryClass = {astro-ph.CO},
       adsurl = {https://ui.adsabs.harvard.edu/abs/2013arXiv1308.0847L}
}

@ARTICLE{DESIvalid,
       author = {{DESI Collaboration} and {Adame}, A.~G. and {Aguilar}, J. and {Ahlen}, S. and {Alam}, S. and {Aldering}, G. and {Alexander}, D.~M. and {Alfarsy}, R. and {Allende Prieto}, C. and {Alvarez}, M. and et al.},
        title = "{Validation of the Scientific Program for the Dark Energy Spectroscopic Instrument}",
      journal = {\aj},
         year = 2024,
        month = feb,
       volume = {167},
       number = {2},
          eid = {62},
        pages = {62},
          doi = {10.3847/1538-3881/ad0b08},
archivePrefix = {arXiv},
       eprint = {2306.06307},
 primaryClass = {astro-ph.CO},
       adsurl = {https://ui.adsabs.harvard.edu/abs/2024AJ....167...62D}
}

@ARTICLE{DESIover,
       author = {{DESI Collaboration} and {Abareshi}, B. and {Aguilar}, J. and {Ahlen}, S. and {Alam}, Shadab and {Alexander}, David M. and {Alfarsy}, R. and {Allen}, L. and {Allende Prieto}, C. and {Alves}, O. and et al.},
        title = "{Overview of the Instrumentation for the Dark Energy Spectroscopic Instrument}",
      journal = {\aj},
         year = 2022,
        month = nov,
       volume = {164},
       number = {5},
          eid = {207},
        pages = {207},
          doi = {10.3847/1538-3881/ac882b},
archivePrefix = {arXiv},
       eprint = {2205.10939},
 primaryClass = {astro-ph.IM},
       adsurl = {https://ui.adsabs.harvard.edu/abs/2022AJ....164..207D}
}

@ARTICLE{DESI1,
       author = {{DESI Collaboration} and {Aghamousa}, Amir and {Aguilar}, Jessica and {Ahlen}, Steve and {Alam}, Shadab and {Allen}, Lori E. and {Allende Prieto}, Carlos and {Annis}, James and {Bailey}, Stephen and {Balland}, Christophe and {Ballester}, Otger and {Baltay}, Charles and {Beaufore}, Lucas and {Bebek}, Chris and {Beers}, Timothy C. and {Bell}, Eric F. and {Bernal}, Jos{\'e} Luis and {Besuner}, Robert and {Beutler}, Florian and {Blake}, Chris and {Bleuler}, Hannes and {Blomqvist}, Michael and {Blum}, Robert and {Bolton}, Adam S. and {Briceno}, Cesar and {Brooks}, David and {Brownstein}, Joel R. and {Buckley-Geer}, Elizabeth and {Burden}, Angela and {Burtin}, Etienne and {Busca}, Nicolas G. and {Cahn}, Robert N. and {Cai}, Yan-Chuan and {Cardiel-Sas}, Laia and {Carlberg}, Raymond G. and {Carton}, Pierre-Henri and {Casas}, Ricard and {Castander}, Francisco J. and {Cervantes-Cota}, Jorge L. and {Claybaugh}, Todd M. and {Close}, Madeline and {Coker}, Carl T. and {Cole}, Shaun and {Comparat}, Johan and {Cooper}, Andrew P. and {Cousinou}, M. -C. and {Crocce}, Martin and {Cuby}, Jean-Gabriel and {Cunningham}, Daniel P. and {Davis}, Tamara M. and {Dawson}, Kyle S. and {de la Macorra}, Axel and {De Vicente}, Juan and {Delubac}, Timoth{\'e}e and {Derwent}, Mark and {Dey}, Arjun and {Dhungana}, Govinda and {Ding}, Zhejie and {Doel}, Peter and {Duan}, Yutong T. and {Ealet}, Anne and {Edelstein}, Jerry and {Eftekharzadeh}, Sarah and {Eisenstein}, Daniel J. and {Elliott}, Ann and {Escoffier}, St{\'e}phanie and {Evatt}, Matthew and {Fagrelius}, Parker and {Fan}, Xiaohui and {Fanning}, Kevin and {Farahi}, Arya and {Farihi}, Jay and {Favole}, Ginevra and {Feng}, Yu and {Fernandez}, Enrique and {Findlay}, Joseph R. and {Finkbeiner}, Douglas P. and {Fitzpatrick}, Michael J. and {Flaugher}, Brenna and {Flender}, Samuel and {Font-Ribera}, Andreu and {Forero-Romero}, Jaime E. and {Fosalba}, Pablo and {Frenk}, Carlos S. and {Fumagalli}, Michele and {Gaensicke}, Boris T. and {Gallo}, Giuseppe and {Garcia-Bellido}, Juan and {Gaztanaga}, Enrique and {Pietro Gentile Fusillo}, Nicola and {Gerard}, Terry and {Gershkovich}, Irena and {Giannantonio}, Tommaso and {Gillet}, Denis and {Gonzalez-de-Rivera}, Guillermo and {Gonzalez-Perez}, Violeta and {Gott}, Shelby and {Graur}, Or and {Gutierrez}, Gaston and {Guy}, Julien and {Habib}, Salman and {Heetderks}, Henry and {Heetderks}, Ian and {Heitmann}, Katrin and {Hellwing}, Wojciech A. and {Herrera}, David A. and {Ho}, Shirley and {Holland}, Stephen and {Honscheid}, Klaus and {Huff}, Eric and {Hutchinson}, Timothy A. and {Huterer}, Dragan and {Hwang}, Ho Seong and {Illa Laguna}, Joseph Maria and {Ishikawa}, Yuzo and {Jacobs}, Dianna and {Jeffrey}, Niall and {Jelinsky}, Patrick and {Jennings}, Elise and {Jiang}, Linhua and {Jimenez}, Jorge and {Johnson}, Jennifer and {Joyce}, Richard and {Jullo}, Eric and {Juneau}, St{\'e}phanie and {Kama}, Sami and {Karcher}, Armin and {Karkar}, Sonia and {Kehoe}, Robert and {Kennamer}, Noble and {Kent}, Stephen and {Kilbinger}, Martin and {Kim}, Alex G. and {Kirkby}, David and {Kisner}, Theodore and {Kitanidis}, Ellie and {Kneib}, Jean-Paul and {Koposov}, Sergey and {Kovacs}, Eve and {Koyama}, Kazuya and {Kremin}, Anthony and {Kron}, Richard and {Kronig}, Luzius and {Kueter-Young}, Andrea and {Lacey}, Cedric G. and {Lafever}, Robin and {Lahav}, Ofer and {Lambert}, Andrew and {Lampton}, Michael and {Landriau}, Martin and {Lang}, Dustin and {Lauer}, Tod R. and {Le Goff}, Jean-Marc and {Le Guillou}, Laurent and {Le Van Suu}, Auguste and {Lee}, Jae Hyeon and {Lee}, Su-Jeong and {Leitner}, Daniela and {Lesser}, Michael and {Levi}, Michael E. and {L'Huillier}, Benjamin and {Li}, Baojiu and {Liang}, Ming and {Lin}, Huan and {Linder}, Eric and {Loebman}, Sarah R. and {Luki{\'c}}, Zarija and {Ma}, Jun and {MacCrann}, Niall and {Magneville}, Christophe and {Makarem}, Laleh and {Manera}, Marc and {Manser}, Christopher J. and {Marshall}, Robert and {Martini}, Paul and {Massey}, Richard and {Matheson}, Thomas and {McCauley}, Jeremy and {McDonald}, Patrick and {McGreer}, Ian D. and {Meisner}, Aaron and {Metcalfe}, Nigel and {Miller}, Timothy N. and {Miquel}, Ramon and {Moustakas}, John and {Myers}, Adam and {Naik}, Milind and {Newman}, Jeffrey A. and {Nichol}, Robert C. and {Nicola}, Andrina and {Nicolati da Costa}, Luiz and {Nie}, Jundan and {Niz}, Gustavo and {Norberg}, Peder and {Nord}, Brian and {Norman}, Dara and {Nugent}, Peter and {O'Brien}, Thomas and {Oh}, Minji and {Olsen}, Knut A.~G. and {Padilla}, Cristobal and {Padmanabhan}, Hamsa and {Padmanabhan}, Nikhil and {Palanque-Delabrouille}, Nathalie and {Palmese}, Antonella and {Pappalardo}, Daniel and {P{\^a}ris}, Isabelle and {Park}, Changbom and {Patej}, Anna and {Peacock}, John A. and {Peiris}, Hiranya V. and {Peng}, Xiyan and {Percival}, Will J. and {Perruchot}, Sandrine and {Pieri}, Matthew M. and {Pogge}, Richard and {Pollack}, Jennifer E. and {Poppett}, Claire and {Prada}, Francisco and {Prakash}, Abhishek and {Probst}, Ronald G. and {Rabinowitz}, David and {Raichoor}, Anand and {Ree}, Chang Hee and {Refregier}, Alexandre and {Regal}, Xavier and {Reid}, Beth and {Reil}, Kevin and {Rezaie}, Mehdi and {Rockosi}, Constance M. and {Roe}, Natalie and {Ronayette}, Samuel and {Roodman}, Aaron and {Ross}, Ashley J. and {Ross}, Nicholas P. and {Rossi}, Graziano and {Rozo}, Eduardo and {Ruhlmann-Kleider}, Vanina and {Rykoff}, Eli S. and {Sabiu}, Cristiano and {Samushia}, Lado and {Sanchez}, Eusebio and {Sanchez}, Javier and {Schlegel}, David J. and {Schneider}, Michael and {Schubnell}, Michael and {Secroun}, Aur{\'e}lia and {Seljak}, Uros and {Seo}, Hee-Jong and {Serrano}, Santiago and {Shafieloo}, Arman and {Shan}, Huanyuan and {Sharples}, Ray and {Sholl}, Michael J. and {Shourt}, William V. and {Silber}, Joseph H. and {Silva}, David R. and {Sirk}, Martin M. and {Slosar}, Anze and {Smith}, Alex and {Smoot}, George F. and {Som}, Debopam and {Song}, Yong-Seon and {Sprayberry}, David and {Staten}, Ryan and {Stefanik}, Andy and {Tarle}, Gregory and {Sien Tie}, Suk and {Tinker}, Jeremy L. and {Tojeiro}, Rita and {Valdes}, Francisco and {Valenzuela}, Octavio and {Valluri}, Monica and {Vargas-Magana}, Mariana and {Verde}, Licia and {Walker}, Alistair R. and {Wang}, Jiali and {Wang}, Yuting and {Weaver}, Benjamin A. and {Weaverdyck}, Curtis and {Wechsler}, Risa H. and {Weinberg}, David H. and {White}, Martin and {Yang}, Qian and {Yeche}, Christophe and {Zhang}, Tianmeng and {Zhao}, Gong-Bo and {Zheng}, Yi and {Zhou}, Xu and {Zhou}, Zhimin and {Zhu}, Yaling and {Zou}, Hu and {Zu}, Ying},
        title = "{The DESI Experiment Part I: Science,Targeting, and Survey Design}",
      journal = {arXiv e-prints},
         year = 2016,
        month = oct,
          eid = {arXiv:1611.00036},
        pages = {arXiv:1611.00036},
archivePrefix = {arXiv},
       eprint = {1611.00036},
 primaryClass = {astro-ph.IM},
       adsurl = {https://ui.adsabs.harvard.edu/abs/2016arXiv161100036D}
}

@ARTICLE{DESI2,
       author = {{DESI Collaboration} and {Aghamousa}, Amir and {Aguilar}, Jessica and {Ahlen}, Steve and {Alam}, Shadab and {Allen}, Lori E. and {Allende Prieto}, Carlos and {Annis}, James and {Bailey}, Stephen and {Balland}, Christophe and {Ballester}, Otger and {Baltay}, Charles and {Beaufore}, Lucas and {Bebek}, Chris and {Beers}, Timothy C. and {Bell}, Eric F. and {Bernal}, Jos{\'e} Luis and {Besuner}, Robert and {Beutler}, Florian and {Blake}, Chris and {Bleuler}, Hannes and {Blomqvist}, Michael and {Blum}, Robert and {Bolton}, Adam S. and {Briceno}, Cesar and {Brooks}, David and {Brownstein}, Joel R. and {Buckley-Geer}, Elizabeth and {Burden}, Angela and {Burtin}, Etienne and {Busca}, Nicolas G. and {Cahn}, Robert N. and {Cai}, Yan-Chuan and {Cardiel-Sas}, Laia and {Carlberg}, Raymond G. and {Carton}, Pierre-Henri and {Casas}, Ricard and {Castander}, Francisco J. and {Cervantes-Cota}, Jorge L. and {Claybaugh}, Todd M. and {Close}, Madeline and {Coker}, Carl T. and {Cole}, Shaun and {Comparat}, Johan and {Cooper}, Andrew P. and {Cousinou}, M. -C. and {Crocce}, Martin and {Cuby}, Jean-Gabriel and {Cunningham}, Daniel P. and {Davis}, Tamara M. and {Dawson}, Kyle S. and {de la Macorra}, Axel and {De Vicente}, Juan and {Delubac}, Timoth{\'e}e and {Derwent}, Mark and {Dey}, Arjun and {Dhungana}, Govinda and {Ding}, Zhejie and {Doel}, Peter and {Duan}, Yutong T. and {Ealet}, Anne and {Edelstein}, Jerry and {Eftekharzadeh}, Sarah and {Eisenstein}, Daniel J. and {Elliott}, Ann and {Escoffier}, St{\'e}phanie and {Evatt}, Matthew and {Fagrelius}, Parker and {Fan}, Xiaohui and {Fanning}, Kevin and {Farahi}, Arya and {Farihi}, Jay and {Favole}, Ginevra and {Feng}, Yu and {Fernandez}, Enrique and {Findlay}, Joseph R. and {Finkbeiner}, Douglas P. and {Fitzpatrick}, Michael J. and {Flaugher}, Brenna and {Flender}, Samuel and {Font-Ribera}, Andreu and {Forero-Romero}, Jaime E. and {Fosalba}, Pablo and {Frenk}, Carlos S. and {Fumagalli}, Michele and {Gaensicke}, Boris T. and {Gallo}, Giuseppe and {Garcia-Bellido}, Juan and {Gaztanaga}, Enrique and {Pietro Gentile Fusillo}, Nicola and {Gerard}, Terry and {Gershkovich}, Irena and {Giannantonio}, Tommaso and {Gillet}, Denis and {Gonzalez-de-Rivera}, Guillermo and {Gonzalez-Perez}, Violeta and {Gott}, Shelby and {Graur}, Or and {Gutierrez}, Gaston and {Guy}, Julien and {Habib}, Salman and {Heetderks}, Henry and {Heetderks}, Ian and {Heitmann}, Katrin and {Hellwing}, Wojciech A. and {Herrera}, David A. and {Ho}, Shirley and {Holland}, Stephen and {Honscheid}, Klaus and {Huff}, Eric and {Hutchinson}, Timothy A. and {Huterer}, Dragan and {Hwang}, Ho Seong and {Illa Laguna}, Joseph Maria and {Ishikawa}, Yuzo and {Jacobs}, Dianna and {Jeffrey}, Niall and {Jelinsky}, Patrick and {Jennings}, Elise and {Jiang}, Linhua and {Jimenez}, Jorge and {Johnson}, Jennifer and {Joyce}, Richard and {Jullo}, Eric and {Juneau}, St{\'e}phanie and {Kama}, Sami and {Karcher}, Armin and {Karkar}, Sonia and {Kehoe}, Robert and {Kennamer}, Noble and {Kent}, Stephen and {Kilbinger}, Martin and {Kim}, Alex G. and {Kirkby}, David and {Kisner}, Theodore and {Kitanidis}, Ellie and {Kneib}, Jean-Paul and {Koposov}, Sergey and {Kovacs}, Eve and {Koyama}, Kazuya and {Kremin}, Anthony and {Kron}, Richard and {Kronig}, Luzius and {Kueter-Young}, Andrea and {Lacey}, Cedric G. and {Lafever}, Robin and {Lahav}, Ofer and {Lambert}, Andrew and {Lampton}, Michael and {Landriau}, Martin and {Lang}, Dustin and {Lauer}, Tod R. and {Le Goff}, Jean-Marc and {Le Guillou}, Laurent and {Le Van Suu}, Auguste and {Lee}, Jae Hyeon and {Lee}, Su-Jeong and {Leitner}, Daniela and {Lesser}, Michael and {Levi}, Michael E. and {L'Huillier}, Benjamin and {Li}, Baojiu and {Liang}, Ming and {Lin}, Huan and {Linder}, Eric and {Loebman}, Sarah R. and {Luki{\'c}}, Zarija and {Ma}, Jun and {MacCrann}, Niall and {Magneville}, Christophe and {Makarem}, Laleh and {Manera}, Marc and {Manser}, Christopher J. and {Marshall}, Robert and {Martini}, Paul and {Massey}, Richard and {Matheson}, Thomas and {McCauley}, Jeremy and {McDonald}, Patrick and {McGreer}, Ian D. and {Meisner}, Aaron and {Metcalfe}, Nigel and {Miller}, Timothy N. and {Miquel}, Ramon and {Moustakas}, John and {Myers}, Adam and {Naik}, Milind and {Newman}, Jeffrey A. and {Nichol}, Robert C. and {Nicola}, Andrina and {Nicolati da Costa}, Luiz and {Nie}, Jundan and {Niz}, Gustavo and {Norberg}, Peder and {Nord}, Brian and {Norman}, Dara and {Nugent}, Peter and {O'Brien}, Thomas and {Oh}, Minji and {Olsen}, Knut A.~G. and {Padilla}, Cristobal and {Padmanabhan}, Hamsa and {Padmanabhan}, Nikhil and {Palanque-Delabrouille}, Nathalie and {Palmese}, Antonella and {Pappalardo}, Daniel and {P{\^a}ris}, Isabelle and {Park}, Changbom and {Patej}, Anna and {Peacock}, John A. and {Peiris}, Hiranya V. and {Peng}, Xiyan and {Percival}, Will J. and {Perruchot}, Sandrine and {Pieri}, Matthew M. and {Pogge}, Richard and {Pollack}, Jennifer E. and {Poppett}, Claire and {Prada}, Francisco and {Prakash}, Abhishek and {Probst}, Ronald G. and {Rabinowitz}, David and {Raichoor}, Anand and {Ree}, Chang Hee and {Refregier}, Alexandre and {Regal}, Xavier and {Reid}, Beth and {Reil}, Kevin and {Rezaie}, Mehdi and {Rockosi}, Constance M. and {Roe}, Natalie and {Ronayette}, Samuel and {Roodman}, Aaron and {Ross}, Ashley J. and {Ross}, Nicholas P. and {Rossi}, Graziano and {Rozo}, Eduardo and {Ruhlmann-Kleider}, Vanina and {Rykoff}, Eli S. and {Sabiu}, Cristiano and {Samushia}, Lado and {Sanchez}, Eusebio and {Sanchez}, Javier and {Schlegel}, David J. and {Schneider}, Michael and {Schubnell}, Michael and {Secroun}, Aur{\'e}lia and {Seljak}, Uros and {Seo}, Hee-Jong and {Serrano}, Santiago and {Shafieloo}, Arman and {Shan}, Huanyuan and {Sharples}, Ray and {Sholl}, Michael J. and {Shourt}, William V. and {Silber}, Joseph H. and {Silva}, David R. and {Sirk}, Martin M. and {Slosar}, Anze and {Smith}, Alex and {Smoot}, George F. and {Som}, Debopam and {Song}, Yong-Seon and {Sprayberry}, David and {Staten}, Ryan and {Stefanik}, Andy and {Tarle}, Gregory and {Sien Tie}, Suk and {Tinker}, Jeremy L. and {Tojeiro}, Rita and {Valdes}, Francisco and {Valenzuela}, Octavio and {Valluri}, Monica and {Vargas-Magana}, Mariana and {Verde}, Licia and {Walker}, Alistair R. and {Wang}, Jiali and {Wang}, Yuting and {Weaver}, Benjamin A. and {Weaverdyck}, Curtis and {Wechsler}, Risa H. and {Weinberg}, David H. and {White}, Martin and {Yang}, Qian and {Yeche}, Christophe and {Zhang}, Tianmeng and {Zhao}, Gong-Bo and {Zheng}, Yi and {Zhou}, Xu and {Zhou}, Zhimin and {Zhu}, Yaling and {Zou}, Hu and {Zu}, Ying},
        title = "{The DESI Experiment Part II: Instrument Design}",
      journal = {arXiv e-prints},
         year = 2016,
        month = oct,
          eid = {arXiv:1611.00037},
        pages = {arXiv:1611.00037},
archivePrefix = {arXiv},
       eprint = {1611.00037},
 primaryClass = {astro-ph.IM},
       adsurl = {https://ui.adsabs.harvard.edu/abs/2016arXiv161100037D}
}

@ARTICLE{DESI-EDR,
       author = {{DESI Collaboration} and {Adame}, A.~G. and {Aguilar}, J. and {Ahlen}, S. and {Alam}, S. and {Aldering}, G. and {Alexander}, D.~M. and {Alfarsy}, R. and {Allende Prieto}, C. and {Alvarez}, M. and {Alves}, O. and {Anand}, A. and {Andrade-Oliveira}, F. and {Armengaud}, E. and {Asorey}, J. and {Avila}, S. and {Aviles}, A. and {Bailey}, S. and {Balaguera-Antol{\'\i}nez}, A. and {Ballester}, O. and {Baltay}, C. and {Bault}, A. and {Bautista}, J. and {Behera}, J. and {Beltran}, S.~F. and {BenZvi}, S. and {Beraldo e Silva}, L. and {Bermejo-Climent}, J.~R. and {Berti}, A. and {Besuner}, R. and {Beutler}, F. and {Bianchi}, D. and {Blake}, C. and {Blum}, R. and {Bolton}, A.~S. and {Brieden}, S. and {Brodzeller}, A. and {Brooks}, D. and {Brown}, Z. and {Buckley-Geer}, E. and {Burtin}, E. and {Cabayol-Garcia}, L. and {Cai}, Z. and {Canning}, R. and {Cardiel-Sas}, L. and {Carnero Rosell}, A. and {Castander}, F.~J. and {Cervantes-Cota}, J.~L. and {Chabanier}, S. and {Chaussidon}, E. and {Chaves-Montero}, J. and {Chen}, S. and {Chuang}, C. and {Claybaugh}, T. and {Cole}, S. and {Cooper}, A.~P. and {Cuceu}, A. and {Davis}, T.~M. and {Dawson}, K. and {de Belsunce}, R. and {de la Cruz}, R. and {de la Macorra}, A. and {de Mattia}, A. and {Demina}, R. and {Demirbozan}, U. and {DeRose}, J. and {Dey}, A. and {Dey}, B. and {Dhungana}, G. and {Ding}, J. and {Ding}, Z. and {Doel}, P. and {Doshi}, R. and {Douglass}, K. and {Edge}, A. and {Eftekharzadeh}, S. and {Eisenstein}, D.~J. and {Elliott}, A. and {Escoffier}, S. and {Fagrelius}, P. and {Fan}, X. and {Fanning}, K. and {Fawcett}, V.~A. and {Ferraro}, S. and {Ereza}, J. and {Flaugher}, B. and {Font-Ribera}, A. and {Forero-S{\'a}nchez}, D. and {Forero-Romero}, J.~E. and {Frenk}, C.~S. and {G{\"a}nsicke}, B.~T. and {Garc{\'\i}a}, L. {\'A}. and {Garc{\'\i}a-Bellido}, J. and {Garcia-Quintero}, C. and {Garrison}, L.~H. and {Gil-Mar{\'\i}n}, H. and {Golden-Marx}, J. and {Gontcho}, S. Gontcho A and {Gonzalez-Morales}, A.~X. and {Gonzalez-Perez}, V. and {Gordon}, C. and {Graur}, O. and {Green}, D. and {Gruen}, D. and {Guy}, J. and {Hadzhiyska}, B. and {Hahn}, C. and {Han}, J.~J. and {Hanif}, M.~M. S and {Herrera-Alcantar}, H.~K. and {Honscheid}, K. and {Hou}, J. and {Howlett}, C. and {Huterer}, D. and {Ir{\v{s}}i{\v{c}}}, V. and {Ishak}, M. and {Jacques}, A. and {Jana}, A. and {Jiang}, L. and {Jimenez}, J. and {Jing}, Y.~P. and {Joudaki}, S. and {Jullo}, E. and {Juneau}, S. and {Kizhuprakkat}, N. and {Kara{\c{c}}ayl{\i}}, N.~G. and {Karim}, T. and {Kehoe}, R. and {Kent}, S. and {Khederlarian}, A. and {Kim}, S. and {Kirkby}, D. and {Kisner}, T. and {Kitaura}, F. and {Kneib}, J. and {Koposov}, S.~E. and {Kov{\'a}cs}, A. and {Kremin}, A. and {Krolewski}, A. and {L'Huillier}, B. and {Lambert}, A. and {Lamman}, C. and {Lan}, T. -W. and {Landriau}, M. and {Lang}, D. and {Lange}, J.~U. and {Lasker}, J. and {Le Guillou}, L. and {Leauthaud}, A. and {Levi}, M.~E. and {Li}, T.~S. and {Linder}, E. and {Lyons}, A. and {Magneville}, C. and {Manera}, M. and {Manser}, C.~J. and {Margala}, D. and {Martini}, P. and {McDonald}, P. and {Medina}, G.~E. and {Medina-Varela}, L. and {Meisner}, A. and {Mena-Fern{\'a}ndez}, J. and {Meneses-Rizo}, J. and {Mezcua}, M. and {Miquel}, R. and {Montero-Camacho}, P. and {Moon}, J. and {Moore}, S. and {Moustakas}, J. and {Mueller}, E. and {Mundet}, J. and {Mu{\~n}oz-Guti{\'e}rrez}, A. and {Myers}, A.~D. and {Nadathur}, S. and {Napolitano}, L. and {Neveux}, R. and {Newman}, J.~A. and {Nie}, J. and {Nikutta}, R. and {Niz}, G. and {Norberg}, P. and {Noriega}, H.~E. and {Paillas}, E. and {Palanque-Delabrouille}, N. and {Palmese}, A. and {Zhiwei}, P. and {Parkinson}, D. and {Penmetsa}, S. and {Percival}, W.~J. and {P{\'e}rez-Fern{\'a}ndez}, A. and {P{\'e}rez-R{\`a}fols}, I. and {Pieri}, M. and {Poppett}, C. and {Porredon}, A. and {Pothier}, S. and {Prada}, F. and {Pucha}, R. and {Raichoor}, A. and {Ram{\'\i}rez-P{\'e}rez}, C. and {Ramirez-Solano}, S. and {Rashkovetskyi}, M. and {Ravoux}, C. and {Rocher}, A. and {Rockosi}, C. and {Ross}, A.~J. and {Rossi}, G. and {Ruggeri}, R. and {Ruhlmann-Kleider}, V. and {Sabiu}, C.~G. and {Said}, K. and {Saintonge}, A. and {Samushia}, L. and {Sanchez}, E. and {Saulder}, C. and {Schaan}, E. and {Schlafly}, E.~F. and {Schlegel}, D. and {Scholte}, D. and {Schubnell}, M. and {Seo}, H. and {Shafieloo}, A. and {Sharples}, R. and {Sheu}, W. and {Silber}, J. and {Sinigaglia}, F. and {Siudek}, M. and {Slepian}, Z. and {Smith}, A. and {Sprayberry}, D. and {Stephey}, L. and {Su{\'a}rez-P{\'e}rez}, J. and {Sun}, Z. and {Tan}, T. and {Tarl{\'e}}, G. and {Tojeiro}, R. and {Ure{\~n}a-L{\'o}pez}, L.~A. and {Vaisakh}, R. and {Valcin}, D. and {Valdes}, F. and {Valluri}, M. and {Vargas-Maga{\~n}a}, M. and {Variu}, A. and {Verde}, L. and {Walther}, M. and {Wang}, B. and {Wang}, M.~S. and {Weaver}, B.~A. and {Weaverdyck}, N. and {Wechsler}, R.~H. and {White}, M. and {Xie}, Y. and {Yang}, J. and {Y{\`e}che}, C. and {Yu}, J. and {Yuan}, S. and {Zhang}, H. and {Zhang}, Z. and {Zhao}, C. and {Zheng}, Z. and {Zhou}, R. and {Zhou}, Z. and {Zou}, H. and {Zou}, S. and {Zu}, Y.},
        title = "{The Early Data Release of the Dark Energy Spectroscopic Instrument}",
      journal = {arXiv e-prints},
         year = 2023,
        month = jun,
          eid = {arXiv:2306.06308},
        pages = {arXiv:2306.06308},
          doi = {10.48550/arXiv.2306.06308},
archivePrefix = {arXiv},
       eprint = {2306.06308},
 primaryClass = {astro-ph.CO},
       adsurl = {https://ui.adsabs.harvard.edu/abs/2023arXiv230606308D}
}

@article{Eilers2018,
  title={The opacity of the intergalactic medium measured along quasar sightlines at z~ 6},
  author={Eilers, Anna-Christina and Davies, Frederick B and Hennawi, Joseph F},
  journal={The Astrophysical Journal},
  volume={864},
  number={1},
  pages={53},
  year={2018},
  publisher={IOP Publishing}
}

@INPROCEEDINGS{MUSE2010,
author = {{Bacon}, R. and {Accardo}, M. and {Adjali}, L. and {Anwand}, H. and {Bauer}, S. and {Biswas}, I. and {Blaizot}, J. and {Boudon}, D. and {Brau-Nogue}, S. and {Brinchmann}, J. and {Caillier}, P. and {Capoani}, L. and {Carollo}, C.~M. and {Contini}, T. and {Couderc}, P. and {Daguis{\'e}}, E. and {Deiries}, S. and {Delabre}, B.},
title = "{The MUSE second-generation VLT instrument}",
booktitle = {Ground-based and Airborne Instrumentation for Astronomy III},
year = 2010,
       editor = {{McLean}, Ian S. and {Ramsay}, Suzanne K. and {Takami}, Hideki},
       series = {Society of Photo-Optical Instrumentation Engineers (SPIE) Conference Series},
       volume = {7735},
        month = jul,
          eid = {773508},
        pages = {773508},
          doi = {10.1117/12.856027},
archivePrefix = {arXiv},
       eprint = {2211.16795},
 primaryClass = {astro-ph.IM},
       adsurl = {https://ui.adsabs.harvard.edu/abs/2010SPIE.7735E..08B}
}

@ARTICLE{yang2017discovery,
       author = {{Yang}, Jinyi and {Fan}, Xiaohui and {Wu}, Xue-Bing and {Wang}, Feige and {Bian}, Fuyan and {Yang}, Qian and {McGreer}, Ian D. and {Yi}, Weimin and {Jiang}, Linhua and {Green}, Richard and {Yue}, Minghao and {Wang}, Shu and {Li}, Zefeng and {Ding}, Jiani and {Dye}, Simon and {Lawrence}, Andy},
        title = "{Discovery of 16 New z {\ensuremath{\sim}} 5.5 Quasars: Filling in the Redshift Gap of Quasar Color Selection}",
      journal = {\aj},
         year = 2017,
        month = apr,
       volume = {153},
       number = {4},
          eid = {184},
        pages = {184},
          doi = {10.3847/1538-3881/aa6577},
archivePrefix = {arXiv},
       eprint = {1703.03526},
 primaryClass = {astro-ph.GA},
       adsurl = {https://ui.adsabs.harvard.edu/abs/2017AJ....153..184Y}
}

@ARTICLE{yang2020measurements,
       author = {{Yang}, Jinyi and {Wang}, Feige and {Fan}, Xiaohui and {Hennawi}, Joseph F. and {Davies}, Frederick B. and {Yue}, Minghao and {Eilers}, Anna-Christina and {Farina}, Emanuele P. and {Wu}, Xue-Bing and {Bian}, Fuyan and {Pacucci}, Fabio and {Lee}, Khee-Gan},
        title = "{Measurements of the z {\ensuremath{\sim}} 6 Intergalactic Medium Optical Depth and Transmission Spikes Using a New z > 6.3 Quasar Sample}",
      journal = {\apj},
         year = 2020,
        month = nov,
       volume = {904},
       number = {1},
          eid = {26},
        pages = {26},
          doi = {10.3847/1538-4357/abbc1b},
archivePrefix = {arXiv},
       eprint = {2009.13544},
 primaryClass = {astro-ph.GA},
       adsurl = {https://ui.adsabs.harvard.edu/abs/2020ApJ...904...26Y}
}

@ARTICLE{yang2023desi,
       author = {{Yang}, Jinyi and {Fan}, Xiaohui and {Gupta}, Ansh and {Myers}, Adam D. and {Palanque-Delabrouille}, Nathalie and {Wang}, Feige and {Y{\`e}che}, Christophe and {Aguilar}, Jessica Nicole and {Ahlen}, Steven and {Alexander}, David M. and {Brooks}, David and {Dawson}, Kyle and {de la Macorra}, Axel and {Dey}, Arjun and {Dhungana}, Govinda and {Fanning}, Kevin and {Font-Ribera}, Andreu and {Gontcho}, Satya and {Guy}, Julien and {Honscheid}, Klaus and {Juneau}, Stephanie and {Kisner}, Theodore and {Kremin}, Anthony and {Le Guillou}, Laurent and {Levi}, Michael and {Magneville}, Christophe and {Martini}, Paul and {Meisner}, Aaron and {Miquel}, Ramon and {Moustakas}, John and {Nie}, Jundan and {Percival}, Will and {Poppett}, Claire and {Prada}, Francisco and {Schlafly}, Edward and {Tarl{\'e}}, Gregory and {Vargas Magana}, Mariana and {Weaver}, Benjamin Alan and {Wechsler}, Risa and {Zhou}, Rongpu and {Zhou}, Zhimin and {Zou}, Hu},
        title = "{DESI z {\ensuremath{\gtrsim}} 5 Quasar Survey. I. A First Sample of 400 New Quasars at z 4.7-6.6}",
      journal = {\apjs},
         year = 2023,
        month = nov,
       volume = {269},
       number = {1},
          eid = {27},
        pages = {27},
          doi = {10.3847/1538-4365/acf99b},
archivePrefix = {arXiv},
       eprint = {2302.01777},
 primaryClass = {astro-ph.GA},
       adsurl = {https://ui.adsabs.harvard.edu/abs/2023ApJS..269...27Y}
}

@article{bosman2022hydrogen,
    author = {Bosman, Sarah E I and Davies, Frederick B and Becker, George D and Keating, Laura C and Davies, Rebecca L and Zhu, Yongda and Eilers, Anna-Christina and D’Odorico, Valentina and Bian, Fuyan and Bischetti, Manuela and Cristiani, Stefano V and Fan, Xiaohui and Farina, Emanuele P and Haehnelt, Martin G and Hennawi, Joseph F and Kulkarni, Girish and Mesinger, Andrei and Meyer, Romain A and Onoue, Masafusa and Pallottini, Andrea and Qin, Yuxiang and Ryan-Weber, Emma and Schindler, Jan-Torge and Walter, Fabian and Wang, Feige and Yang, Jinyi},
    title = "{Hydrogen reionization ends by z = 5.3: Lyman-α optical depth measured by the XQR-30 sample}",
    journal = {Monthly Notices of the Royal Astronomical Society},
    volume = {514},
    number = {1},
    pages = {55-76},
    year = {2022},
    month = {06},
    issn = {0035-8711},
    doi = {10.1093/mnras/stac1046},
    url = {https://doi.org/10.1093/mnras/stac1046},
    eprint = {https://academic.oup.com/mnras/article-pdf/514/1/55/43928765/stac1046.pdf},
}

@ARTICLE{Davies2023a,
       author = {{Davies}, Rebecca L. and {Ryan-Weber}, E. and {D'Odorico}, V. and {Bosman}, S.~E.~I. and {Meyer}, R.~A. and {Becker}, G.~D. and {Cupani}, G. and {Bischetti}, M. and {Sebastian}, A.~M. and {Eilers}, A. -C. and {Farina}, E.~P. and {Wang}, F. and {Yang}, J. and {Zhu}, Y.},
        title = "{The XQR-30 metal absorber catalogue: 778 absorption systems spanning 2 {\ensuremath{\lesssim}} z {\ensuremath{\lesssim}} 6.5}",
      journal = {\mnras},
         year = 2023,
        month = may,
       volume = {521},
       number = {1},
        pages = {289-313},
          doi = {10.1093/mnras/stac3662},
archivePrefix = {arXiv},
       eprint = {2211.15816},
 primaryClass = {astro-ph.GA},
       adsurl = {https://ui.adsabs.harvard.edu/abs/2023MNRAS.521..289D}
}

@ARTICLE{Davies2023b,
       author = {{Davies}, Rebecca L. and {Ryan-Weber}, E. and {D'Odorico}, V. and {Bosman}, S.~E.~I. and {Meyer}, R.~A. and {Becker}, G.~D. and {Cupani}, G. and {Keating}, L.~C. and {Bischetti}, M. and {Davies}, F.~B. and {Eilers}, A. -C. and {Farina}, E.~P. and {Haehnelt}, M.~G. and {Pallottini}, A. and {Zhu}, Y.},
        title = "{Examining the decline in the C IV content of the Universe over 4.3 {\ensuremath{\lesssim}} z {\ensuremath{\lesssim}} 6.3 using the E-XQR-30 sample}",
      journal = {\mnras},
         year = 2023,
        month = may,
       volume = {521},
       number = {1},
        pages = {314-331},
          doi = {10.1093/mnras/stad294},
archivePrefix = {arXiv},
       eprint = {2303.02816},
 primaryClass = {astro-ph.GA},
       adsurl = {https://ui.adsabs.harvard.edu/abs/2023MNRAS.521..314D}
}

@ARTICLE{Zhang2023,
       author = {{Zhang}, Haowen and {Behroozi}, Peter and {Volonteri}, Marta and {Silk}, Joseph and {Fan}, Xiaohui and {Hopkins}, Philip F. and {Yang}, Jinyi and {Aird}, James},
        title = "{TRINITY I: self-consistently modelling the dark matter halo-galaxy-supermassive black hole connection from z = 0-10}",
      journal = {\mnras},
         year = 2023,
        month = jan,
       volume = {518},
       number = {2},
        pages = {2123-2163},
          doi = {10.1093/mnras/stac2633},
archivePrefix = {arXiv},
       eprint = {2105.10474},
 primaryClass = {astro-ph.GA},
       adsurl = {https://ui.adsabs.harvard.edu/abs/2023MNRAS.518.2123Z}
}

@ARTICLE{Zhang2024,
       author = {{Zhang}, Haowen and {Behroozi}, Peter and {Volonteri}, Marta and {Silk}, Joseph and {Fan}, Xiaohui and {Aird}, James and {Yang}, Jinyi and {Hopkins}, Philip F.},
        title = "{TRINITY - III. Quasar luminosity functions decomposed by halo, galaxy, and black hole masses as well as Eddington ratios from z = 0-10}",
      journal = {\mnras},
         year = 2024,
        month = apr,
       volume = {529},
       number = {3},
        pages = {2777-2793},
          doi = {10.1093/mnras/stae655},
archivePrefix = {arXiv},
       eprint = {2305.19315},
 primaryClass = {astro-ph.GA},
       adsurl = {https://ui.adsabs.harvard.edu/abs/2024MNRAS.529.2777Z}
}

@article{fan2006constraining,
  title={Constraining the evolution of the ionizing background and the epoch of reionization with z~ 6 quasars. II. A sample of 19 quasars},
  author={Fan, Xiaohui and Strauss, Michael A and Becker, Robert H and White, Richard L and Gunn, James E and Knapp, Gillian R and Richards, Gordon T and Schneider, Donald P and Brinkmann, J and Fukugita, Masataka},
  journal={The Astronomical Journal},
  volume={132},
  number={1},
  pages={117},
  year={2006},
  publisher={IOP Publishing}
}

@article{Pentericci2002,
title = "VLT optical and near-infrared observations of the z = 6.28 quasar SDSS J1030+0524",
author = "Laura Pentericci and Xiaohui Fan and Rix, {Han Walter} and Strauss, {Michael A.} and Narayanan, {Vijay K.} and Richards, {Gordon T.} and Schneider, {Donald P.} and Julian Krolik and Tim Heckman and Jonathan Brinkmann and Lamb, {Don Q.} and Szokoly, {Gyula P.}",
year = "2002",
month = may,
doi = "10.1086/340077",
language = "English (US)",
volume = "123",
pages = "2151--2158",
journal = "Astronomical Journal",
issn = "0004-6256",
publisher = "IOP Publishing Ltd.",
number = "5 1757",
}

@article{becker2007evolution,
  title={The Evolution of Optical Depth in the Ly$\alpha$ Forest: Evidence Against Reionization at z\~{} 6},
  author={Becker, George D and Rauch, Michael and Sargent, Wallace LW},
  journal={The Astrophysical Journal},
  volume={662},
  number={1},
  pages={72},
  year={2007},
  publisher={IOP Publishing}
}

@article{bosman2018new,
  title={New constraints on Lyman-$\alpha$ opacity with a sample of 62 quasarsat z> 5.7},
  author={Bosman, Sarah EI and Fan, Xiaohui and Jiang, Linhua and Reed, Sophie and Matsuoka, Yoshiki and Becker, George and Haehnelt, Martin},
  journal={Monthly Notices of the Royal Astronomical Society},
  volume={479},
  number={1},
  pages={1055--1076},
  year={2018},
  publisher={Oxford University Press}
}

@ARTICLE{Zou2021,
       author = {{Zou}, Siwei and {Jiang}, Linhua and {Shen}, Yue and {Wu}, Jin and {Ba{\~n}ados}, Eduardo and {Fan}, Xiaohui and {Ho}, Luis C. and {Riechers}, Dominik A. and {Venemans}, Bram and {Vestergaard}, Marianne and {Walter}, Fabian and {Wang}, Feige and {Willott}, Chris J. and {Joshi}, Ravi and {Wu}, Xue-Bing and {Yang}, Jinyi},
        title = "{Strong Mg II and Fe II Absorbers at 2.2 < z < 6.0}",
      journal = {\apj},
         year = 2021,
        month = jan,
       volume = {906},
       number = {1},
          eid = {32},
        pages = {32},
          doi = {10.3847/1538-4357/abc6ff},
archivePrefix = {arXiv},
       eprint = {2010.11432},
 primaryClass = {astro-ph.GA},
       adsurl = {https://ui.adsabs.harvard.edu/abs/2021ApJ...906...32Z}
}

@ARTICLE{Zou2024,
       author = {{Zou}, Siwei and {Cai}, Zheng and {Wang}, Feige and {Fan}, Xiaohui and {Champagne}, Jaclyn B. and {Hennawi}, Joseph F. and {Schindler}, Jan-Torge and {Farina}, Emanuele P. and {Yang}, Jinyi and {Inayoshi}, Kohei and {Banados}, Eduardo and {Bosman}, Sarah E.~I. and {Li}, Zihao and {Lin}, Xiaojing and {Wu}, Yunjing and {Sun}, Fengwu and {Guo}, Zi-Yi and {Kulkarni}, Girish and {Habouzit}, Melanie and {Charlot}, Stephane and {Chevallard}, Jacopo and {Connor}, Thomas and {Eilers}, Anna-Christina and {Jiang}, Linhua and {Jin}, Xiangyu and {Kakiichi}, Koki and {Li}, Mingyu and {Meyer}, Romain A. and {Walter}, Fabian and {Zhang}, Huanian},
        title = "{A SPectroscopic survey of biased halos In the Reionization Era (ASPIRE): Impact of Galaxies on the CGM Metal Enrichment at z > 6 Using the JWST and VLT}",
      journal = {arXiv e-prints},
         year = 2024,
        month = jan,
          eid = {arXiv:2402.00113},
        pages = {arXiv:2402.00113},
          doi = {10.48550/arXiv.2402.00113},
archivePrefix = {arXiv},
       eprint = {2402.00113},
 primaryClass = {astro-ph.GA},
       adsurl = {https://ui.adsabs.harvard.edu/abs/2024arXiv240200113Z}
}

@article{volonteri2012formation,
  title={The formation and evolution of massive black holes},
  author={Volonteri, Marta},
  journal={Science},
  volume={337},
  number={6094},
  pages={544--547},
  year={2012},
  publisher={American Association for the Advancement of Science}
}

@ARTICLE{Dey2019OverviewOT,
       author = {{Dey}, Arjun and {Schlegel}, David J. and {Lang}, Dustin and {Blum}, Robert and {Burleigh}, Kaylan and {Fan}, Xiaohui and {Findlay}, Joseph R. and {Finkbeiner}, Doug and {Herrera}, David and {Juneau}, St{\'e}phanie and {Landriau}, Martin and {Levi}, Michael and {McGreer}, Ian and {Meisner}, Aaron and {Myers}, Adam D. and {Moustakas}, John and {Nugent}, Peter and {Patej}, Anna and {Schlafly}, Edward F. and {Walker}, Alistair R. and {Valdes}, Francisco and {Weaver}, Benjamin A. and {Y{\`e}che}, Christophe and {Zou}, Hu and {Zhou}, Xu and {Abareshi}, Behzad and {Abbott}, T.~M.~C. and {Abolfathi}, Bela and {Aguilera}, C. and {Alam}, Shadab and {Allen}, Lori and {Alvarez}, A. and {Annis}, James and {Ansarinejad}, Behzad and {Aubert}, Marie and {Beechert}, Jacqueline and {Bell}, Eric F. and {BenZvi}, Segev Y. and {Beutler}, Florian and {Bielby}, Richard M. and {Bolton}, Adam S. and {Brice{\~n}o}, C{\'e}sar and {Buckley-Geer}, Elizabeth J. and {Butler}, Karen and {Calamida}, Annalisa and {Carlberg}, Raymond G. and {Carter}, Paul and {Casas}, Ricard and {Castander}, Francisco J. and {Choi}, Yumi and {Comparat}, Johan and {Cukanovaite}, Elena and {Delubac}, Timoth{\'e}e and {DeVries}, Kaitlin and {Dey}, Sharmila and {Dhungana}, Govinda and {Dickinson}, Mark and {Ding}, Zhejie and {Donaldson}, John B. and {Duan}, Yutong and {Duckworth}, Christopher J. and {Eftekharzadeh}, Sarah and {Eisenstein}, Daniel J. and {Etourneau}, Thomas and {Fagrelius}, Parker A. and {Farihi}, Jay and {Fitzpatrick}, Mike and {Font-Ribera}, Andreu and {Fulmer}, Leah and {G{\"a}nsicke}, Boris T. and {Gaztanaga}, Enrique and {George}, Koshy and {Gerdes}, David W. and {Gontcho}, Satya Gontcho A. and {Gorgoni}, Claudio and {Green}, Gregory and {Guy}, Julien and {Harmer}, Diane and {Hernandez}, M. and {Honscheid}, Klaus and {Huang}, Lijuan Wendy and {James}, David J. and {Jannuzi}, Buell T. and {Jiang}, Linhua and {Joyce}, Richard and {Karcher}, Armin and {Karkar}, Sonia and {Kehoe}, Robert and {Kneib}, Jean-Paul and {Kueter-Young}, Andrea and {Lan}, Ting-Wen and {Lauer}, Tod R. and {Le Guillou}, Laurent and {Le Van Suu}, Auguste and {Lee}, Jae Hyeon and {Lesser}, Michael and {Perreault Levasseur}, Laurence and {Li}, Ting S. and {Mann}, Justin L. and {Marshall}, Robert and {Mart{\'\i}nez-V{\'a}zquez}, C.~E. and {Martini}, Paul and {du Mas des Bourboux}, H{\'e}lion and {McManus}, Sean and {Meier}, Tobias Gabriel and {M{\'e}nard}, Brice and {Metcalfe}, Nigel and {Mu{\~n}oz-Guti{\'e}rrez}, Andrea and {Najita}, Joan and {Napier}, Kevin and {Narayan}, Gautham and {Newman}, Jeffrey A. and {Nie}, Jundan and {Nord}, Brian and {Norman}, Dara J. and {Olsen}, Knut A.~G. and {Paat}, Anthony and {Palanque-Delabrouille}, Nathalie and {Peng}, Xiyan and {Poppett}, Claire L. and {Poremba}, Megan R. and {Prakash}, Abhishek and {Rabinowitz}, David and {Raichoor}, Anand and {Rezaie}, Mehdi and {Robertson}, A.~N. and {Roe}, Natalie A. and {Ross}, Ashley J. and {Ross}, Nicholas P. and {Rudnick}, Gregory and {Safonova}, Sasha and {Saha}, Abhijit and {S{\'a}nchez}, F. Javier and {Savary}, Elodie and {Schweiker}, Heidi and {Scott}, Adam and {Seo}, Hee-Jong and {Shan}, Huanyuan and {Silva}, David R. and {Slepian}, Zachary and {Soto}, Christian and {Sprayberry}, David and {Staten}, Ryan and {Stillman}, Coley M. and {Stupak}, Robert J. and {Summers}, David L. and {Sien Tie}, Suk and {Tirado}, H. and {Vargas-Maga{\~n}a}, Mariana and {Vivas}, A. Katherina and {Wechsler}, Risa H. and {Williams}, Doug and {Yang}, Jinyi and {Yang}, Qian and {Yapici}, Tolga and {Zaritsky}, Dennis and {Zenteno}, A. and {Zhang}, Kai and {Zhang}, Tianmeng and {Zhou}, Rongpu and {Zhou}, Zhimin},
        title = "{Overview of the DESI Legacy Imaging Surveys}",
      journal = {\aj},
         year = 2019,
        month = may,
       volume = {157},
       number = {5},
          eid = {168},
        pages = {168},
          doi = {10.3847/1538-3881/ab089d},
archivePrefix = {arXiv},
       eprint = {1804.08657},
 primaryClass = {astro-ph.IM},
       adsurl = {https://ui.adsabs.harvard.edu/abs/2019AJ....157..168D}
}

@ARTICLE{Lyke2020,
       author = {{Lyke}, Brad W. and {Higley}, Alexandra N. and {McLane}, J.~N. and {Schurhammer}, Danielle P. and {Myers}, Adam D. and {Ross}, Ashley J. and {Dawson}, Kyle and {Chabanier}, Sol{\`e}ne and {Martini}, Paul and {Busca}, Nicol{\'a}s G. and {Mas des Bourboux}, H{\'e}lion du and {Salvato}, Mara and {Streblyanska}, Alina and {Zarrouk}, Pauline and {Burtin}, Etienne and {Anderson}, Scott F. and {Bautista}, Julian and {Bizyaev}, Dmitry and {Brandt}, W.~N. and {Brinkmann}, Jonathan and {Brownstein}, Joel R. and {Comparat}, Johan and {Green}, Paul and {de la Macorra}, Axel and {Mu{\~n}oz Guti{\'e}rrez}, Andrea and {Hou}, Jiamin and {Newman}, Jeffrey A. and {Palanque-Delabrouille}, Nathalie and {P{\^a}ris}, Isabelle and {Percival}, Will J. and {Petitjean}, Patrick and {Rich}, James and {Rossi}, Graziano and {Schneider}, Donald P. and {Smith}, Alexander and {Vivek}, M. and {Weaver}, Benjamin Alan},
        title = "{The Sloan Digital Sky Survey Quasar Catalog: Sixteenth Data Release}",
      journal = {\apjs},
         year = 2020,
        month = sep,
       volume = {250},
       number = {1},
          eid = {8},
        pages = {8},
          doi = {10.3847/1538-4365/aba623},
archivePrefix = {arXiv},
       eprint = {2007.09001},
 primaryClass = {astro-ph.GA},
       adsurl = {https://ui.adsabs.harvard.edu/abs/2020ApJS..250....8L}
}

@ARTICLE{Abdurro2022,
       author = {{Abdurro'uf} and {Accetta}, Katherine and {Aerts}, Conny and {Silva Aguirre}, V{\'\i}ctor and {Ahumada}, Romina and {Ajgaonkar}, Nikhil and {Filiz Ak}, N. and {Alam}, Shadab and {Allende Prieto}, Carlos and {Almeida}, Andr{\'e}s and {Anders}, Friedrich and {Anderson}, Scott F. and {Andrews}, Brett H. and {Anguiano}, Borja and {Aquino-Ort{\'\i}z}, Erik and {Arag{\'o}n-Salamanca}, Alfonso and {Argudo-Fern{\'a}ndez}, Maria and {Ata}, Metin and {Aubert}, Marie and {Avila-Reese}, Vladimir and {Badenes}, Carles and {Barb{\'a}}, Rodolfo H. and {Barger}, Kat and {Barrera-Ballesteros}, Jorge K. and {Beaton}, Rachael L. and {Beers}, Timothy C. and {Belfiore}, Francesco and {Bender}, Chad F. and {Bernardi}, Mariangela and {Bershady}, Matthew A. and {Beutler}, Florian and {Bidin}, Christian Moni and {Bird}, Jonathan C. and {Bizyaev}, Dmitry and {Blanc}, Guillermo A. and {Blanton}, Michael R. and {Boardman}, Nicholas Fraser and {Bolton}, Adam S. and {Boquien}, M{\'e}d{\'e}ric and {Borissova}, Jura and {Bovy}, Jo and {Brandt}, W.~N. and {Brown}, Jordan and {Brownstein}, Joel R. and {Brusa}, Marcella and {Buchner}, Johannes and {Bundy}, Kevin and {Burchett}, Joseph N. and {Bureau}, Martin and {Burgasser}, Adam and {Cabang}, Tuesday K. and {Campbell}, Stephanie and {Cappellari}, Michele and {Carlberg}, Joleen K. and {Wanderley}, F{\'a}bio Carneiro and {Carrera}, Ricardo and {Cash}, Jennifer and {Chen}, Yan-Ping and {Chen}, Wei-Huai and {Cherinka}, Brian and {Chiappini}, Cristina and {Choi}, Peter Doohyun and {Chojnowski}, S. Drew and {Chung}, Haeun and {Clerc}, Nicolas and {Cohen}, Roger E. and {Comerford}, Julia M. and {Comparat}, Johan and {da Costa}, Luiz and {Covey}, Kevin and {Crane}, Jeffrey D. and {Cruz-Gonzalez}, Irene and {Culhane}, Connor and {Cunha}, Katia and {Dai}, Y. Sophia and {Damke}, Guillermo and {Darling}, Jeremy and {Davidson}, James W., Jr. and {Davies}, Roger and {Dawson}, Kyle and {De Lee}, Nathan and {Diamond-Stanic}, Aleksandar M. and {Cano-D{\'\i}az}, Mariana and {S{\'a}nchez}, Helena Dom{\'\i}nguez and {Donor}, John and {Duckworth}, Chris and {Dwelly}, Tom and {Eisenstein}, Daniel J. and {Elsworth}, Yvonne P. and {Emsellem}, Eric and {Eracleous}, Mike and {Escoffier}, Stephanie and {Fan}, Xiaohui and {Farr}, Emily and {Feng}, Shuai and {Fern{\'a}ndez-Trincado}, Jos{\'e} G. and {Feuillet}, Diane and {Filipp}, Andreas and {Fillingham}, Sean P. and {Frinchaboy}, Peter M. and {Fromenteau}, Sebastien and {Galbany}, Llu{\'\i}s and {Garc{\'\i}a}, Rafael A. and {Garc{\'\i}a-Hern{\'a}ndez}, D.~A. and {Ge}, Junqiang and {Geisler}, Doug and {Gelfand}, Joseph and {G{\'e}ron}, Tobias and {Gibson}, Benjamin J. and {Goddy}, Julian and {Godoy-Rivera}, Diego and {Grabowski}, Kathleen and {Green}, Paul J. and {Greener}, Michael and {Grier}, Catherine J. and {Griffith}, Emily and {Guo}, Hong and {Guy}, Julien and {Hadjara}, Massinissa and {Harding}, Paul and {Hasselquist}, Sten and {Hayes}, Christian R. and {Hearty}, Fred and {Hern{\'a}ndez}, Jes{\'u}s and {Hill}, Lewis and {Hogg}, David W. and {Holtzman}, Jon A. and {Horta}, Danny and {Hsieh}, Bau-Ching and {Hsu}, Chin-Hao and {Hsu}, Yun-Hsin and {Huber}, Daniel and {Huertas-Company}, Marc and {Hutchinson}, Brian and {Hwang}, Ho Seong and {Ibarra-Medel}, H{\'e}ctor J. and {Chitham}, Jacob Ider and {Ilha}, Gabriele S. and {Imig}, Julie and {Jaekle}, Will and {Jayasinghe}, Tharindu and {Ji}, Xihan and {Johnson}, Jennifer A. and {Jones}, Amy and {J{\"o}nsson}, Henrik and {Katkov}, Ivan and {Khalatyan}, Arman, Dr. and {Kinemuchi}, Karen and {Kisku}, Shobhit and {Knapen}, Johan H. and {Kneib}, Jean-Paul and {Kollmeier}, Juna A. and {Kong}, Miranda and {Kounkel}, Marina and {Kreckel}, Kathryn and {Krishnarao}, Dhanesh and {Lacerna}, Ivan and {Lane}, Richard R. and {Langgin}, Rachel and {Lavender}, Ramon and {Law}, David R. and {Lazarz}, Daniel and {Leung}, Henry W. and {Leung}, Ho-Hin and {Lewis}, Hannah M. and {Li}, Cheng and {Li}, Ran and {Lian}, Jianhui and {Liang}, Fu-Heng and {Lin}, Lihwai and {Lin}, Yen-Ting and {Lin}, Sicheng and {Lintott}, Chris and {Long}, Dan and {Longa-Pe{\~n}a}, Pen{\'e}lope and {L{\'o}pez-Cob{\'a}}, Carlos and {Lu}, Shengdong and {Lundgren}, Britt F. and {Luo}, Yuanze and {Mackereth}, J. Ted and {de la Macorra}, Axel and {Mahadevan}, Suvrath and {Majewski}, Steven R. and {Manchado}, Arturo and {Mandeville}, Travis and {Maraston}, Claudia and {Margalef-Bentabol}, Berta and {Masseron}, Thomas and {Masters}, Karen L. and {Mathur}, Savita and {McDermid}, Richard M. and {Mckay}, Myles and {Merloni}, Andrea and {Merrifield}, Michael and {Meszaros}, Szabolcs and {Miglio}, Andrea and {Di Mille}, Francesco and {Minniti}, Dante and {Minsley}, Rebecca and {Monachesi}, Antonela and {Moon}, Jeongin and {Mosser}, Benoit and {Mulchaey}, John and {Muna}, Demitri and {Mu{\~n}oz}, Ricardo R. and {Myers}, Adam D. and {Myers}, Natalie and {Nadathur}, Seshadri and {Nair}, Preethi and {Nandra}, Kirpal and {Neumann}, Justus and {Newman}, Jeffrey A. and {Nidever}, David L. and {Nikakhtar}, Farnik and {Nitschelm}, Christian and {O'Connell}, Julia E. and {Garma-Oehmichen}, Luis and {Luan Souza de Oliveira}, Gabriel and {Olney}, Richard and {Oravetz}, Daniel and {Ortigoza-Urdaneta}, Mario and {Osorio}, Yeisson and {Otter}, Justin and {Pace}, Zachary J. and {Padilla}, Nelson and {Pan}, Kaike and {Pan}, Hsi-An and {Parikh}, Taniya and {Parker}, James and {Peirani}, Sebastien and {Pe{\~n}a Ram{\'\i}rez}, Karla and {Penny}, Samantha and {Percival}, Will J. and {Perez-Fournon}, Ismael and {Pinsonneault}, Marc and {Poidevin}, Fr{\'e}d{\'e}rick and {Poovelil}, Vijith Jacob and {Price-Whelan}, Adrian M. and {B{\'a}rbara de Andrade Queiroz}, Anna and {Raddick}, M. Jordan and {Ray}, Amy and {Rembold}, Sandro Barboza and {Riddle}, Nicole and {Riffel}, Rogemar A. and {Riffel}, Rog{\'e}rio and {Rix}, Hans-Walter and {Robin}, Annie C. and {Rodr{\'\i}guez-Puebla}, Aldo and {Roman-Lopes}, Alexandre and {Rom{\'a}n-Z{\'u}{\~n}iga}, Carlos and {Rose}, Benjamin and {Ross}, Ashley J. and {Rossi}, Graziano and {Rubin}, Kate H.~R. and {Salvato}, Mara and {S{\'a}nchez}, Seb{\'a}stian F. and {S{\'a}nchez-Gallego}, Jos{\'e} R. and {Sanderson}, Robyn and {Santana Rojas}, Felipe Antonio and {Sarceno}, Edgar and {Sarmiento}, Regina and {Sayres}, Conor and {Sazonova}, Elizaveta and {Schaefer}, Adam L. and {Schiavon}, Ricardo and {Schlegel}, David J. and {Schneider}, Donald P. and {Schultheis}, Mathias and {Schwope}, Axel and {Serenelli}, Aldo and {Serna}, Javier and {Shao}, Zhengyi and {Shapiro}, Griffin and {Sharma}, Anubhav and {Shen}, Yue and {Shetrone}, Matthew and {Shu}, Yiping and {Simon}, Joshua D. and {Skrutskie}, M.~F. and {Smethurst}, Rebecca and {Smith}, Verne and {Sobeck}, Jennifer and {Spoo}, Taylor and {Sprague}, Dani and {Stark}, David V. and {Stassun}, Keivan G. and {Steinmetz}, Matthias and {Stello}, Dennis and {Stone-Martinez}, Alexander and {Storchi-Bergmann}, Thaisa and {Stringfellow}, Guy S. and {Stutz}, Amelia and {Su}, Yung-Chau and {Taghizadeh-Popp}, Manuchehr and {Talbot}, Michael S. and {Tayar}, Jamie and {Telles}, Eduardo and {Teske}, Johanna and {Thakar}, Ani and {Theissen}, Christopher and {Tkachenko}, Andrew and {Thomas}, Daniel and {Tojeiro}, Rita and {Hernandez Toledo}, Hector and {Troup}, Nicholas W. and {Trump}, Jonathan R. and {Trussler}, James and {Turner}, Jacqueline and {Tuttle}, Sarah and {Unda-Sanzana}, Eduardo and {V{\'a}zquez-Mata}, Jos{\'e} Antonio and {Valentini}, Marica and {Valenzuela}, Octavio and {Vargas-Gonz{\'a}lez}, Jaime and {Vargas-Maga{\~n}a}, Mariana and {Alfaro}, Pablo Vera and {Villanova}, Sandro and {Vincenzo}, Fiorenzo and {Wake}, David and {Warfield}, Jack T. and {Washington}, Jessica Diane and {Weaver}, Benjamin Alan and {Weijmans}, Anne-Marie and {Weinberg}, David H. and {Weiss}, Achim and {Westfall}, Kyle B. and {Wild}, Vivienne and {Wilde}, Matthew C. and {Wilson}, John C. and {Wilson}, Robert F. and {Wilson}, Mikayla and {Wolf}, Julien and {Wood-Vasey}, W.~M. and {Yan}, Renbin and {Zamora}, Olga and {Zasowski}, Gail and {Zhang}, Kai and {Zhao}, Cheng and {Zheng}, Zheng and {Zheng}, Zheng and {Zhu}, Kai},
        title = "{The Seventeenth Data Release of the Sloan Digital Sky Surveys: Complete Release of MaNGA, MaStar, and APOGEE-2 Data}",
      journal = {\apjs},
         year = 2022,
        month = apr,
       volume = {259},
       number = {2},
          eid = {35},
        pages = {35},
          doi = {10.3847/1538-4365/ac4414},
archivePrefix = {arXiv},
       eprint = {2112.02026},
 primaryClass = {astro-ph.GA},
       adsurl = {https://ui.adsabs.harvard.edu/abs/2022ApJS..259...35A}
}

@ARTICLE{fan2023quasars,
       author = {{Fan}, Xiaohui and {Ba{\~n}ados}, Eduardo and {Simcoe}, Robert A.},
        title = "{Quasars and the Intergalactic Medium at Cosmic Dawn}",
      journal = {\araa},
         year = 2023,
        month = aug,
       volume = {61},
        pages = {373-426},
          doi = {10.1146/annurev-astro-052920-102455},
archivePrefix = {arXiv},
       eprint = {2212.06907},
 primaryClass = {astro-ph.GA},
       adsurl = {https://ui.adsabs.harvard.edu/abs/2023ARA&A..61..373F}
}

@article{willott2010canada,
  title={The Canada--France High-z Quasar Survey: nine new quasars and the luminosity function at redshift 6},
  author={Willott, Chris J and Delorme, Philippe and Reyl{\'e}, C{\'e}line and Albert, Loic and Bergeron, Jacqueline and Crampton, David and Delfosse, Xavier and Forveille, Thierry and Hutchings, John B and McLure, Ross J and others},
  journal={The Astronomical Journal},
  volume={139},
  number={3},
  pages={906},
  year={2010},
  publisher={IOP Publishing}
}

@article{banados2016pan,
  title={The Pan-STARRS1 distant z> 5.6 quasar survey: more than 100 quasars within the first Gyr of the Universe},
  author={Ba{\~n}ados, Eduardo and Venemans, BP and Decarli, ROBERTO and Farina, EP and Mazzucchelli, C and Walter, Fabian and Fan, X and Stern, Daniel and Schlafly, E and Chambers, KC and others},
  journal={The Astrophysical Journal Supplement Series},
  volume={227},
  number={1},
  pages={11},
  year={2016},
  publisher={IOP Publishing}
}

@article{jiang2016final,
  title={The final SDSS high-redshift quasar sample of 52 quasars at z> 5.7},
  author={Jiang, Linhua and McGreer, Ian D and Fan, Xiaohui and Strauss, Michael A and Ba{\~n}ados, Eduardo and Becker, Robert H and Bian, Fuyan and Farnsworth, Kara and Shen, Yue and Wang, Feige and others},
  journal={The Astrophysical Journal},
  volume={833},
  number={2},
  pages={222},
  year={2016},
  publisher={IOP Publishing}
}

@article{matsuoka2019subaru,
  title={Subaru High-z Exploration of Low-luminosity Quasars (SHELLQs). X. Discovery of 35 quasars and luminous galaxies at 5.7≤ z≤ 7.0},
  author={Matsuoka, Yoshiki and Iwasawa, Kazushi and Onoue, Masafusa and Kashikawa, Nobunari and Strauss, Michael A and Lee, Chien-Hsiu and Imanishi, Masatoshi and Nagao, Tohru and Akiyama, Masayuki and Asami, Naoko and others},
  journal={The Astrophysical Journal},
  volume={883},
  number={2},
  pages={183},
  year={2019},
  publisher={IOP Publishing}
}

@ARTICLE{Wenzl2021,
       author = {{Wenzl}, Lukas and {Schindler}, Jan-Torge and {Fan}, Xiaohui and {Andika}, Irham Taufik and {Ba{\~n}ados}, Eduardo and {Decarli}, Roberto and {Jahnke}, Knud and {Mazzucchelli}, Chiara and {Onoue}, Masafusa and {Venemans}, Bram P. and {Walter}, Fabian and {Yang}, Jinyi},
        title = "{Random Forests as a Viable Method to Select and Discover High-redshift Quasars}",
      journal = {\aj},
         year = 2021,
        month = aug,
       volume = {162},
       number = {2},
          eid = {72},
        pages = {72},
          doi = {10.3847/1538-3881/ac0254},
archivePrefix = {arXiv},
       eprint = {2105.09171},
 primaryClass = {astro-ph.GA},
       adsurl = {https://ui.adsabs.harvard.edu/abs/2021AJ....162...72W}
}

@ARTICLE{Chambers2016,
       author = {{Chambers}, K.~C. and {Magnier}, E.~A. and {Metcalfe}, N. and {Flewelling}, H.~A. and {Huber}, M.~E. and {Waters}, C.~Z. and {Denneau}, L. and {Draper}, P.~W. and {Farrow}, D. and {Finkbeiner}, D.~P. and {Holmberg}, C. and {Koppenhoefer}, J. and {Price}, P.~A. and {Rest}, A. and {Saglia}, R.~P. and {Schlafly}, E.~F. and {Smartt}, S.~J. and {Sweeney}, W. and {Wainscoat}, R.~J. and {Burgett}, W.~S. and {Chastel}, S. and {Grav}, T. and {Heasley}, J.~N. and {Hodapp}, K.~W. and {Jedicke}, R. and {Kaiser}, N. and {Kudritzki}, R. -P. and {Luppino}, G.~A. and {Lupton}, R.~H. and {Monet}, D.~G. and {Morgan}, J.~S. and {Onaka}, P.~M. and {Shiao}, B. and {Stubbs}, C.~W. and {Tonry}, J.~L. and {White}, R. and {Ba{\~n}ados}, E. and {Bell}, E.~F. and {Bender}, R. and {Bernard}, E.~J. and {Boegner}, M. and {Boffi}, F. and {Botticella}, M.~T. and {Calamida}, A. and {Casertano}, S. and {Chen}, W. -P. and {Chen}, X. and {Cole}, S. and {Deacon}, N. and {Frenk}, C. and {Fitzsimmons}, A. and {Gezari}, S. and {Gibbs}, V. and {Goessl}, C. and {Goggia}, T. and {Gourgue}, R. and {Goldman}, B. and {Grant}, P. and {Grebel}, E.~K. and {Hambly}, N.~C. and {Hasinger}, G. and {Heavens}, A.~F. and {Heckman}, T.~M. and {Henderson}, R. and {Henning}, T. and {Holman}, M. and {Hopp}, U. and {Ip}, W. -H. and {Isani}, S. and {Jackson}, M. and {Keyes}, C.~D. and {Koekemoer}, A.~M. and {Kotak}, R. and {Le}, D. and {Liska}, D. and {Long}, K.~S. and {Lucey}, J.~R. and {Liu}, M. and {Martin}, N.~F. and {Masci}, G. and {McLean}, B. and {Mindel}, E. and {Misra}, P. and {Morganson}, E. and {Murphy}, D.~N.~A. and {Obaika}, A. and {Narayan}, G. and {Nieto-Santisteban}, M.~A. and {Norberg}, P. and {Peacock}, J.~A. and {Pier}, E.~A. and {Postman}, M. and {Primak}, N. and {Rae}, C. and {Rai}, A. and {Riess}, A. and {Riffeser}, A. and {Rix}, H.~W. and {R{\"o}ser}, S. and {Russel}, R. and {Rutz}, L. and {Schilbach}, E. and {Schultz}, A.~S.~B. and {Scolnic}, D. and {Strolger}, L. and {Szalay}, A. and {Seitz}, S. and {Small}, E. and {Smith}, K.~W. and {Soderblom}, D.~R. and {Taylor}, P. and {Thomson}, R. and {Taylor}, A.~N. and {Thakar}, A.~R. and {Thiel}, J. and {Thilker}, D. and {Unger}, D. and {Urata}, Y. and {Valenti}, J. and {Wagner}, J. and {Walder}, T. and {Walter}, F. and {Watters}, S.~P. and {Werner}, S. and {Wood-Vasey}, W.~M. and {Wyse}, R.},
        title = "{The Pan-STARRS1 Surveys}",
      journal = {arXiv e-prints},
         year = 2016,
        month = dec,
          eid = {arXiv:1612.05560},
        pages = {arXiv:1612.05560},
          doi = {10.48550/arXiv.1612.05560},
archivePrefix = {arXiv},
       eprint = {1612.05560},
 primaryClass = {astro-ph.IM},
       adsurl = {https://ui.adsabs.harvard.edu/abs/2016arXiv161205560C}
}

@ARTICLE{Chaussidon2023,
       author = {{Chaussidon}, Edmond and {Y{\`e}che}, Christophe and {Palanque-Delabrouille}, Nathalie and {Alexander}, David M. and {Yang}, Jinyi and {Ahlen}, Steven and {Bailey}, Stephen and {Brooks}, David and {Cai}, Zheng and {Chabanier}, Sol{\`e}ne and {Davis}, Tamara M. and {Dawson}, Kyle and {de laMacorra}, Axel and {Dey}, Arjun and {Dey}, Biprateep and {Eftekharzadeh}, Sarah and {Eisenstein}, Daniel J. and {Fanning}, Kevin and {Font-Ribera}, Andreu and {Gazta{\~n}aga}, Enrique and {A Gontcho}, Satya Gontcho and {Gonzalez-Morales}, Alma X. and {Guy}, Julien and {Herrera-Alcantar}, Hiram K. and {Honscheid}, Klaus and {Ishak}, Mustapha and {Jiang}, Linhua and {Juneau}, Stephanie and {Kehoe}, Robert and {Kisner}, Theodore and {Kov{\'a}cs}, Andras and {Kremin}, Anthony and {Lan}, Ting-Wen and {Landriau}, Martin and {Le Guillou}, Laurent and {Levi}, Michael E. and {Magneville}, Christophe and {Martini}, Paul and {Meisner}, Aaron M. and {Moustakas}, John and {Mu{\~n}oz-Guti{\'e}rrez}, Andrea and {Myers}, Adam D. and {Newman}, Jeffrey A. and {Nie}, Jundan and {Percival}, Will J. and {Poppett}, Claire and {Prada}, Francisco and {Raichoor}, Anand and {Ravoux}, Corentin and {Ross}, Ashley J. and {Schlafly}, Edward and {Schlegel}, David and {Tan}, Ting and {Tarl{\'e}}, Gregory and {Zhou}, Rongpu and {Zhou}, Zhimin and {Zou}, Hu},
        title = "{Target Selection and Validation of DESI Quasars}",
      journal = {\apj},
         year = 2023,
        month = feb,
       volume = {944},
       number = {1},
          eid = {107},
        pages = {107},
          doi = {10.3847/1538-4357/acb3c2},
archivePrefix = {arXiv},
       eprint = {2208.08511},
 primaryClass = {astro-ph.CO},
       adsurl = {https://ui.adsabs.harvard.edu/abs/2023ApJ...944..107C}
}

@ARTICLE{Yang2016,
       author = {{Yang}, Jinyi and {Wang}, Feige and {Wu}, Xue-Bing and {Fan}, Xiaohui and {McGreer}, Ian D. and {Bian}, Fuyan and {Yi}, Weimin and {Yang}, Qian and {Ai}, Yanli and {Dong}, Xiaoyi and {Zuo}, Wenwen and {Green}, Richard and {Jiang}, Linhua and {Wang}, Shu and {Wang}, Ran and {Yue}, Minghao},
        title = "{A Survey of Luminous High-redshift Quasars with SDSS and WISE. II. the Bright End of the Quasar Luminosity Function at z {\ensuremath{\approx}} 5}",
      journal = {\apj},
         year = 2016,
        month = sep,
       volume = {829},
       number = {1},
          eid = {33},
        pages = {33},
          doi = {10.3847/0004-637X/829/1/33},
archivePrefix = {arXiv},
       eprint = {1607.04415},
 primaryClass = {astro-ph.GA},
       adsurl = {https://ui.adsabs.harvard.edu/abs/2016ApJ...829...33Y}
}

@Article{McGreer2013,
  Title                    = {The z = 5 Quasar Luminosity Function from SDSS Stripe 82},
  Author                   = {{McGreer}, I.~D. and {Jiang}, L. and {Fan}, X. and {Richards}, G.~T. and {Strauss}, M.~A. and {Ross}, N.~P. and {White}, M. and {Shen}, Y. and {Schneider}, D.~P. and {Myers}, A.~D. and {Brandt}, W.~N. and {DeGraf}, C. and {Glikman}, E. and {Ge}, J. and {Streblyanska}, A.},
  Journal                  = {\apj},
  Year                     = {2013},

  Month                    = may,
  Pages                    = {105},
  Volume                   = {768},
  Adsurl                   = {http://adsabs.harvard.edu/abs/2013ApJ...768..105M},
  Archiveprefix            = {arXiv},
  Doi                      = {10.1088/0004-637X/768/2/105},
  Eid                      = {105},
  Eprint                   = {1212.4493}
}

@Article{McGreer2018,
  author        = {{McGreer}, I.~D. and {Fan}, X. and {Jiang}, L. and {Cai}, Z.},
  journal       = {\aj},
  title         = {{The Faint End of the z{\nbsp}={\nbsp}5 Quasar Luminosity Function from the CFHTLS}},
  year          = {2018},
  month         = mar,
  pages         = {131},
  volume        = {155},
  adsurl        = {http://adsabs.harvard.edu/abs/2018AJ....155..131M},
  archiveprefix = {arXiv},
  doi           = {10.3847/1538-3881/aaaab4},
  eid           = {131},
  eprint        = {1710.09390},
}

@ARTICLE{Schindler2023,
       author = {{Schindler}, Jan-Torge and {Ba{\~n}ados}, Eduardo and {Connor}, Thomas and {Decarli}, Roberto and {Fan}, Xiaohui and {Farina}, Emanuele Paolo and {Mazzucchelli}, Chiara and {Nanni}, Riccardo and {Rix}, Hans-Walter and {Stern}, Daniel and {Venemans}, Bram P. and {Walter}, Fabian},
        title = "{The Pan-STARRS1 z > 5.6 Quasar Survey. III. The z {\ensuremath{\approx}} 6 Quasar Luminosity Function}",
      journal = {\apj},
         year = 2023,
        month = jan,
       volume = {943},
       number = {1},
          eid = {67},
        pages = {67},
          doi = {10.3847/1538-4357/aca7ca},
archivePrefix = {arXiv},
       eprint = {2212.04179},
 primaryClass = {astro-ph.GA},
       adsurl = {https://ui.adsabs.harvard.edu/abs/2023ApJ...943...67S}
}

@ARTICLE{Selsing2016,
       author = {{Selsing}, J. and {Fynbo}, J.~P.~U. and {Christensen}, L. and {Krogager}, J. -K.},
        title = "{An X-Shooter composite of bright 1 < z < 2 quasars from UV to infrared}",
      journal = {\aap},
         year = 2016,
        month = jan,
       volume = {585},
          eid = {A87},
        pages = {A87},
          doi = {10.1051/0004-6361/201527096},
archivePrefix = {arXiv},
       eprint = {1510.08058},
 primaryClass = {astro-ph.GA},
       adsurl = {https://ui.adsabs.harvard.edu/abs/2016A&A...585A..87S}
}

@misc{Guo2018,
       author = {{Guo}, Hengxiao and {Shen}, Yue and {Wang}, Shu},
        title = "{PyQSOFit: Python code to fit the spectrum of quasars}",
 howpublished = {Astrophysics Source Code Library, record ascl:1809.008},
         year = 2018,
        month = sep,
          eid = {ascl:1809.008},
archivePrefix = {ascl},
       eprint = {1809.008},
       adsurl = {https://ui.adsabs.harvard.edu/abs/2018ascl.soft09008G}
}

@ARTICLE{Shen2019,
       author = {{Shen}, Yue and {Hall}, Patrick B. and {Horne}, Keith and {Zhu}, Guangtun and {McGreer}, Ian and {Simm}, Torben and {Trump}, Jonathan R. and {Kinemuchi}, Karen and {Brandt}, W.~N. and {Green}, Paul J. and {Grier}, C.~J. and {Guo}, Hengxiao and {Ho}, Luis C. and {Homayouni}, Yasaman and {Jiang}, Linhua and {I-Hsiu Li}, Jennifer and {Morganson}, Eric and {Petitjean}, Patrick and {Richards}, Gordon T. and {Schneider}, Donald P. and {Starkey}, D.~A. and {Wang}, Shu and {Chambers}, Ken and {Kaiser}, Nick and {Kudritzki}, Rolf-Peter and {Magnier}, Eugene and {Waters}, Christopher},
        title = "{The Sloan Digital Sky Survey Reverberation Mapping Project: Sample Characterization}",
      journal = {\apjs},
         year = 2019,
        month = apr,
       volume = {241},
       number = {2},
          eid = {34},
        pages = {34},
          doi = {10.3847/1538-4365/ab074f},
archivePrefix = {arXiv},
       eprint = {1810.01447},
 primaryClass = {astro-ph.GA},
       adsurl = {https://ui.adsabs.harvard.edu/abs/2019ApJS..241...34S}
}

@ARTICLE{Schmidt1968,
       author = {{Schmidt}, Maarten},
        title = "{Space Distribution and Luminosity Functions of Quasi-Stellar Radio Sources}",
      journal = {\apj},
         year = 1968,
        month = feb,
       volume = {151},
        pages = {393},
          doi = {10.1086/149446},
       adsurl = {https://ui.adsabs.harvard.edu/abs/1968ApJ...151..393S}
}

@ARTICLE{Avni1980,
       author = {{Avni}, Y. and {Bahcall}, J.~N.},
        title = "{On the simultaneous analysis of several complete samples. The V/Vmax and Ve/Va variables, with applications to quasars.}",
      journal = {\apj},
         year = 1980,
        month = feb,
       volume = {235},
        pages = {694-716},
          doi = {10.1086/157673},
       adsurl = {https://ui.adsabs.harvard.edu/abs/1980ApJ...235..694A}
}

@ARTICLE{Rafelski2012,
       author = {{Rafelski}, Marc and {Wolfe}, Arthur M. and {Prochaska}, J. Xavier and {Neeleman}, Marcel and {Mendez}, Alexander J.},
        title = "{Metallicity Evolution of Damped Ly{\ensuremath{\alpha}} Systems Out to z \raisebox{-0.5ex}\textasciitilde 5}",
      journal = {\apj},
         year = 2012,
        month = aug,
       volume = {755},
       number = {2},
          eid = {89},
        pages = {89},
          doi = {10.1088/0004-637X/755/2/89},
archivePrefix = {arXiv},
       eprint = {1205.5047},
 primaryClass = {astro-ph.CO},
       adsurl = {https://ui.adsabs.harvard.edu/abs/2012ApJ...755...89R}
}

@ARTICLE{Diamond2009,
       author = {{Diamond-Stanic}, Aleksandar M. and {Fan}, Xiaohui and {Brandt}, W.~N. and {Shemmer}, Ohad and {Strauss}, Michael A. and {Anderson}, Scott F. and {Carilli}, Christopher L. and {Gibson}, Robert R. and {Jiang}, Linhua and {Kim}, J. Serena and {Richards}, Gordon T. and {Schmidt}, Gary D. and {Schneider}, Donald P. and {Shen}, Yue and {Smith}, Paul S. and {Vestergaard}, Marianne and {Young}, Jason E.},
        title = "{High-redshift SDSS Quasars with Weak Emission Lines}",
      journal = {\apj},
         year = 2009,
        month = jul,
       volume = {699},
       number = {1},
        pages = {782-799},
          doi = {10.1088/0004-637X/699/1/782},
archivePrefix = {arXiv},
       eprint = {0904.2181},
 primaryClass = {astro-ph.GA},
       adsurl = {https://ui.adsabs.harvard.edu/abs/2009ApJ...699..782D}
}

@ARTICLE{Vanden2001,
       author = {{Vanden Berk}, Daniel E. and {Richards}, Gordon T. and {Bauer}, Amanda and {Strauss}, Michael A. and {Schneider}, Donald P. and {Heckman}, Timothy M. and {York}, Donald G. and {Hall}, Patrick B. and {Fan}, Xiaohui and {Knapp}, G.~R. and {Anderson}, Scott F. and {Annis}, James and {Bahcall}, Neta A. and {Bernardi}, Mariangela and {Briggs}, John W. and {Brinkmann}, J. and {Brunner}, Robert and {Burles}, Scott and {Carey}, Larry and {Castander}, Francisco J. and {Connolly}, A.~J. and {Crocker}, J.~H. and {Csabai}, Istv{\'a}n and {Doi}, Mamoru and {Finkbeiner}, Douglas and {Friedman}, Scott and {Frieman}, Joshua A. and {Fukugita}, Masataka and {Gunn}, James E. and {Hennessy}, G.~S. and {Ivezi{\'c}}, {\v{Z}}eljko and {Kent}, Stephen and {Kunszt}, Peter Z. and {Lamb}, D.~Q. and {Leger}, R. French and {Long}, Daniel C. and {Loveday}, Jon and {Lupton}, Robert H. and {Meiksin}, Avery and {Merelli}, Aronne and {Munn}, Jeffrey A. and {Newberg}, Heidi Jo and {Newcomb}, Matt and {Nichol}, R.~C. and {Owen}, Russell and {Pier}, Jeffrey R. and {Pope}, Adrian and {Rockosi}, Constance M. and {Schlegel}, David J. and {Siegmund}, Walter A. and {Smee}, Stephen and {Snir}, Yehuda and {Stoughton}, Chris and {Stubbs}, Christopher and {SubbaRao}, Mark and {Szalay}, Alexander S. and {Szokoly}, Gyula P. and {Tremonti}, Christy and {Uomoto}, Alan and {Waddell}, Patrick and {Yanny}, Brian and {Zheng}, Wei},
        title = "{Composite Quasar Spectra from the Sloan Digital Sky Survey}",
      journal = {\aj},
         year = 2001,
        month = aug,
       volume = {122},
       number = {2},
        pages = {549-564},
          doi = {10.1086/321167},
archivePrefix = {arXiv},
       eprint = {astro-ph/0105231},
 primaryClass = {astro-ph},
       adsurl = {https://ui.adsabs.harvard.edu/abs/2001AJ....122..549V}
}

@ARTICLE{Wolfe2005,
       author = {{Wolfe}, Arthur M. and {Gawiser}, Eric and {Prochaska}, Jason X.},
        title = "{Damped Ly {\ensuremath{\alpha}} Systems}",
      journal = {\araa},
         year = 2005,
        month = sep,
       volume = {43},
       number = {1},
        pages = {861-918},
          doi = {10.1146/annurev.astro.42.053102.133950},
archivePrefix = {arXiv},
       eprint = {astro-ph/0509481},
 primaryClass = {astro-ph},
       adsurl = {https://ui.adsabs.harvard.edu/abs/2005ARA&A..43..861W}
}

@ARTICLE{Harikane2023,
       author = {{Harikane}, Yuichi and {Zhang}, Yechi and {Nakajima}, Kimihiko and {Ouchi}, Masami and {Isobe}, Yuki and {Ono}, Yoshiaki and {Hatano}, Shun and {Xu}, Yi and {Umeda}, Hiroya},
        title = "{A JWST/NIRSpec First Census of Broad-line AGNs at z = 4-7: Detection of 10 Faint AGNs with M $_{BH}$ {}10$^{6}$-{}10$^{8}$ M $_{{\ensuremath{\odot}}}$ and Their Host Galaxy Properties}",
      journal = {\apj},
         year = 2023,
        month = dec,
       volume = {959},
       number = {1},
          eid = {39},
        pages = {39},
          doi = {10.3847/1538-4357/ad029e},
archivePrefix = {arXiv},
       eprint = {2303.11946},
 primaryClass = {astro-ph.GA},
       adsurl = {https://ui.adsabs.harvard.edu/abs/2023ApJ...959...39H}
}

@ARTICLE{Runnoe2012,
       author = {{Runnoe}, Jessie C. and {Brotherton}, Michael S. and {Shang}, Zhaohui},
        title = "{Updating quasar bolometric luminosity corrections}",
      journal = {\mnras},
         year = 2012,
        month = may,
       volume = {422},
       number = {1},
        pages = {478-493},
          doi = {10.1111/j.1365-2966.2012.20620.x},
archivePrefix = {arXiv},
       eprint = {1201.5155},
 primaryClass = {astro-ph.CO},
       adsurl = {https://ui.adsabs.harvard.edu/abs/2012MNRAS.422..478R}
}

@ARTICLE{Kocevski2023,
       author = {{Kocevski}, Dale D. and {Onoue}, Masafusa and {Inayoshi}, Kohei and {Trump}, Jonathan R. and {Arrabal Haro}, Pablo and {Grazian}, Andrea and {Dickinson}, Mark and {Finkelstein}, Steven L. and {Kartaltepe}, Jeyhan S. and {Hirschmann}, Michaela and {Aird}, James and {Holwerda}, Benne W. and {Fujimoto}, Seiji and {Juneau}, St{\'e}phanie and {Amor{\'\i}n}, Ricardo O. and {Backhaus}, Bren E. and {Bagley}, Micaela B. and {Barro}, Guillermo and {Bell}, Eric F. and {Bisigello}, Laura and {Calabr{\`o}}, Antonello and {Cleri}, Nikko J. and {Cooper}, M.~C. and {Ding}, Xuheng and {Grogin}, Norman A. and {Ho}, Luis C. and {Hutchison}, Taylor A. and {Inoue}, Akio K. and {Jiang}, Linhua and {Jones}, Brenda and {Koekemoer}, Anton M. and {Li}, Wenxiu and {Li}, Zhengrong and {McGrath}, Elizabeth J. and {Molina}, Juan and {Papovich}, Casey and {P{\'e}rez-Gonz{\'a}lez}, Pablo G. and {Pirzkal}, Nor and {Wilkins}, Stephen M. and {Yang}, Guang and {Yung}, L.~Y. Aaron},
        title = "{Hidden Little Monsters: Spectroscopic Identification of Low-mass, Broad-line AGNs at z > 5 with CEERS}",
      journal = {\apjl},
         year = 2023,
        month = sep,
       volume = {954},
       number = {1},
          eid = {L4},
        pages = {L4},
          doi = {10.3847/2041-8213/ace5a0},
archivePrefix = {arXiv},
       eprint = {2302.00012},
 primaryClass = {astro-ph.GA},
       adsurl = {https://ui.adsabs.harvard.edu/abs/2023ApJ...954L...4K}
}

@ARTICLE{Matthee2024,
       author = {{Matthee}, Jorryt and {Naidu}, Rohan P. and {Brammer}, Gabriel and {Chisholm}, John and {Eilers}, Anna-Christina and {Goulding}, Andy and {Greene}, Jenny and {Kashino}, Daichi and {Labbe}, Ivo and {Lilly}, Simon J. and {Mackenzie}, Ruari and {Oesch}, Pascal A. and {Weibel}, Andrea and {Wuyts}, Stijn and {Xiao}, Mengyuan and {Bordoloi}, Rongmon and {Bouwens}, Rychard and {van Dokkum}, Pieter and {Illingworth}, Garth and {Kramarenko}, Ivan and {Maseda}, Michael V. and {Mason}, Charlotte and {Meyer}, Romain A. and {Nelson}, Erica J. and {Reddy}, Naveen A. and {Shivaei}, Irene and {Simcoe}, Robert A. and {Yue}, Minghao},
        title = "{Little Red Dots: An Abundant Population of Faint Active Galactic Nuclei at z {\ensuremath{\sim}} 5 Revealed by the EIGER and FRESCO JWST Surveys}",
      journal = {\apj},
         year = 2024,
        month = mar,
       volume = {963},
       number = {2},
          eid = {129},
        pages = {129},
          doi = {10.3847/1538-4357/ad2345},
archivePrefix = {arXiv},
       eprint = {2306.05448},
 primaryClass = {astro-ph.GA},
       adsurl = {https://ui.adsabs.harvard.edu/abs/2024ApJ...963..129M}
}

@ARTICLE{Plank2016,
       author = {{Planck Collaboration} and {Ade}, P.~A.~R. and {Aghanim}, N. and {Arnaud}, M. and {Ashdown}, M. and {Aumont}, J. and {Baccigalupi}, C. and {Banday}, A.~J. and {Barreiro}, R.~B. and {Bartlett}, J.~G. and {Bartolo}, N. and {Battaner}, E. and {Battye}, R. and {Benabed}, K. and {Beno{\^\i}t}, A. and {Benoit-L{\'e}vy}, A. and {Bernard}, J.-P. and {Bersanelli}, M. and {Bielewicz}, P. and {Bock}, J.~J. and {Bonaldi}, A. and {Bonavera}, L. and {Bond}, J.~R. and {Borrill}, J. and {Bouchet}, F.~R. and {Boulanger}, F. and {Bucher}, M. and {Burigana}, C. and {Butler}, R.~C. and {Calabrese}, E. and {Cardoso}, J.-F. and {Catalano}, A. and {Challinor}, A. and {Chamballu}, A. and {Chary}, R.-R. and {Chiang}, H.~C. and {Chluba}, J. and {Christensen}, P.~R. and {Church}, S. and {Clements}, D.~L. and {Colombi}, S. and {Colombo}, L.~P.~L. and {Combet}, C. and {Coulais}, A. and {Crill}, B.~P. and {Curto}, A. and {Cuttaia}, F. and {Danese}, L. and {Davies}, R.~D. and {Davis}, R.~J. and {de Bernardis}, P. and {de Rosa}, A. and {de Zotti}, G. and {Delabrouille}, J. and {D{\'e}sert}, F.-X. and {Di Valentino}, E. and {Dickinson}, C. and {Diego}, J.~M. and {Dolag}, K. and {Dole}, H. and {Donzelli}, S. and {Dor{\'e}}, O. and {Douspis}, M. and {Ducout}, A. and {Dunkley}, J. and {Dupac}, X. and {Efstathiou}, G. and {Elsner}, F. and {En{\ss}lin}, T.~A. and {Eriksen}, H.~K. and {Farhang}, M. and {Fergusson}, J. and {Finelli}, F. and {Forni}, O. and {Frailis}, M. and {Fraisse}, A.~A. and {Franceschi}, E. and {Frejsel}, A. and {Galeotta}, S. and {Galli}, S. and {Ganga}, K. and {Gauthier}, C. and {Gerbino}, M. and {Ghosh}, T. and {Giard}, M. and {Giraud-H{\'e}raud}, Y. and {Giusarma}, E. and {Gjerl{\o}w}, E. and {Gonz{\'a}lez-Nuevo}, J. and {G{\'o}rski}, K.~M. and {Gratton}, S. and {Gregorio}, A. and {Gruppuso}, A. and {Gudmundsson}, J.~E. and {Hamann}, J. and {Hansen}, F.~K. and {Hanson}, D. and {Harrison}, D.~L. and {Helou}, G. and {Henrot-Versill{\'e}}, S. and {Hern{\'a}ndez-Monteagudo}, C. and {Herranz}, D. and {Hildebrandt}, S.~R. and {Hivon}, E. and {Hobson}, M. and {Holmes}, W.~A. and {Hornstrup}, A. and {Hovest}, W. and {Huang}, Z. and {Huffenberger}, K.~M. and {Hurier}, G. and {Jaffe}, A.~H. and {Jaffe}, T.~R. and {Jones}, W.~C. and {Juvela}, M. and {Keih{\"a}nen}, E. and {Keskitalo}, R. and {Kisner}, T.~S. and {Kneissl}, R. and {Knoche}, J. and {Knox}, L. and {Kunz}, M. and {Kurki-Suonio}, H. and {Lagache}, G. and {L{\"a}hteenm{\"a}ki}, A. and {Lamarre}, J.-M. and {Lasenby}, A. and {Lattanzi}, M. and {Lawrence}, C.~R. and {Leahy}, J.~P. and {Leonardi}, R. and {Lesgourgues}, J. and {Levrier}, F. and {Lewis}, A. and {Liguori}, M. and {Lilje}, P.~B. and {Linden-V{\o}rnle}, M. and {L{\'o}pez-Caniego}, M. and {Lubin}, P.~M. and {Mac{\'\i}as-P{\'e}rez}, J.~F. and {Maggio}, G. and {Maino}, D. and {Mandolesi}, N. and {Mangilli}, A. and {Marchini}, A. and {Maris}, M. and {Martin}, P.~G. and {Martinelli}, M. and {Mart{\'\i}nez-Gonz{\'a}lez}, E. and {Masi}, S. and {Matarrese}, S. and {McGehee}, P. and {Meinhold}, P.~R. and {Melchiorri}, A. and {Melin}, J.-B. and {Mendes}, L. and {Mennella}, A. and {Migliaccio}, M. and {Millea}, M. and {Mitra}, S. and {Miville-Desch{\^e}nes}, M.-A. and {Moneti}, A. and {Montier}, L. and {Morgante}, G. and {Mortlock}, D. and {Moss}, A. and {Munshi}, D. and {Murphy}, J.~A. and {Naselsky}, P. and {Nati}, F. and {Natoli}, P. and {Netterfield}, C.~B. and {N{\o}rgaard-Nielsen}, H.~U. and {Noviello}, F. and {Novikov}, D. and {Novikov}, I. and {Oxborrow}, C.~A. and {Paci}, F. and {Pagano}, L. and {Pajot}, F. and {Paladini}, R. and {Paoletti}, D. and {Partridge}, B. and {Pasian}, F. and {Patanchon}, G. and {Pearson}, T.~J. and {Perdereau}, O. and {Perotto}, L. and {Perrotta}, F. and {Pettorino}, V. and {Piacentini}, F. and {Piat}, M. and {Pierpaoli}, E. and {Pietrobon}, D. and {Plaszczynski}, S. and {Pointecouteau}, E. and {Polenta}, G. and {Popa}, L. and {Pratt}, G.~W. and {Pr{\'e}zeau}, G.},
        title = "{Planck 2015 results. XIII. Cosmological parameters}",
      journal = {\aap},
         year = 2016,
        month = sep,
       volume = {594},
          eid = {A13},
        pages = {A13},
          doi = {10.1051/0004-6361/201525830},
archivePrefix = {arXiv},
       eprint = {1502.01589},
 primaryClass = {astro-ph.CO},
       adsurl = {https://ui.adsabs.harvard.edu/abs/2016A&A...594A..13P}
}

@ARTICLE{Meng2026,
       author = {{Meng}, Hao and {Ye}, Guangping and {Zhang}, Huanian},
        title = "{Probing Dark Matter Halos of High-redshift Quasars via Wide-field Clustering}",
      journal = {\apjl},
         year = 2026,
        month = oct,
       volume = {1009},
       number = {2},
          eid = {L56},
        pages = {L56},
          doi = {10.3847/2041-8213/aea06f},
archivePrefix = {arXiv},
       eprint = {2602.02778},
 primaryClass = {astro-ph.GA},
       adsurl = {https://ui.adsabs.harvard.edu/abs/2026ApJ..1009L..56M}
}

@ARTICLE{ZhangHN2025,
       author = {{Zhang}, Huanian and {Ye}, Guangping and {Wu}, Rongyu and {Zaritsky}, Dennis},
        title = "{A Local Dwarf Galaxy Search Using Machine Learning}",
      journal = {\apjs},
         year = 2025,
        month = may,
       volume = {278},
       number = {1},
          eid = {18},
        pages = {18},
          doi = {10.3847/1538-4365/adbf0a},
archivePrefix = {arXiv},
       eprint = {2503.00109},
 primaryClass = {astro-ph.GA},
       adsurl = {https://ui.adsabs.harvard.edu/abs/2025ApJS..278...18Z}
}

@ARTICLE{Guarneri2025,
       author = {{Guarneri}, F. and {Schindler}, J.~T. and {Meyer}, R.~A. and {Yang}, D. and {Hennawi}, J.~F. and {Lucie-Smith}, L. and {Bosman}, S.~E.~I. and {Davies}, F.~B.},
        title = "{QUEST (Quasar Unsupervised Encoder and Synthesis Tool): A machine learning framework to generate quasar spectra}",
      journal = {arXiv e-prints},
         year = 2025,
        month = oct,
          eid = {arXiv:2510.23206},
        pages = {arXiv:2510.23206},
          doi = {10.48550/arXiv.2510.23206},
archivePrefix = {arXiv},
       eprint = {2510.23206},
 primaryClass = {astro-ph.GA},
       adsurl = {https://ui.adsabs.harvard.edu/abs/2025arXiv251023206G}
}

@ARTICLE{Matsuoka2018,
       author = {{Matsuoka}, Yoshiki and {Strauss}, Michael A. and {Kashikawa}, Nobunari and {Onoue}, Masafusa and {Iwasawa}, Kazushi and {Tang}, Ji-Jia and {Lee}, Chien-Hsiu and {Imanishi}, Masatoshi and {Nagao}, Tohru and {Akiyama}, Masayuki and {Asami}, Naoko and {Bosch}, James and {Furusawa}, Hisanori and {Goto}, Tomotsugu and {Gunn}, James E. and {Harikane}, Yuichi and {Ikeda}, Hiroyuki and {Izumi}, Takuma and {Kawaguchi}, Toshihiro and {Kato}, Nanako and {Kikuta}, Satoshi and {Kohno}, Kotaro and {Komiyama}, Yutaka and {Lupton}, Robert H. and {Minezaki}, Takeo and {Miyazaki}, Satoshi and {Murayama}, Hitoshi and {Niida}, Mana and {Nishizawa}, Atsushi J. and {Noboriguchi}, Akatoki and {Oguri}, Masamune and {Ono}, Yoshiaki and {Ouchi}, Masami and {Price}, Paul A. and {Sameshima}, Hiroaki and {Schulze}, Andreas and {Shirakata}, Hikari and {Silverman}, John D. and {Sugiyama}, Naoshi and {Tait}, Philip J. and {Takada}, Masahiro and {Takata}, Tadafumi and {Tanaka}, Masayuki and {Toba}, Yoshiki and {Utsumi}, Yousuke and {Wang}, Shiang-Yu and {Yamashita}, Takuji},
        title = "{Subaru High-z  Exploration of Low-luminosity Quasars (SHELLQs). V. Quasar Luminosity Function and Contribution to Cosmic Reionization at z = 6}",
      journal = {\apj},
         year = 2018,
        month = dec,
       volume = {869},
       number = {2},
          eid = {150},
        pages = {150},
          doi = {10.3847/1538-4357/aaee7a},
archivePrefix = {arXiv},
       eprint = {1811.01963},
 primaryClass = {astro-ph.GA},
       adsurl = {https://ui.adsabs.harvard.edu/abs/2018ApJ...869..150M}
}

@ARTICLE{Kokorev2024,
       author = {{Kokorev}, Vasily and {Caputi}, Karina I. and {Greene}, Jenny E. and {Dayal}, Pratika and {Trebitsch}, Maxime and {Cutler}, Sam E. and {Fujimoto}, Seiji and {Labb{\'e}}, Ivo and {Miller}, Tim B. and {Iani}, Edoardo and {Navarro-Carrera}, Rafael and {Rinaldi}, Pierluigi},
        title = "{A Census of Photometrically Selected Little Red Dots at 4 < z < 9 in JWST Blank Fields}",
      journal = {\apj},
         year = 2024,
        month = jun,
       volume = {968},
       number = {1},
          eid = {38},
        pages = {38},
          doi = {10.3847/1538-4357/ad4265},
archivePrefix = {arXiv},
       eprint = {2401.09981},
 primaryClass = {astro-ph.GA},
       adsurl = {https://ui.adsabs.harvard.edu/abs/2024ApJ...968...38K}
}

@ARTICLE{Kocevski2025,
       author = {{Kocevski}, Dale D. and {Finkelstein}, Steven L. and {Barro}, Guillermo and {Taylor}, Anthony J. and {Calabr{\`o}}, Antonello and {Laloux}, Brivael and {Buchner}, Johannes and {Trump}, Jonathan R. and {Leung}, Gene C.~K. and {Yang}, Guang and {Dickinson}, Mark and {P{\'e}rez-Gonz{\'a}lez}, Pablo G. and {Pacucci}, Fabio and {Inayoshi}, Kohei and {Somerville}, Rachel S. and {McGrath}, Elizabeth J. and {Akins}, Hollis B. and {Bagley}, Micaela B. and {Bowler}, Rebecca A.~A. and {Bisigello}, Laura and {Carnall}, Adam and {Casey}, Caitlin M. and {Cheng}, Yingjie and {Cleri}, Nikko J. and {Costantin}, Luca and {Cullen}, Fergus and {Davis}, Kelcey and {Donnan}, Callum T. and {Dunlop}, James S. and {Ellis}, Richard S. and {Ferguson}, Henry C. and {Fujimoto}, Seiji and {Fontana}, Adriano and {Giavalisco}, Mauro and {Grazian}, Andrea and {Grogin}, Norman A. and {Hathi}, Nimish P. and {Hirschmann}, Michaela and {Huertas-Company}, Marc and {Holwerda}, Benne W. and {Illingworth}, Garth and {Juneau}, St{\'e}phanie and {Kartaltepe}, Jeyhan S. and {Koekemoer}, Anton M. and {Li}, Wenxiu and {Lucas}, Ray A. and {Magee}, Dan and {Mason}, Charlotte and {McLeod}, Derek J. and {McLure}, Ross J. and {Napolitano}, Lorenzo and {Papovich}, Casey and {Pirzkal}, Nor and {Rodighiero}, Giulia and {Santini}, Paola and {Wilkins}, Stephen M. and {Yung}, L.~Y. Aaron},
        title = "{The Rise of Faint, Red Active Galactic Nuclei at z > 4: A Sample of Little Red Dots in the JWST Extragalactic Legacy Fields}",
      journal = {\apj},
         year = 2025,
        month = jun,
       volume = {986},
       number = {2},
          eid = {126},
        pages = {126},
          doi = {10.3847/1538-4357/adbc7d},
archivePrefix = {arXiv},
       eprint = {2404.03576},
 primaryClass = {astro-ph.GA},
       adsurl = {https://ui.adsabs.harvard.edu/abs/2025ApJ...986..126K}
}

@ARTICLE{Wang2024,
       author = {{Wang}, Bingjie and {Leja}, Joel and {de Graaff}, Anna and {Brammer}, Gabriel B. and {Weibel}, Andrea and {van Dokkum}, Pieter and {Baggen}, Josephine F.~W. and {Suess}, Katherine A. and {Greene}, Jenny E. and {Bezanson}, Rachel and {Cleri}, Nikko J. and {Hirschmann}, Michaela and {Labb{\'e}}, Ivo and {Matthee}, Jorryt and {McConachie}, Ian and {Naidu}, Rohan P. and {Nelson}, Erica and {Oesch}, Pascal A. and {Setton}, David J. and {Williams}, Christina C.},
        title = "{RUBIES: Evolved Stellar Populations with Extended Formation Histories at z {\ensuremath{\sim}} 7{\textendash}8 in Candidate Massive Galaxies Identified with JWST/NIRSpec}",
      journal = {\apjl},
         year = 2024,
        month = jul,
       volume = {969},
       number = {1},
          eid = {L13},
        pages = {L13},
          doi = {10.3847/2041-8213/ad55f7},
archivePrefix = {arXiv},
       eprint = {2405.01473},
 primaryClass = {astro-ph.GA},
       adsurl = {https://ui.adsabs.harvard.edu/abs/2024ApJ...969L..13W}
}

@ARTICLE{Akins2025,
       author = {{Akins}, Hollis B. and {Casey}, Caitlin M. and {Lambrides}, Erini and {Allen}, Natalie and {Andika}, Irham T. and {Brinch}, Malte and {Champagne}, Jaclyn B. and {Cooper}, Olivia and {Ding}, Xuheng and {Drakos}, Nicole E. and {Faisst}, Andreas and {Finkelstein}, Steven L. and {Franco}, Maximilien and {Fujimoto}, Seiji and {Gentile}, Fabrizio and {Gillman}, Steven and {Gozaliasl}, Ghassem and {Harish}, Santosh and {Hayward}, Christopher C. and {Hirschmann}, Michaela and {Ilbert}, Olivier and {Kartaltepe}, Jeyhan S. and {Kocevski}, Dale D. and {Koekemoer}, Anton M. and {Kokorev}, Vasily and {Liu}, Daizhong and {Long}, Arianna S. and {McCracken}, Henry Joy and {McKinney}, Jed and {Onoue}, Masafusa and {Paquereau}, Louise and {Renzini}, Alvio and {Rhodes}, Jason and {Robertson}, Brant E. and {Shuntov}, Marko and {Silverman}, John D. and {Tanaka}, Takumi S. and {Toft}, Sune and {Trakhtenbrot}, Benny and {Valentino}, Francesco and {Zavala}, Jorge},
        title = "{COSMOS-Web: The Overabundance and Physical Nature of ``Little Red Dots''{\textemdash}Implications for Early Galaxy and SMBH Assembly}",
      journal = {\apj},
         year = 2025,
        month = sep,
       volume = {991},
       number = {1},
          eid = {37},
        pages = {37},
          doi = {10.3847/1538-4357/ade984},
archivePrefix = {arXiv},
       eprint = {2406.10341},
 primaryClass = {astro-ph.GA},
       adsurl = {https://ui.adsabs.harvard.edu/abs/2025ApJ...991...37A}
}

@ARTICLE{Ueda2014,
       author = {{Ueda}, Yoshihiro and {Akiyama}, Masayuki and {Hasinger}, G{\"u}nther and {Miyaji}, Takamitsu and {Watson}, Michael G.},
        title = "{Toward the Standard Population Synthesis Model of the X-Ray Background: Evolution of X-Ray Luminosity and Absorption Functions of Active Galactic Nuclei Including Compton-thick Populations}",
      journal = {\apj},
         year = 2014,
        month = may,
       volume = {786},
       number = {2},
          eid = {104},
        pages = {104},
          doi = {10.1088/0004-637X/786/2/104},
archivePrefix = {arXiv},
       eprint = {1402.1836},
 primaryClass = {astro-ph.CO},
       adsurl = {https://ui.adsabs.harvard.edu/abs/2014ApJ...786..104U}
}

@ARTICLE{Merloni2014,
       author = {{Merloni}, A. and {Bongiorno}, A. and {Brusa}, M. and {Iwasawa}, K. and {Mainieri}, V. and {Magnelli}, B. and {Salvato}, M. and {Berta}, S. and {Cappelluti}, N. and {Comastri}, A. and {Fiore}, F. and {Gilli}, R. and {Koekemoer}, A. and {Le Floc'h}, E. and {Lusso}, E. and {Lutz}, D. and {Miyaji}, T. and {Pozzi}, F. and {Riguccini}, L. and {Rosario}, D.~J. and {Silverman}, J. and {Symeonidis}, M. and {Treister}, E. and {Vignali}, C. and {Zamorani}, G.},
        title = "{The incidence of obscuration in active galactic nuclei}",
      journal = {\mnras},
         year = 2014,
        month = feb,
       volume = {437},
       number = {4},
        pages = {3550-3567},
          doi = {10.1093/mnras/stt2149},
archivePrefix = {arXiv},
       eprint = {1311.1305},
 primaryClass = {astro-ph.CO},
       adsurl = {https://ui.adsabs.harvard.edu/abs/2014MNRAS.437.3550M}
}

@ARTICLE{Hahn2023,
       author = {{Hahn}, ChangHoon and {Wilson}, Michael J. and {Ruiz-Macias}, Omar and {Cole}, Shaun and {Weinberg}, David H. and {Moustakas}, John and {Kremin}, Anthony and {Tinker}, Jeremy L. and {Smith}, Alex and {Wechsler}, Risa H. and {Ahlen}, Steven and {Alam}, Shadab and {Bailey}, Stephen and {Brooks}, David and {Cooper}, Andrew P. and {Davis}, Tamara M. and {Dawson}, Kyle and {Dey}, Arjun and {Dey}, Biprateep and {Eftekharzadeh}, Sarah and {Eisenstein}, Daniel J. and {Fanning}, Kevin and {Forero-Romero}, Jaime E. and {Frenk}, Carlos S. and {Gazta{\~n}aga}, Enrique and {A Gontcho}, Satya Gontcho and {Guy}, Julien and {Honscheid}, Klaus and {Ishak}, Mustapha and {Juneau}, St{\'e}phanie and {Kehoe}, Robert and {Kisner}, Theodore and {Lan}, Ting-Wen and {Landriau}, Martin and {Le Guillou}, Laurent and {Levi}, Michael E. and {Magneville}, Christophe and {Martini}, Paul and {Meisner}, Aaron and {Myers}, Adam D. and {Nie}, Jundan and {Norberg}, Peder and {Palanque-Delabrouille}, Nathalie and {Percival}, Will J. and {Poppett}, Claire and {Prada}, Francisco and {Raichoor}, Anand and {Ross}, Ashley J. and {Gaines}, Sasha and {Saulder}, Christoph and {Schlafly}, Eddie and {Schlegel}, David and {Sierra-Porta}, David and {Tarle}, Gregory and {Weaver}, Benjamin A. and {Y{\`e}che}, Christophe and {Zarrouk}, Pauline and {Zhou}, Rongpu and {Zhou}, Zhimin and {Zou}, Hu},
        title = "{The DESI Bright Galaxy Survey: Final Target Selection, Design, and Validation}",
      journal = {\aj},
         year = 2023,
        month = jun,
       volume = {165},
       number = {6},
          eid = {253},
        pages = {253},
          doi = {10.3847/1538-3881/accff8},
archivePrefix = {arXiv},
       eprint = {2208.08512},
 primaryClass = {astro-ph.CO},
       adsurl = {https://ui.adsabs.harvard.edu/abs/2023AJ....165..253H}
}

@ARTICLE{Dye2018,
       author = {{Dye}, S. and {Lawrence}, A. and {Read}, M.~A. and {Fan}, X. and {Kerr}, T. and {Varricatt}, W. and {Furnell}, K.~E. and {Edge}, A.~C. and {Irwin}, M. and {Hambly}, N. and {Lucas}, P. and {Almaini}, O. and {Chambers}, K. and {Green}, R. and {Hewett}, P. and {Liu}, M.~C. and {McGreer}, I. and {Best}, W. and {Zhang}, Z. and {Sutorius}, E. and {Froebrich}, D. and {Magnier}, E. and {Hasinger}, G. and {Lederer}, S.~M. and {Bold}, M. and {Tedds}, J.~A.},
        title = "{The UKIRT Hemisphere Survey: definition and J-band data release}",
      journal = {\mnras},
         year = 2018,
        month = feb,
       volume = {473},
       number = {4},
        pages = {5113-5125},
          doi = {10.1093/mnras/stx2622},
archivePrefix = {arXiv},
       eprint = {1707.09975},
 primaryClass = {astro-ph.IM},
       adsurl = {https://ui.adsabs.harvard.edu/abs/2018MNRAS.473.5113D}
}

@ARTICLE{Lawrence2007,
       author = {{Lawrence}, A. and {Warren}, S.~J. and {Almaini}, O. and {Edge}, A.~C. and {Hambly}, N.~C. and {Jameson}, R.~F. and {Lucas}, P. and {Casali}, M. and {Adamson}, A. and {Dye}, S. and {Emerson}, J.~P. and {Foucaud}, S. and {Hewett}, P. and {Hirst}, P. and {Hodgkin}, S.~T. and {Irwin}, M.~J. and {Lodieu}, N. and {McMahon}, R.~G. and {Simpson}, C. and {Smail}, I. and {Mortlock}, D. and {Folger}, M.},
        title = "{The UKIRT Infrared Deep Sky Survey (UKIDSS)}",
      journal = {\mnras},
         year = 2007,
        month = aug,
       volume = {379},
       number = {4},
        pages = {1599-1617},
          doi = {10.1111/j.1365-2966.2007.12040.x},
archivePrefix = {arXiv},
       eprint = {astro-ph/0604426},
 primaryClass = {astro-ph},
       adsurl = {https://ui.adsabs.harvard.edu/abs/2007MNRAS.379.1599L}
}

@ARTICLE{McMahon2013,
       author = {{McMahon}, R.~G. and {Banerji}, M. and {Gonzalez}, E. and {Koposov}, S.~E. and {Bejar}, V.~J. and {Lodieu}, N. and {Rebolo}, R. and {VHS Collaboration}},
        title = "{First Scientific Results from the VISTA Hemisphere Survey (VHS)}",
      journal = {The Messenger},
         year = 2013,
        month = dec,
       volume = {154},
        pages = {35-37},
       adsurl = {https://ui.adsabs.harvard.edu/abs/2013Msngr.154...35M}
}

@ARTICLE{Casali2007,
       author = {{Casali}, M. and {Adamson}, A. and {Alves de Oliveira}, C. and {Almaini}, O. and {Burch}, K. and {Chuter}, T. and {Elliot}, J. and {Folger}, M. and {Foucaud}, S. and {Hambly}, N. and {Hastie}, M. and {Henry}, D. and {Hirst}, P. and {Irwin}, M. and {Ives}, D. and {Lawrence}, A. and {Laidlaw}, K. and {Lee}, D. and {Lewis}, J. and {Lunney}, D. and {McLay}, S. and {Montgomery}, D. and {Pickup}, A. and {Read}, M. and {Rees}, N. and {Robson}, I. and {Sekiguchi}, K. and {Vick}, A. and {Warren}, S. and {Woodward}, B.},
        title = "{The UKIRT wide-field camera}",
      journal = {\aap},
         year = 2007,
        month = may,
       volume = {467},
       number = {2},
        pages = {777-784},
          doi = {10.1051/0004-6361:20066514},
       adsurl = {https://ui.adsabs.harvard.edu/abs/2007A&A...467..777C}
}

@INPROCEEDINGS{Dalton2006,
       author = {{Dalton}, G.~B. and {Caldwell}, M. and {Ward}, A.~K. and {Whalley}, M.~S. and {Woodhouse}, G. and {Edeson}, R.~L. and {Clark}, P. and {Beard}, S.~M. and {Gallie}, A.~M. and {Todd}, S.~P. and {Strachan}, J.~M.~D. and {Bezawada}, N.~N. and {Sutherland}, W.~J. and {Emerson}, J.~P.},
        title = "{The VISTA infrared camera}",
    booktitle = {Ground-based and Airborne Instrumentation for Astronomy},
         year = 2006,
       editor = {{McLean}, Ian S. and {Iye}, Masanori},
       series = {Society of Photo-Optical Instrumentation Engineers (SPIE) Conference Series},
       volume = {6269},
        month = jun,
          eid = {62690X},
        pages = {62690X},
          doi = {10.1117/12.670018},
       adsurl = {https://ui.adsabs.harvard.edu/abs/2006SPIE.6269E..0XD}
}

@ARTICLE{Burleigh2020,
       author = {{Burleigh}, Kaylan J. and {Landriau}, Martin and {Dey}, Arjun and {Lang}, Dustin and {Schlegel}, David J. and {Nugent}, Peter E. and {Blum}, Robert and {Findlay}, Joseph R. and {Finkbeiner}, Douglas P. and {Herrera}, David and et al.},
        title = "{Dynamic Observing and Tiling Strategies for the DESI Legacy Surveys}",
      journal = {\aj},
         year = 2020,
        month = aug,
       volume = {160},
       number = {2},
          eid = {61},
        pages = {61},
          doi = {10.3847/1538-3881/ab93b9},
archivePrefix = {arXiv},
       eprint = {2002.05828},
 primaryClass = {astro-ph.IM},
       adsurl = {https://scixplorer.org/abs/2020AJ....160...61B}
}

\end{document}